\documentclass[aip,jcp,reprint,amsmath,amssymb,floatfix,citeautoscript,nofootinbib]{revtex4-2}
\usepackage{amsmath}
\usepackage{graphicx}
\usepackage{amssymb}
\usepackage{bm}
\usepackage{newtxtext,newtxmath}
\allowdisplaybreaks
\usepackage{color}
\usepackage[dvipsnames]{xcolor}
\definecolor{myblue}{rgb}{0,0,1}
\usepackage[breaklinks=true,colorlinks=true,linkcolor=myblue,urlcolor=myblue,citecolor=myblue]{hyperref}

\usepackage[T1]{fontenc}
\usepackage{booktabs}
\usepackage{capt-of}

\newcommand{\draftfigure}[3]{%
  \begin{figure}[tbp]
    \centering
    \IfFileExists{figures/#1.pdf}{%
      \includegraphics[width=\linewidth]{figures/#1.pdf}%
    }{%
      \fbox{\parbox[c][2.2em][c]{0.90\linewidth}{\centering
        \small\texttt{\detokenize{#1.pdf}}}}%
    }
    \caption{#2}\label{#3}
  \end{figure}%
}

\begin{document}
\title{
Local natural orbital coupled-cluster theory with gradients I: Analytical formalism and implementation
}
\author{Yu Jin}
\affiliation{Initiative for Computational Catalysis, Flatiron Institute, New York, NY 10010, USA}

\author{Bokang Hou}
\affiliation{Division of Chemistry and Chemical Engineering, California Institute of Technology, Pasadena, CA 91125, USA}
\affiliation{Marcus Center for Theoretical Chemistry, California Institute of Technology, Pasadena, CA 91125, USA}
\author{Zhenling Wang}
\affiliation{Division of Chemistry and Chemical Engineering, California Institute of Technology, Pasadena, CA 91125, USA}
\affiliation{Marcus Center for Theoretical Chemistry, California Institute of Technology, Pasadena, CA 91125, USA}
\author{Jiace Sun}
\affiliation{Division of Chemistry and Chemical Engineering, California Institute of Technology, Pasadena, CA 91125, USA}
\affiliation{Marcus Center for Theoretical Chemistry, California Institute of Technology, Pasadena, CA 91125, USA}
\author{Xing Zhang}
\affiliation{Division of Chemistry and Chemical Engineering, California Institute of Technology, Pasadena, CA 91125, USA}
\affiliation{Marcus Center for Theoretical Chemistry, California Institute of Technology, Pasadena, CA 91125, USA}
\author{Sandeep Sharma}
\affiliation{Division of Chemistry and Chemical Engineering, California Institute of Technology, Pasadena, CA 91125, USA}
\affiliation{Marcus Center for Theoretical Chemistry, California Institute of Technology, Pasadena, CA 91125, USA}
\author{Garnet Kin-Lic Chan}
\affiliation{Division of Chemistry and Chemical Engineering, California Institute of Technology, Pasadena, CA 91125, USA}
\affiliation{Marcus Center for Theoretical Chemistry, California Institute of Technology, Pasadena, CA 91125, USA}

\author{Huanchen Zhai}
\email{hzhai@flatironinstitute.org}
\affiliation{Initiative for Computational Catalysis, Flatiron Institute, New York, NY 10010, USA}
\author{Timothy C. Berkelbach}
\email{tberkelbach@flatironinstitute.org}
\affiliation{Initiative for Computational Catalysis, Flatiron Institute, New York, NY 10010, USA}
\affiliation{Department of Chemistry, Columbia University, New York, NY 10027, USA}

\begin{abstract}
We derive and implement analytical nuclear gradients for local natural orbital coupled-cluster theory with single, double, and perturbative triple excitations [LNO-CCSD(T)] based on a closed-shell Hartree--Fock reference. Starting from the coupled-perturbed equations, we develop an explicit $Z$-vector formulation accounting for the response of molecular orbitals, localized occupied orbitals, molecular MP2 amplitudes, retained fragment orbital spaces, and fragment coupled-cluster amplitudes. Combined with density fitting and a memory-efficient treatment of the molecular MP2 amplitudes and their response, the present implementation enables energy and gradient calculations for systems containing 2,000 atomic orbitals in a few hours and 4,000--5,000 atomic orbitals in 1--2 days, all on a single computational node. \textcolor{black}{We examine the accuracy and smoothness of LNO-CCSD(T) potential energy surfaces and demonstrate that an MP2 correction for LNO truncation improves the accuracy of both energies and analytical nuclear gradients.} Applications to the water octamer yield sub-milliangstrom agreement with the canonical CCSD(T) equilibrium geometry at tight truncation thresholds and root-mean-square errors in harmonic vibrational frequencies below $4~\mathrm{cm}^{-1}$ for all thresholds considered. We further demonstrate the feasibility of transition-state optimization for a molecular complex containing 63 atoms and 2,203 atomic orbitals. These developments enable high-accuracy investigations of molecular structures, chemical reactions, and vibrational properties beyond the practical reach of canonical CCSD(T), as well as the nuclear forces needed for the efficient training of machine-learning interatomic potentials.
\end{abstract}

\maketitle

\section{Introduction}\label{sec:intro}

Coupled-cluster theory with single and double excitations and a perturbative treatment of triple excitations [CCSD(T)] is widely regarded as the gold standard of quantum chemistry for molecular systems with predominantly single-reference character.~\cite{raghavachari1989fifth,crawford2000introduction,bartlett2007coupled} However, the steep computational scaling of canonical CCSD(T), $O(N^7)$ with respect to the system size $N$, severely limits its applicability to large molecular systems.~\cite{scuseria1988efficient,rendell1991parallel,hampel1992comparison} Local correlation methods alleviate this computational bottleneck by exploiting the spatial locality of electron correlation.~\cite{pulay1983localizability,saebo1993local,hampel1996local,schutz2000low,schutz2001low,li2002linear,neese2009efficient,yang2011tensor,riplinger2013natural,rolik2011general,rolik2013efficient,nagy2017triples,nagy2024state} In particular, local natural orbital (LNO) coupled-cluster methods partition the molecular correlation energy into contributions associated with localized occupied orbitals, each evaluated in a compact orbital space constructed from MP2-level one-particle density matrices. By systematically controlling the truncation of these orbital spaces, LNO-CCSD(T) enables calculations approaching the accuracy of canonical CCSD(T) at a substantially reduced computational cost. Recent developments have further extended the applicability of LNO-CCSD(T) from molecular to periodic systems.~\cite{ye2024periodic,ye2024adsorption}

While considerable progress has been made in the development of efficient local correlation methods for electronic energies, the corresponding analytical energy derivatives have received comparatively less attention. Analytical nuclear gradients are essential for a broad range of applications, including equilibrium and transition-state geometry optimizations, vibrational spectroscopy, and \textit{ab initio} molecular dynamics. The underlying response formalism also enables the evaluation of other molecular properties, such as permanent dipole moments and their derivatives. Analytical nuclear gradients for canonical CCSD(T) are well established.~\cite{scuseria1991analytic,lee1991analytic,bozkaya2017analytic} In local correlation methods, additional contributions arise from the response of the orbital localization transformation and the retained correlation spaces to nuclear displacements.

Analytical nuclear gradients for local correlation methods have been extensively developed in the context of second-order M{\o}ller--Plesset perturbation theory (MP2). Early formulations employed projected atomic orbitals to construct the local virtual spaces,~\cite{elazhary1998analytical,schutz2004analytical} while subsequent developments incorporated intrinsic bond orbitals, pair natural orbitals, orbital-specific virtual orbitals, and localized virtual molecular orbitals.~\cite{dornbach2019analytical,pinski2018exact,pinski2019analytical,zhou2020complete,hayashi2025analytical,liang2021third,kristensen2012molecular,bykov2016molecular} Analytical gradients have also been developed within the cluster-in-molecule framework.~\cite{ni2019analytical,zheng2024analytical} At the coupled-cluster level, previous developments include analytical nuclear gradients for local CCSD and CC2,~\cite{rauhut2001analytical,ledermueller2014local,hayashi2026analytical} as well as implementations of other molecular response properties.~\cite{ledermueller2013local,datta2016analytic,dcunha2021pno} Of particular relevance to the present work is the analytical gradient formulation for frozen natural orbital coupled-cluster theory,~\cite{taube2008frozen} which accounts for the relaxation of the truncated virtual orbital space. In LNO-CCSD(T), each localized occupied orbital defines a fragment with its own truncated occupied and virtual orbital spaces and an associated contribution to the molecular correlation energy.

Recently, some of the authors developed a differentiable implementation of LNO-CCSD(T) within the \textsc{PySCFAD} framework using reverse-mode automatic differentiation (AD), enabling the evaluation of first-order molecular properties and demonstrating its applicability to \textit{ab initio} molecular dynamics.~\cite{zhang2024performant} Automatic differentiation provides a general approach to obtaining analytical derivatives without explicitly deriving the individual response equations. In reverse-mode AD, however, fine-grained control over the storage and recomputation of large intermediates during backpropagation can require customized derivative implementations. An explicit analytical formulation facilitates the optimization of individual response contributions and their associated tensor contractions. In particular, the fragment structure of LNO-CCSD(T) allows the fragment response equations to be solved independently and their contributions to the molecular response equations to be accumulated using memory-efficient algorithms.

In this work, we derive and implement analytical nuclear gradients for closed-shell LNO-CCSD(T) using an explicit $Z$-vector formulation. {\color{black}The variant of LNO-CCSD(T) considered here differs from the linear-scaling implementation in \textsc{MRCC}~\cite{nagy2018optimization,szabo2023linear} in several respects. In particular, we construct the occupied and virtual LNOs directly from projected canonical MP2 amplitudes without introducing local correlation domains. Consequently, identical LNO occupation thresholds do not necessarily yield equivalent fragment orbital spaces or comparable truncation errors in the two implementations. Although the present analytical gradient formalism can in principle be extended to incorporate local correlation domains, accounting for the geometry dependence of the domain construction would complicate both the response equations and their implementation.} We first establish the coupled-perturbed equations governing the response of the Hartree--Fock (HF) orbitals, localized occupied orbitals, molecular MP2 amplitudes, retained LNO spaces, and fragment coupled-cluster amplitudes. The sequential dependencies among these electronic variables give rise to a block-lower-triangular response Jacobian, allowing the corresponding $Z$-vector equations to be solved in reverse order. Our formulation accounts for all electronic response contributions, including those associated with the optional MP2 energy correction. Using density fitting and a memory-efficient treatment of the molecular MP2 amplitudes and their response, we compute energies and analytical nuclear gradients for systems containing several thousand atomic orbitals on a single computational node. We demonstrate its computational performance using linear alkanes and water clusters, examine the accuracy and smoothness of the resulting potential energy surfaces, and present applications to equilibrium geometry optimization, harmonic infrared spectroscopy, and large-scale transition-state optimization.

The remainder of this paper is organized as follows. In Sec.~\ref{sec:theory}, we present the LNO-CCSD(T) energy formalism and derive the corresponding analytical nuclear gradients in both conventional and density-fitted representations. Section~\ref{sec:implementation} describes the computational implementation and associated computational scaling. Numerical benchmarks and applications are presented in Sec.~\ref{sec:results}, followed by conclusions and future directions in Sec.~\ref{sec:outlook}.

\section{Theory}\label{sec:theory}

\begin{figure*}[t]
\centering
\includegraphics[width=0.9\textwidth]{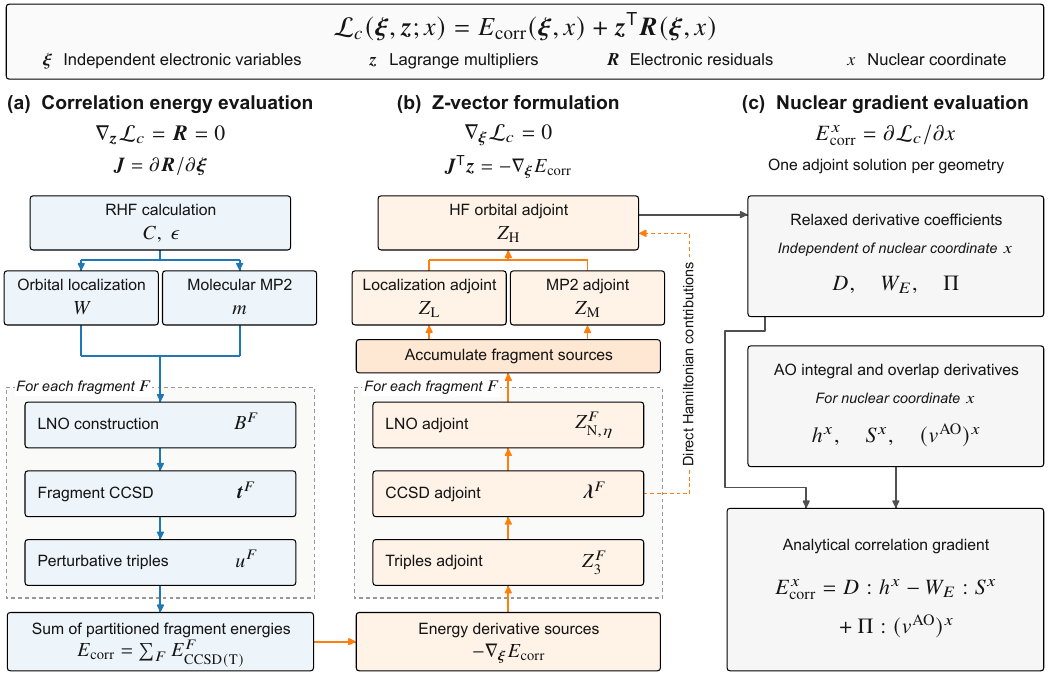}
\caption{Schematic overview of the LNO-CCSD(T) energy and analytical nuclear gradient formulations based on the stationary correlation Lagrangian $\mathcal L_c$. (a) The electronic equations $\bm R=\bm 0$ are solved sequentially to determine the correlation energy, giving rise to a block-lower-triangular Jacobian $\bm J$. (b) The $Z$-vector equations are obtained by imposing stationarity with respect to the independent electronic variables $\bm\xi$ and are solved in reverse order. The fragment adjoint equations are solved independently, and their contributions are accumulated before solving the molecular adjoint equations. (c) The correlation contribution to the nuclear gradient is evaluated by contracting the relaxed derivative coefficients with the explicit derivatives of the AO integrals and overlap matrix. The adjoint multipliers need to be determined only once per geometry. The arrows indicate the principal solution sequence. For simplicity, the workflow is illustrated using the conventional integral representation and naturally extends to the density-fitted implementation used in this work.}
\label{fig:workflow}
\end{figure*}

We first introduce the standard LNO-CCSD(T) energy formalism for a closed-shell RHF reference, following previous formulations~\cite{rolik2013efficient,ye2024periodic}. We then construct a correlation Lagrangian from the electronic equations determining the LNO-CCSD(T) energy and derive the analytical nuclear gradients using the $Z$-vector approach. The derivation is presented in terms of conventional four-center electron-repulsion integrals, with its extension to density fitting described in Sec.~\ref{sec:df-formulation}. An overview of the energy and gradient formulations is shown in Fig.~\ref{fig:workflow}.

\subsection{Notation}\label{sec:notation}

Throughout this work, we consider real spatial orbitals. The indices $\mu,\nu,\lambda,\sigma$ denote atomic orbitals (AOs), $i,j,k,l$ denote occupied molecular orbitals (MOs), $a,b,c,d$ denote virtual MOs, and $p,q,r,s$ denote general MOs. We adopt the chemists' notation for the electron-repulsion integrals (ERIs), $v_{pqrs}=(pq|rs)$ and $v_{\mu\nu\lambda\sigma}^{\mathrm{AO}}=(\mu\nu|\lambda\sigma)$.

The canonical MO coefficients $C=(C_o\;\;C_v)$ and orbital energies $\epsilon$ are obtained by solving the restricted Hartree--Fock (RHF) equations
\begin{equation}
    F^{\mathrm{AO}}C=SC\epsilon,
\end{equation}
where $F^{\mathrm{AO}}$ and $S$ are the AO Fock and overlap matrices, respectively, and $C^{\mathsf T}SC=I$. The AO Fock matrix is given by
\begin{equation}
    F_{\mu\nu}^{\mathrm{AO}}
    =h_{\mu\nu}+\sum_{\lambda\sigma}d_{\lambda\sigma}
    \left[2(\mu\nu|\lambda\sigma)-(\mu\lambda|\sigma\nu)\right],
    \label{eq:rhf-parent}
\end{equation}
where $h$ is the one-electron Hamiltonian and $d=C_oC_o^{\mathsf T}$ is the occupied density matrix without the spin factor of two. We denote the MO Fock matrix by $f=C^{\mathsf T}F^{\mathrm{AO}}C$. The RHF orbitals satisfy the stationarity condition
\begin{equation}
    f_{ai}=0,
    \label{eq:hf-stationarity}
\end{equation}
irrespective of the orbital representation within the occupied and virtual spaces.

Fragment-dependent quantities are identified by the label $F$, generally written as a superscript. Primed orbital indices denote orbitals in the retained fragment space, and an overbar denotes quantities in the corresponding semicanonical fragment basis. When all quantities in an expression refer to the same fragment orbital basis, the primes and fragment label may be omitted for brevity. Uppercase $Z$ denotes individual adjoint multiplier tensors, with $\bm\lambda^F$ retained for the fragment CCSD multipliers; $\bm z$ denotes the collective multiplier vector.

The symbol $\delta$ denotes an infinitesimal variation. For a geometry-dependent quantity $A$, a superscript $x$ denotes the total derivative $A^x=dA/dx$ with respect to a Cartesian nuclear coordinate $x$, whereas $\partial/\partial x$ denotes an explicit derivative at fixed independent electronic variables and, where applicable, fixed Lagrange multipliers. A colon denotes the full contraction of two tensors, e.g., $A:B=\sum_{pq}A_{pq}B_{pq}$. Unless otherwise specified, tensor contractions run over all ordered indices, and symmetrization operators denote normalized averages over the corresponding permutations.

For convenience, the principal quantities entering the energy and gradient formulations are summarized in Table~S1 of the Supplementary Material (SM).

\subsection{LNO-CCSD(T) correlation energy}\label{sec:energy}

In LNO-CCSD(T), the molecular correlation energy is partitioned into contributions associated with localized occupied orbitals (LOs), each evaluated in a truncated orbital space spanned by local natural orbitals (LNOs).\cite{rolik2011general,rolik2013efficient,ye2024periodic} In this work, each occupied LO defines a fragment $F$, and the correlation energy is given by
\begin{equation}
    E_{\mathrm{corr}}=\sum_F E_{\mathrm{CCSD(T)}}^F,
    \label{eq:lno-energy}
\end{equation}
where $E_{\mathrm{CCSD(T)}}^F=E_{\mathrm{CCSD}}^F+E_{\mathrm{(T)}}^F$ is the partitioned CCSD(T) correlation energy associated with fragment $F$. In the following, we introduce the electronic equations determining the fragment orbital spaces and correlation amplitudes, which subsequently enter the correlation Lagrangian. For simplicity, we present the energy formulation without invoking the frozen-core approximation.

\subsubsection{Localized occupied orbitals}

The occupied LOs are obtained by an orthogonal transformation of the occupied MOs,
\begin{equation}
    L=C_oW,
\end{equation}
where $W^{\mathsf T}W=I$. The central LO associated with fragment $F$ is $|w^F\rangle=\sum_iw_i^F|i\rangle$, where $w^F$ is the $F$th column of $W$. Since $W$ is a square orthogonal matrix, its columns satisfy $\sum_F w^F(w^F)^{\mathsf T}=WW^{\mathsf T}=I$. The LOs therefore form a complete orthonormal basis for the occupied space.

We consider Pipek--Mezey (PM) localization~\cite{pipek1989fast} based on Mulliken atomic populations, in which the localization transformation $W$ is determined by maximizing the functional
\begin{equation}
    \Omega_{\mathrm{PM}}=\sum_{A,F}(q_{FF}^A)^2.
    \label{eq:localization-functionals}
\end{equation}
Here, $A$ runs over the atoms and $F$ runs over the occupied LOs, and $q^A=L^{\mathsf T}O_AL$ is the Mulliken population matrix associated with atom $A$. The corresponding population operator is
\begin{equation}
    O_A=\frac{1}{2}(I_AS+SI_A),
    \label{eq:mulliken-population-operator}
\end{equation}
where $I_A$ is a diagonal matrix selecting the AOs centered on atom $A$. Stationarity of the localization functional with respect to rotations among the LOs gives
\begin{equation}
    r_{kl}=\sum_A(q_{ll}^A-q_{kk}^A)q_{kl}^A=0,
    \qquad k>l,
    \label{eq:lo-residual}
\end{equation}
which determines the localization transformation $W$ on a chosen branch of localized orbitals, subject to its orthogonality condition.

\subsubsection{Construction of fragment orbital spaces}

The occupied and virtual LNOs are constructed from the MP2 amplitudes of the full molecular system, hereafter referred to as the molecular MP2 amplitudes $m$, which satisfy the orbital-invariant amplitude equations
\begin{equation}
    \mathcal D_2m=g,
    \label{eq:mp2-residual}
\end{equation}
where $g_{ijab}=v_{iajb}=(ia|jb)$, and the doubles denominator operator $\mathcal D_2$ is defined by its action on the amplitude tensor,
\begin{equation}
    (\mathcal D_2m)_{ij}^{ab}={} \sum_k\left(f_{ik}m_{kj}^{ab}+f_{jk}m_{ik}^{ab}\right) -\sum_c\left(f_{ac}m_{ij}^{cb}+f_{bc}m_{ij}^{ac}\right).
    \label{eq:mp2-denominator-operator}
\end{equation}
In the canonical MO basis, $\mathcal D_2$ is diagonal, yielding the conventional MP2 amplitudes
\begin{equation}
    m_{ij}^{ab}=\frac{g_{ijab}}{\Delta_{ij}^{ab}},
    \qquad
    \Delta_{ij}^{ab}=\epsilon_i+\epsilon_j-\epsilon_a-\epsilon_b.
    \label{eq:mp2-amplitudes}
\end{equation}
The amplitudes satisfy the simultaneous permutation symmetry $m_{ij}^{ab}=m_{ji}^{ba}$.

For each fragment $F$, one occupied index of the molecular MP2 amplitudes is projected onto the corresponding central LO,
\begin{equation}
    X_{jab}^F=\sum_iw_i^Fm_{ij}^{ab}.
\end{equation}
{\color{black}This construction, also employed in Ref.~\onlinecite{song2026rpa}, differs from the original LNO formulation,\cite{rolik2011general} in which semicanonical MP2 amplitudes involving the central LO are used. Furthermore, unlike the linear-scaling implementation in \textsc{MRCC},\cite{nagy2018optimization,szabo2023linear} we construct the occupied and virtual LNO-generating density matrices independently from the same projected molecular MP2 amplitudes, without restricting the orbital spaces to local correlation domains or truncating the occupied space prior to constructing the virtual density matrix.}

Defining $\Theta_{iab}^F=2X_{iab}^F-X_{iba}^F$, the occupied and virtual LNO-generating density matrices are
\begin{align}
    D_{ij}^{o,F}&=2\sum_{ab}X_{iab}^F\Theta_{jab}^F,\nonumber\\
    D_{ab}^{v,F}&=\sum_{ic}
    \left(X_{iac}^F\Theta_{ibc}^F+X_{ica}^F\Theta_{icb}^F\right).
    \label{eq:generators}
\end{align}
Since the central LO is always included in the fragment occupied space, the occupied LNOs are constructed in its orthogonal complement. Defining the corresponding projector $Q^F=I-w^F(w^F)^{\mathsf T}$, we introduce the LNO-generating matrices
\begin{equation}
    M_o^F=Q^FD^{o,F}Q^F,\qquad M_v^F=D^{v,F}.
    \label{eq:lno-generating-matrices}
\end{equation}
The occupied and virtual LNOs are obtained by diagonalizing $M_o^F$ and $M_v^F$, 
\begin{equation}
    M_\eta^F U_{\eta r}^F=U_{\eta r}^Fn_{\eta r}^F,
    \qquad
    M_\eta^F U_{\eta d}^F=U_{\eta d}^Fn_{\eta d}^F,
    \label{eq:retained-eigenspaces}
\end{equation}
where $\eta=o,v$ denotes the occupied and virtual sectors. We refer to the eigenvalues of $M_\eta^F$ as LNO occupation numbers. Since the generating density matrices in Eq.~\eqref{eq:generators} contain only correlation contributions, larger occupation numbers indicate greater importance for the description of electron correlation in both the occupied and virtual sectors. We partition the resulting LNOs into retained and discarded sets, denoted by the subscripts $r$ and $d$, respectively. In the standard occupation-based truncation, the LNOs with occupation numbers greater than $\tau_\eta$ are retained, where $\tau_o=\tau_{\mathrm{occ}}$ and $\tau_v=\tau_{\mathrm{vir}}$ are the occupied and virtual LNO truncation thresholds.

The eigenvalue equations in Eq.~\eqref{eq:retained-eigenspaces}, together with the orthogonality of the retained and discarded LNOs, imply the block-diagonalization condition
\begin{equation}
    (U_{\eta d}^F)^{\mathsf T}M_\eta^FU_{\eta r}^F=0,
    \label{eq:lno-stationarity}
\end{equation}
which is invariant under separate orthogonal transformations within the retained and discarded subspaces. We use this condition as the LNO constraint in the correlation Lagrangian.

Defining $O_r^F=U_{or}^F$ and $V_r^F=U_{vr}^F$, the completeness relations in the occupied and virtual spaces are
\begin{align}
    w^F(w^F)^{\mathsf T}+O_r^F(O_r^F)^{\mathsf T}
    +U_{od}^F(U_{od}^F)^{\mathsf T}&=I,\nonumber\\
    V_r^F(V_r^F)^{\mathsf T}+U_{vd}^F(U_{vd}^F)^{\mathsf T}&=I.
    \label{eq:lno-completeness}
\end{align}
In particular, both the retained and discarded occupied LNOs are orthogonal to the central LO.

The transformation from the molecular MO basis to the retained orbital basis of fragment $F$ is defined by
\begin{equation}
    B^F=[w^F\;\;O_r^F]\oplus V_r^F,
    \label{eq:fragment-transformation}
\end{equation}
where the square brackets denote column concatenation, and $\oplus$ denotes the direct sum of the occupied and virtual transformations. The corresponding AO coefficients are $A^F=CB^F$, satisfying $(B^F)^{\mathsf T}B^F=(A^F)^{\mathsf T}SA^F=I$.

\subsubsection{Fragment CCSD correlation energy}

The fragment Hamiltonian is obtained by projecting the molecular Fock matrix and ERIs onto the retained orbital space,
\begin{align}
    f^F&=(B^F)^{\mathsf T}fB^F,\nonumber\\
    v^F_{p'q'r's'}&=\sum_{pqrs}
    B_{pp'}^FB_{qq'}^FB_{rr'}^FB_{ss'}^Fv_{pqrs}.
    \label{eq:fragment-transform}
\end{align}
For the evaluation of the fragment correlation energy, the occupied and virtual blocks of the fragment Fock matrix are separately diagonalized,
\begin{equation}
    (U_\eta^{\mathrm{sc},F})^{\mathsf T}
    f_{\eta\eta}^FU_\eta^{\mathrm{sc},F}
    =\epsilon_\eta^F,\qquad \eta=o,v.
\end{equation}
The diagonal elements of $\epsilon_o^F$ and $\epsilon_v^F$ are the occupied and virtual semicanonical fragment orbital energies, denoted by $\epsilon_i^F$ and $\epsilon_a^F$, respectively. Defining $U^{\mathrm{sc},F}=U_o^{\mathrm{sc},F}\oplus U_v^{\mathrm{sc},F}$, the semicanonical fragment transformation is given by $\overline B^F=B^FU^{\mathrm{sc},F}$. The Hamiltonian in this basis is denoted by $\overline f^F=(U^{\mathrm{sc},F})^{\mathsf T}f^FU^{\mathrm{sc},F}$ and $\overline v^F$, with the latter obtained by the corresponding four-index transformation.

The fragment CCSD amplitudes $\bm t^F$ are determined from the conventional CCSD amplitude equations,
\begin{equation}
    R_{\mathcal I}^F
    =\langle\Phi_{\mathcal I}^F|
    e^{-\hat T^F}\hat H_N^Fe^{\hat T^F}
    |\Phi_0^F\rangle=0,
    \label{eq:fragment-cc-residual}
\end{equation}
where $\hat H_N^F$ is the normal-ordered fragment Hamiltonian, $\hat T^F=\hat T_1^F+\hat T_2^F$ is parameterized by the single- and double-excitation amplitudes collected in $\bm t^F$, and $\mathcal I$ labels single and double excitations. The partitioned fragment CCSD correlation energy is obtained by projecting one occupied index of the conventional CCSD energy expression onto the central LO.~\cite{rolik2013efficient,zhang2024performant} Since the central LO is the first orbital in the retained occupied fragment basis, its projector in the semicanonical fragment basis is
\begin{equation}
    P^F=(U_o^{\mathrm{sc},F})^{\mathsf T}
    e_1e_1^{\mathsf T}U_o^{\mathrm{sc},F},
    \label{eq:fragment-lo-projector}
\end{equation}
where $e_1=(1,0,\ldots,0)^{\mathsf T}$.

Using orbital indices in the semicanonical fragment basis, we define $g_{ijab}^F=\overline v_{iajb}^F$, and $\widetilde g_{ijab}^F=2g_{ijab}^F-g_{ijba}^F$. The partitioned CCSD correlation energy is then given by
\begin{equation}
    E_{\mathrm{CCSD}}^F
    =2\sum_{ika}P_{ik}^F\overline f_{ia}^Ft_k^{F,a}
    +\sum_{ikjab}P_{ik}^F\widetilde g_{ijab}^F
    \big(t_{kj}^{F,ab}+t_k^{F,a}t_j^{F,b}\big).
    \label{eq:weighted-cc}
\end{equation}
The energy partitioning does not modify the fragment CCSD amplitude equations in Eq.~\eqref{eq:fragment-cc-residual}.

\subsubsection{Fragment perturbative triples energy}

We introduce the triples denominator operator $\mathcal A_3^F$, defined by its action on a triples tensor $X$,
\begin{align}
    (\mathcal A_3^F X)_{ijk}^{abc}={}&
    \sum_e\left(
    \overline f_{ae}^FX_{ijk}^{ebc}
    +\overline f_{be}^FX_{ijk}^{aec}
    +\overline f_{ce}^FX_{ijk}^{abe}
    \right)\nonumber\\
    &-\sum_m\left(
    \overline f_{mi}^FX_{mjk}^{abc}
    +\overline f_{mj}^FX_{imk}^{abc}
    +\overline f_{mk}^FX_{ijm}^{abc}
    \right).
    \label{eq:triples-denominator-operator}
\end{align}
In the semicanonical fragment basis, $\mathcal A_3^F$ is diagonal with elements $\Delta_{ijkabc}^{(3),F}=\epsilon_a^F+\epsilon_b^F+\epsilon_c^F-\epsilon_i^F-\epsilon_j^F-\epsilon_k^F$.

Following Ref.~\citenum{rolik2013efficient}, we partition
the conventional (T) energy using the central-LO projector. Let $W_3^F$ denote the connected triples intermediate and $H_3^F$ the corresponding intermediate including both connected and disconnected contributions. We define the denominator-weighted triples intermediate $u^F$ through
\begin{equation}
    \mathcal A_3^F u^F=W_3^F.
    \label{eq:triples-amplitude}
\end{equation}
The partitioned triples energy can then be expressed as
\begin{equation}
    E_{\mathrm{(T)}}^F
    =-\frac{1}{3}H_3^F:(\mathcal P^F\mathcal C u^F).
    \label{eq:triples-energy}
\end{equation}
where $\mathcal C$ is a spin-adapted permutation operator, and $\mathcal P^F$ applies the central-LO projector to the third occupied index,
\begin{equation}
    (\mathcal P^F X)_{ijk}^{abc}
    =\sum_lP_{kl}^FX_{ijl}^{abc}.
\end{equation}
Since $\mathcal P^F$ does not generally commute with $(\mathcal A_3^F)^{-1}$, the placement of the denominator weighting relative to the LO projection is part of the definition of the partitioned triples energy. The explicit definitions of the triples intermediates and permutation operator, as well as the relationship between different definitions of the partitioned triples energy,~\cite{rolik2013efficient,nagy2017triples,ye2024periodic,zhang2024performant} are given in Sec.~S1 of the SM.

\subsubsection{MP2 correction}

To approximately account for the correlation energy neglected by LNO truncation, we introduce the MP2 correction
\begin{equation}
    \Delta E_{\mathrm{MP2}}
    =E_{\mathrm{MP2}}^{\mathrm{global}}
    -\sum_F E_{\mathrm{MP2}}^F,
    \label{eq:lno-mp2-energy}
\end{equation}
and the resulting composite correlation energy is
\begin{equation}
    E_{\mathrm{corr}}^{\mathrm{comp}}
    =E_{\mathrm{corr}}+\Delta E_{\mathrm{MP2}}.
    \label{eq:composite-energy}
\end{equation}
Here, $E_{\mathrm{MP2}}^{\mathrm{global}}$ and $E_{\mathrm{MP2}}^F$ are the canonical and partitioned fragment MP2 correlation energies, respectively. The fragment MP2 amplitudes are determined from the same orbital-invariant amplitude equations as in Eq.~\eqref{eq:mp2-residual}, with the molecular Hamiltonian replaced by the fragment Hamiltonian. In the semicanonical fragment basis, these amplitudes are given by
\begin{equation}
    m_{ij}^{F,ab}
    =\frac{g_{ijab}^F}
    {\epsilon_i^F+\epsilon_j^F-\epsilon_a^F-\epsilon_b^F}.
\end{equation}
The partitioned fragment and canonical MP2 correlation energies are
\begin{align}
    E_{\mathrm{MP2}}^F
    &=\sum_{ikjab}P_{ik}^F\widetilde g_{ijab}^Fm_{kj}^{F,ab},\nonumber\\
    E_{\mathrm{MP2}}^{\mathrm{global}}
    &=\sum_{ijab}
    \left[2(ia|jb)-(ib|ja)\right]m_{ij}^{ab},
    \label{eq:fragment-mp2-energy}
\end{align}
where the orbital indices in the two expressions refer to the semicanonical fragment and molecular MO bases, respectively.

In the absence of LNO truncation, summation of the fragment CCSD(T) contributions recovers the canonical CCSD(T) correlation energy, and the MP2 correction vanishes.

\subsection{Correlation Lagrangian}\label{sec:lagrangian}

The LNO-CCSD(T) correlation energy depends directly or indirectly on the molecular orbitals, localization transformation, molecular MP2 amplitudes, retained LNO spaces, and fragment correlation amplitudes. Since the correlation energy is not stationary with respect to all electronic variables, its analytical derivative contains contributions from both the explicit integral derivatives and the response of the electronic variables to nuclear displacements. We formulate the corresponding response equations using a stationary correlation Lagrangian constructed from the electronic equations introduced in Secs.~\ref{sec:notation} and \ref{sec:energy}. For clarity, we present the gradient derivation for LNO-CCSD(T) employing PM localization without the MP2 correction or the frozen-core approximation. Extensions to Boys localization,~\cite{foster1960canonical,pinski2019analytical,lee2021analytical} the MP2 correction,~\cite{pulay1986orbital,jorgensen1988moller} and the frozen-core approximation~\cite{baeck1997analytic} are described in Sec.~S2 of the SM.

\subsubsection{Independent electronic variables and orbital parameterizations}

As discussed in Sec.~\ref{sec:energy}, the principal sequence for determining the electronic quantities entering the LNO-CCSD(T) correlation energy is
\begin{equation}
    C\rightarrow(W,m)
    \rightarrow(w^F,O_r^F,V_r^F)
    \rightarrow B^F
    \rightarrow\bm t^F
    \rightarrow u^F,
    \label{eq:forward-dependencies}
\end{equation}
where the fragment Hamiltonians depend on both the molecular Hamiltonian and the fragment orbital transformations. The electronic variables are subject to the stationarity and amplitude equations introduced in Secs.~\ref{sec:notation} and \ref{sec:energy}, as well as the orthonormality conditions of the molecular and fragment orbitals. To construct the correlation Lagrangian in terms of independent electronic variables, we first parameterize the allowed orbital variations.

The molecular orbital variation is written as
\begin{equation}
    \delta C=C\delta\mathcal U,\qquad
    \delta\mathcal U=\delta K_{\mathrm H}-\frac{1}{2}\delta s,
    \label{eq:orbital-response-param}
\end{equation}
where $\delta K_{\mathrm H}$ is an antisymmetric matrix of HF orbital rotations and $\delta s=C^{\mathsf T}\delta SC$. This parameterization satisfies the orthonormality condition to first order, $\delta\mathcal U+\delta\mathcal U^{\mathsf T}=-\delta s$. Rotations within the occupied and virtual spaces correspond to changes in the orbital representation. We therefore set $\delta K_{\mathrm H,oo}=\delta K_{\mathrm H,vv}=0$, leaving the elements of $\delta K_{\mathrm H,vo}$ as the independent HF orbital variables. Although the molecular orbitals are canonical at the reference geometry, the perturbed orbitals are consequently noncanonical. The molecular MP2 amplitudes in this representation are governed by the orbital-invariant equations in Eq.~\eqref{eq:mp2-residual}.

The variation of the localization transformation is parameterized as
\begin{equation}
    \delta W=W\delta\kappa,\qquad
    \delta\kappa^{\mathsf T}=-\delta\kappa,
    \label{eq:lo-response}
\end{equation}
which preserves the orthogonality of $W$ to first order. The corresponding variation of the localized orbitals is $\delta L=(\delta C_o)W+C_o\delta W$, and the variation of the central-LO coefficients $\delta w^F$ is given by the $F$th column of $\delta W$. The independent localization variables are the elements $\delta\kappa_{kl}$ with $k>l$.

For the LNO spaces, rotations within the retained or discarded subspaces merely change the orbital representation without altering the fragment correlation space. Only rotations between the retained and discarded subspaces constitute independent LNO variables. We denote these rotations by $\delta K_{\eta,dr}^F=(U_{\eta d}^F)^{\mathsf T}\delta U_{\eta r}^F$, where $\eta=o,v$. The fragment label is suppressed in the following orbital variations. The occupied LNOs are additionally constrained to be orthogonal to the central LO, giving the differentiated orthogonality condition $w^{\mathsf T}\delta O_r=-(\delta w)^{\mathsf T}O_r$. Using the completeness relations in Eq.~\eqref{eq:lno-completeness} and choosing the rotations within the retained subspaces to vanish, we obtain
\begin{align}
    \delta O_r&=U_{od}\delta K_{o,dr} - w(\delta w)^{\mathsf T}O_r,\nonumber\\
    \delta V_r&=U_{vd}\delta K_{v,dr}.
    \label{eq:retained-lno-response}
\end{align}
The second term in the occupied LNO variation accounts for the motion of the orthogonal complement of the central LO. Together with $\delta w^F$, these variations determine the fragment orbital transformation derivative $\delta B^F$.

For the fragment correlation response, we similarly employ noncanonical perturbed orbitals by holding the semicanonicalization transformation $U^{\mathrm{sc},F}$ fixed under the variation. Consequently, $\delta\overline B^F=(\delta B^F)U^{\mathrm{sc},F}$, and the fragment Fock matrix variation in the semicanonical reference basis is given by
\begin{equation}
    \delta\overline f^F
    =(U^{\mathrm{sc},F})^{\mathsf T}
    \delta f^F U^{\mathrm{sc},F},
    \label{eq:semicanonical-fock-response}
\end{equation}
with the ERI variation transformed analogously. Since $U_o^{\mathrm{sc},F}$ is held fixed, Eq.~\eqref{eq:fragment-lo-projector} gives $\delta P^F=0$. The central LO remains the first column of the occupied block of $B^F$, and its variation is therefore accounted for through $\delta B^F$. The perturbed fragment Fock matrix generally contains off-diagonal elements within the occupied and virtual blocks, which are accounted for through the orbital-invariant amplitude equations and triples denominator operator. The relationship between canonical and noncanonical perturbed orbital representations is discussed in Sec.~S3.A of the SM.~\cite{scuseria1991analytic,lee1991analytic,liu2021analytic}

We collect the independent electronic variables into a vector $\bm\xi$, whose infinitesimal variation is
\begin{equation}
    \delta\bm\xi=
    \begin{pmatrix}
        \delta\bm k_{\mathrm H}\\
        \delta\bm\kappa\\
        \delta\bm m\\
        \delta\bm k_{\mathrm N}\\
        \delta\bm a
    \end{pmatrix}.
    \label{eq:electronic-response-vector}
\end{equation}
Here, $\delta\bm k_{\mathrm H}$ collects the elements of the independent HF rotation block $\delta K_{\mathrm H,vo}$, $\delta\bm\kappa$ collects the independent LO rotations $\delta\kappa_{kl}$ with $k>l$, and $\delta\bm m$ denotes the variation of the molecular MP2 amplitudes. The vector $\delta\bm k_{\mathrm N}$ collects the elements of the retained--discarded rotation blocks $\delta K_{\eta,dr}^F$ over all fragments and orbital sectors, while $\delta\bm a=\{(\delta\bm t^F,\delta u^F)\}_F$ collects the variations of the fragment CCSD amplitudes and denominator-weighted triples intermediates. The independent orbital rotations are understood as local coordinates about the reference electronic solution. Partial derivatives with respect to any group of independent electronic variables are evaluated at fixed nuclear geometry, with all other independent electronic variables and any Lagrange multipliers held fixed.

The orbital orthonormality conditions are incorporated into the orbital parameterizations above and therefore do not require additional constraints in the Lagrangian. \textcolor{black}{Throughout the derivation, we assume that the dimensions of the retained LNO spaces remain unchanged under infinitesimal nuclear displacements. As the nuclear geometry changes, LNO occupation numbers may cross the fixed truncation thresholds, changing the dimensions of the retained spaces and potentially introducing discontinuities in the correlation energy. The analytical gradient describes the smooth branches of the potential energy surface at fixed retained dimensions. At geometries where the energy is discontinuous, the nuclear gradient is undefined.
}

\subsubsection{Stationary Lagrangian and \texorpdfstring{$Z$}{Z}-vector formulation}

The electronic equations determining the independent variables in Eq.~\eqref{eq:electronic-response-vector} can be written collectively as
\begin{equation}
    \bm R(\bm\xi,x)=
    \begin{pmatrix}
        \bm R_{\mathrm H}\\
        \bm R_{\mathrm L}\\
        \bm R_{\mathrm M}\\
        \bm R_{\mathrm N}\\
        \bm R_{\mathrm T}
    \end{pmatrix}
    =0,
    \label{eq:electronic-residuals}
\end{equation}
where $x$ denotes a Cartesian nuclear coordinate and the individual residual blocks are
\begin{align}
    \bm R_{\mathrm H}&=\{f_{ai}\}_{ai},\nonumber\\
    \bm R_{\mathrm L}&=\{r_{kl}\}_{k>l},\nonumber\\
    \bm R_{\mathrm M}&=\mathcal D_2m-g,\nonumber\\
    \bm R_{\mathrm N}&=
    \left\{(U_{\eta d}^F)^{\mathsf T}
    M_\eta^FU_{\eta r}^F\right\}_{F,\eta},\nonumber\\
    \bm R_{\mathrm T}&=
    \left\{(\bm R^F,\mathcal A_3^Fu^F-W_3^F)\right\}_F.
    \label{eq:electronic-residual-blocks}
\end{align}
The subscripts $\mathrm H$, $\mathrm L$, $\mathrm M$, $\mathrm N$, and $\mathrm T$ denote the HF, localization, molecular MP2, LNO, and fragment amplitude equations, respectively. These equations are solved sequentially in the evaluation of the LNO-CCSD(T) correlation energy.

Direct differentiation of the correlation energy with respect to a nuclear coordinate $x$ gives
\begin{equation}
    E_{\mathrm{corr}}^x
    =\frac{\partial E_{\mathrm{corr}}}{\partial x}
    +\left(\nabla_{\bm\xi}E_{\mathrm{corr}}\right)^{\mathsf T}
    \bm\xi^x.
    \label{eq:direct-energy-derivative}
\end{equation}
The first term accounts for the explicit nuclear-coordinate dependence of the AO Hamiltonian integrals and overlap matrix at fixed independent electronic variables, whereas the second term accounts for the response of these variables. Differentiation of the electronic equations in Eq.~\eqref{eq:electronic-residuals} yields the coupled-perturbed equations
\begin{equation}
    \bm J\bm\xi^x
    =-\frac{\partial\bm R}{\partial x},
    \qquad
    \bm J=\frac{\partial\bm R}{\partial\bm\xi},
    \label{eq:general-cp}
\end{equation}
where $\bm J$ is the Jacobian of the electronic equations. Although Eq.~\eqref{eq:direct-energy-derivative} provides a formally exact derivative, its direct evaluation requires solving the coupled-perturbed equations for each nuclear coordinate.

To avoid solving the coupled-perturbed equations separately for each nuclear coordinate, we introduce the correlation Lagrangian\begin{equation}
    \mathcal L_c(\bm\xi,\bm z;x)
    =E_{\mathrm{corr}}(\bm\xi,x)
    +\bm z^{\mathsf T}\bm R(\bm\xi,x),
    \label{eq:corr-lagrangian}
\end{equation}
where $\bm z$ denotes the Lagrange multipliers associated with the electronic equations. Stationarity with respect to $\bm z$ recovers the electronic equations, $\nabla_{\bm z}\mathcal L_c=\bm R=0$, while stationarity with respect to $\bm\xi$ gives the $Z$-vector equations
\begin{equation}
    \bm J^{\mathsf T}\bm z
    =-\nabla_{\bm\xi}E_{\mathrm{corr}}.
    \label{eq:adjoint}
\end{equation}

Since the Lagrangian equals the correlation energy when the electronic equations are satisfied, its total derivative with respect to $x$ is
\begin{equation}
    E_{\mathrm{corr}}^x = \frac{d\mathcal L_c}{dx} =\frac{\partial\mathcal L_c}{\partial x} + \left(\nabla_{\bm\xi}\mathcal L_c\right)^{\mathsf T} \bm\xi^x + \left(\nabla_{\bm z}\mathcal L_c\right)^{\mathsf T} \bm z^x = \frac{\partial\mathcal L_c}{\partial x}.
    \label{eq:stationary-gradient}
\end{equation}
The last equality follows from stationarity of the Lagrangian with respect to both the electronic variables and the multipliers. Unlike the coupled-perturbed equations in Eq.~\eqref{eq:general-cp}, the $Z$-vector equations in Eq.~\eqref{eq:adjoint} are independent of the nuclear perturbation and need to be solved only once at a given geometry. 

For LNO-CCSD(T), it is convenient to first introduce the Lagrangian associated with each fragment following the conventional CCSD(T) Lagrangian formulation~\cite{hald2003lagrangian}
\begin{equation}
    \mathcal L_F = E_{\mathrm{CCSD}}^F + E_{\mathrm{(T)}}^F +(\bm\lambda^F)^{\mathsf T}\bm R^F + \frac{1}{3}Z_3^F:(\mathcal A_3^Fu^F-W_3^F),
    \label{eq:fragment-lagrangian}
\end{equation}
where $\bm\lambda^F$ and $Z_3^F$ are the multipliers associated with the fragment CCSD amplitudes and denominator-weighted triples intermediate, respectively. 

Combining the fragment Lagrangians with the remaining electronic constraints gives the correlation Lagrangian
\begin{align}
    \mathcal L_c={}&
    \sum_F\mathcal L_F
    +\sum_{F,\eta}Z_{\mathrm N,\eta}^F:
    \left[(U_{\eta d}^F)^{\mathsf T}
    M_\eta^FU_{\eta r}^F\right]\nonumber\\
    &-Z_{\mathrm M}:(\mathcal D_2m-g)
    +\sum_{k>l}(Z_{\mathrm L})_{kl}r_{kl}\nonumber\\
    &+\sum_{ai}(Z_{\mathrm H})_{ai}f_{ai},
    \label{eq:full-lagrangian}
\end{align}
where $Z_{\mathrm N,\eta}^F$, $Z_{\mathrm M}$, $Z_{\mathrm L}$, and $Z_{\mathrm H}$ are the multipliers associated with the LNO, molecular MP2, localization, and HF equations, respectively. With the normalization and sign conventions adopted above, the collective multiplier vector $\bm z$ consists of $Z_{\mathrm H}$, $Z_{\mathrm L}$, $-Z_{\mathrm M}$, $\{Z_{\mathrm N,\eta}^F\}_{F,\eta}$, and $\{(\bm\lambda^F,Z_3^F/3)\}_F$, in the same order as the electronic residuals in Eq.~\eqref{eq:electronic-residuals}.

The dependencies among the electronic variables give rise to the block-lower-triangular Jacobian
\begin{equation}
    \bm J=
    \begin{pmatrix}
        A_{\mathrm H} & 0 & 0 & 0 & 0\\
        J_{\mathrm{LH}} & A_{\mathrm L} & 0 & 0 & 0\\
        J_{\mathrm{MH}} & 0 & \mathcal D_2 & 0 & 0\\
        0 & J_{\mathrm{NL}} & J_{\mathrm{NM}} & A_{\mathrm N} & 0\\
        J_{\mathrm{TH}} & J_{\mathrm{TL}} & 0 & J_{\mathrm{TN}} & A_{\mathrm T}
    \end{pmatrix},
    \label{eq:block-jacobian}
\end{equation}
where the diagonal blocks are the Jacobians of the individual electronic equations with respect to their associated variables, and the off-diagonal blocks $J_{\mathrm{AB}}=\partial\bm R_{\mathrm A}/\partial\bm\xi_{\mathrm B}$ describe the couplings between different groups of electronic variables. The zero blocks reflect the absence of direct dependence between the corresponding variables and residuals.

In particular, $A_{\mathrm N}$ and $A_{\mathrm T}$ are block-diagonal with respect to the fragments. The individual fragment amplitude Jacobian has the block structure 
\begin{equation}
    A_{\mathrm T}^F=
    \begin{pmatrix}
        \bm J^F & 0\\
        -\partial W_3^F/\partial\bm t^F & \mathcal A_3^F
    \end{pmatrix},
    \label{eq:fragment-block-jacobian}
\end{equation}
where $\bm J^F=\partial\bm R^F/\partial\bm t^F$ is the conventional fragment CCSD Jacobian and the derivatives are taken at fixed fragment Hamiltonian. The lower-triangular structure of $A_{\mathrm T}^F$ reflects the noniterative treatment of the perturbative triples contribution, which does not modify the CCSD amplitude equations.

The transpose of the Jacobian in Eq.~\eqref{eq:block-jacobian} is block-upper-triangular. Consequently, the $Z$-vector equations can be solved in reverse order, starting from the fragment amplitude and LNO multipliers, followed by the molecular MP2 and localization multipliers, and finally the HF orbital multiplier. The adjoint equations associated with different fragments can be solved independently, and their contributions to the molecular adjoint equations are accumulated before solving the latter.

In the following, we derive the $Z$-vector equations directly from the stationarity of the correlation Lagrangian in Eq.~\eqref{eq:full-lagrangian}, following the reverse solution sequence illustrated in Fig.~\ref{fig:workflow}(b).

\subsection{Electronic response equations}\label{sec:backward}

Following the reverse solution sequence established in Sec. II C, we derive the individual $Z$-vector equations by imposing stationarity of the correlation Lagrangian with respect to each group of independent electronic variables. At each stage, the remaining derivative coefficients provide the sources of subsequent adjoint equations or contribute directly to the nuclear gradient.

\subsubsection{Fragment CCSD(T) response}

We first establish stationarity of the fragment Lagrangian in Eq.~\eqref{eq:fragment-lagrangian} with respect to the amplitude variables $u^F$ and $\bm t^F$. Following the block structure of the fragment amplitude Jacobian in Eq.~\eqref{eq:fragment-block-jacobian}, we first determine the triples multiplier $Z_3^F$. Stationarity with respect to the denominator-weighted triples intermediate $u^F$ yields the triples adjoint equation
\begin{equation}
    \frac{\partial\mathcal L_F}{\partial u^F}
    =\frac{1}{3}
    \left[
    (\mathcal A_3^F)^{\mathsf T}Z_3^F
    -\mathcal C^{\mathsf T}(\mathcal P^F)^{\mathsf T}H_3^F
    \right]=0.
    \label{eq:triples-adjoint}
\end{equation}
where $u^F$ and $Z_3^F$ are formally represented as unrestricted ordered triples tensors. Since $\mathcal A_3^F$ is diagonal in the unperturbed semicanonical fragment basis, both $u^F$ and $Z_3^F$ are obtained directly using the triples denominators $\Delta_{ijkabc}^{(3),F}$.

Having established stationarity with respect to $u^F$, the remaining variation of the triples-dependent terms in the fragment Lagrangian is
\begin{equation}
    \begin{aligned}
    \delta\mathcal L_{(\mathrm T)}^F
    =-\frac{1}{3}\big[&\delta H_3^F:(\mathcal P^F\mathcal C u^F)
    +Z_3^F:\delta W_3^F\\
    &-Z_3^F:(\delta\mathcal A_3^F\,u^F)\big],
    \end{aligned}
    \label{eq:triples-tangent}
\end{equation}
where the central-LO projector is held fixed in the noncanonical perturbed orbital representation introduced in Sec.~\ref{sec:lagrangian}. The first two terms arise from the dependence of the triples intermediates on the CCSD amplitudes and fragment Hamiltonian, while the last term accounts for the Fock matrix dependence of the triples denominator operator. The triples multiplier $Z_3^F$ thus accounts for the response of $u^F$ without requiring the explicit evaluation of $\delta u^F$.

We next impose stationarity of the fragment Lagrangian with respect to the CCSD amplitudes, yielding the fragment $\Lambda$ equation
\begin{equation}
    \frac{\partial\mathcal L_F}{\partial\bm t^F} = \nabla_{\bm t^F}E_{\mathrm{CCSD}}^F + \nabla_{\bm t^F}\mathcal L_{\mathrm{(T)}}^F +(\bm J^F)^{\mathsf T}\bm\lambda^F=0.
    \label{eq:fragment-lambda}
\end{equation}
Here, the triples contribution to the source is obtained from Eq.~\eqref{eq:triples-tangent} by retaining the variations with respect to the CCSD amplitudes at fixed fragment Hamiltonian. $\bm J^F=\partial\bm R^F/\partial\bm t^F$ is the conventional fragment CCSD Jacobian.~\cite{hald2003lagrangian} The partitioning of the fragment CCSD and perturbative triples energies modifies the source of the $\Lambda$ equation but leaves the CCSD Jacobian unchanged.

Once $Z_3^F$ and $\bm\lambda^F$ have been determined, the fragment Lagrangian is stationary with respect to its amplitude variables and multipliers. Its remaining variation depends only on the fragment Hamiltonian,
\begin{equation}
    \delta\mathcal L_F
    =\gamma^F:\delta f^F+\Pi^F:\delta v^F,
    \label{eq:fragment-integral-variation}
\end{equation}
where
\begin{equation}
    \gamma^F=\frac{\partial\mathcal L_F}{\partial f^F},
    \qquad
    \Pi^F=\frac{\partial\mathcal L_F}{\partial v^F}
    \label{eq:fragment-density}
\end{equation}
are the relaxed one- and two-particle density coefficients associated with the partitioned fragment correlation energy. These coefficients play the same role as the corresponding density coefficients in canonical coupled-cluster gradient theory, with modifications arising from the partitioning of the correlation energy. They are evaluated in the semicanonical reference basis and transformed to the retained fragment basis using $U^{\mathrm{sc},F}$. The derivative coefficients are symmetrized such that $\gamma^F$ is symmetric and $\Pi^F$ possesses the eightfold permutation symmetry of the ERIs. Explicit expressions for the derivatives of the partitioned CCSD and perturbative triples energies are given in Sec.~S2.C of the SM. The derivatives of the CCSD residuals entering Eq.~\eqref{eq:fragment-density} are identical to those in conventional CCSD gradient theory.

Variation of the fragment Hamiltonian transformations in Eq.~\eqref{eq:fragment-transform} separates the fragment Lagrangian variation into contributions from the molecular Hamiltonian and the fragment orbital transformation,
\begin{equation}
    \delta\mathcal L_F
    =\Gamma^F:\delta f
    +\Pi^{F,\mathrm{MO}}:\delta v
    +\mathcal Q^F:\delta B^F,
    \label{eq:fragment-lagrangian-molecular-variation}
\end{equation}
where the Hamiltonian derivative coefficients in the molecular MO basis are
\begin{align}
    \Gamma^F&=B^F\gamma^F(B^F)^{\mathsf T},\nonumber\\
    \Pi_{pqrs}^{F,\mathrm{MO}}
    &=\sum_{p'q'r's'}
    B_{pp'}^FB_{qq'}^FB_{rr'}^FB_{ss'}^F
    \Pi_{p'q'r's'}^F,
    \label{eq:fragment-density-transform}
\end{align}
and the fragment orbital derivative coefficient is
\begin{equation}
    \mathcal Q_{pp'}^F
    =2\sum_{q'}(fB^F)_{pq'}\gamma_{p'q'}^F
    +4\sum_{q'r's'}(pq'|r's')\Pi_{p'q'r's'}^F.
    \label{eq:embed-source}
\end{equation}
Here, $(pq'|r's')$ denotes the ERI with its last three indices transformed to the retained fragment basis. The first two terms in Eq.~\eqref{eq:fragment-lagrangian-molecular-variation} contribute directly to the molecular Hamiltonian derivative coefficients, whereas the last term provides the source of the fragment orbital response considered below.

\subsubsection{Fragment orbital response}

The fragment orbital derivative coefficient $\mathcal Q^F$ accounts for the dependence of the amplitude-relaxed fragment correlation energy on the central LO and the retained occupied and virtual LNOs. According to the fragment transformation in Eq.~\eqref{eq:fragment-transformation}, the last term in Eq.~\eqref{eq:fragment-lagrangian-molecular-variation} can be decomposed as
\begin{equation}
    \mathcal Q^F:\delta B^F
    =(\mathcal Q_w^F)^{\mathsf T}\delta w^F
    +\mathcal Q_{O_r}^F:\delta O_r^F
    +\mathcal Q_{V_r}^F:\delta V_r^F,
    \label{eq:fragment-orbital-variation}
\end{equation}
where $\mathcal Q_w^F$, $\mathcal Q_{O_r}^F$, and $\mathcal Q_{V_r}^F$ denote the corresponding occupied and virtual blocks of $\mathcal Q^F$. We first establish stationarity with respect to the independent retained--discarded LNO rotations and subsequently express the remaining fragment orbital variation in terms of the central LO and molecular MP2 amplitudes.

Suppressing the fragment and orbital sector labels on the LNO quantities and writing $Z_{\mathrm N}$ for $Z_{\mathrm N,\eta}^F$, let $\mathcal Q_r$ denote the derivative coefficient associated with the retained LNOs in the corresponding molecular occupied or virtual space. At fixed central LO and molecular MP2 amplitudes, the variations of the retained and discarded LNOs under an independent retained--discarded rotation are 
\begin{equation}
    \delta_K U_r=U_d\delta K_{dr},
    \qquad
    \delta_K U_d=-U_r\delta K_{dr}^{\mathsf T}.
\end{equation}
The corresponding variation of the fragment Lagrangian is
\begin{equation}
    \delta_K\mathcal L_F
    =(U_d^{\mathsf T}\mathcal Q_r):\delta K_{dr},
    \label{eq:lno-rotation-source}
\end{equation}
while that of the LNO stationarity residual is
\begin{equation}
    \delta_K(U_d^{\mathsf T}MU_r)
    =n_d\delta K_{dr}-\delta K_{dr}n_r,
    \label{eq:lno-residual-variation}
\end{equation}
where we have used the eigenvalue equations in Eq.~\eqref{eq:retained-eigenspaces}.

Combining the fragment Lagrangian variation and the LNO constraint, stationarity with respect to the independent retained--discarded rotations yields the LNO $Z$-vector equation
\begin{equation}
    \frac{\partial\mathcal L_c}{\partial K_{dr}} = U_d^{\mathsf T}\mathcal Q_r + n_dZ_{\mathrm N}-Z_{\mathrm N}n_r=0,
    \label{eq:lno-zvector}
\end{equation}
In the LNO eigenbasis, the individual elements of the multiplier are therefore given by
\begin{equation}
    (Z_{\mathrm N})_{dr} = \frac{(U_d^{\mathsf T}\mathcal Q_r)_{dr}}
    {n_r-n_d}.
\end{equation}
Degeneracies within either retained or discarded subspace do not introduce singularities into the response equation. However, small occupation gaps across the truncation boundary in either the occupied or virtual LNO space can amplify the LNO response and lead to sharp variations in the analytical nuclear gradients.

Having established stationarity with respect to the independent retained--discarded rotations, we consider the remaining dependence of the LNO constraint on the generating matrices. Its variation can be written as
\begin{equation}
    Z_{\mathrm N}:(U_d^{\mathsf T}\delta M U_r)
    =\beta:\delta M,
\end{equation}
where the symmetric generating-matrix derivative coefficient is
\begin{equation}
    \beta=\frac{1}{2}
    \left(U_dZ_{\mathrm N}U_r^{\mathsf T}
    +U_rZ_{\mathrm N}^{\mathsf T}U_d^{\mathsf T}\right).
    \label{eq:lno-density-coefficient}
\end{equation}
For the occupied LNOs, the generating matrix $M_o=QD^oQ$ depends on both $D^o$ and the central LO through the complement projector $Q=I-ww^{\mathsf T}$. Its variation is
\begin{equation}
    \delta M_o
    =(\delta Q)D^oQ+Q(\delta D^o)Q+QD^o\delta Q,
\end{equation}
where $\delta Q=-(\delta w)w^{\mathsf T}-w(\delta w)^{\mathsf T}$. Since both the retained and discarded occupied LNOs are orthogonal to the central LO, $Q\beta_oQ=\beta_o$, giving
\begin{equation}
    \beta_o:\delta M_o
    =\beta_o:\delta D^o
    -2(\beta_oD^ow)^{\mathsf T}\delta w.
    \label{eq:occupied-lno-variation}
\end{equation}
The variations of the retained and discarded occupied LNOs along the central LO do not contribute separately to the LNO constraint, since $M_ow=0$. For the virtual LNOs, $M_v=D^v$, giving $\beta_v:\delta M_v=\beta_v:\delta D^v$.

Both generating density matrices are constructed from the projected MP2 amplitudes according to Eq.~\eqref{eq:generators}. Restoring the fragment labels, we define the projected-amplitude derivative coefficient $b^F$ through
\begin{equation}
    \beta_o^F:\delta D^{o,F}+\beta_v^F:\delta D^{v,F}
    =b^F:\delta X^F,
    \label{eq:projected-mp2-source}
\end{equation}
whose explicit expression is given in Sec.~S2.D of the SM. Using the definition $X_{jab}^F=\sum_iw_i^Fm_{ij}^{ab}$, this contribution becomes
\begin{equation}
    b^F:\delta X^F
    =\sum_{ijab}w_i^Fb_{jab}^F\delta m_{ij}^{ab}
    +(\rho_X^F)^{\mathsf T}\delta w^F,
    \label{eq:projected-amplitude-backpropagation}
\end{equation}
where
\begin{equation}
    (\rho_X^F)_i=\sum_{jab}b_{jab}^Fm_{ij}^{ab}.
    \label{eq:projected-lo-source}
\end{equation}

In addition to the central-LO dependence of the LNO-generating matrices, the motion of the occupied complement contributes to the fragment Lagrangian through the retained occupied LNOs. Substituting the occupied LNO variation in Eq.~\eqref{eq:retained-lno-response} into Eq.~\eqref{eq:fragment-orbital-variation}, we obtain the corresponding contribution
\begin{equation}
    -\mathcal Q_{O_r}^F:
    \left[w^F(\delta w^F)^{\mathsf T}O_r^F\right]
    =-(O_r^F(\mathcal Q_{O_r}^F)^{\mathsf T}w^F)^{\mathsf T}
    \delta w^F.
\end{equation}
Collecting all contributions associated with $\delta w^F$, the complete central-LO derivative coefficient is
\begin{equation}
    \rho^F
    =\mathcal Q_w^F
    -O_r^F(\mathcal Q_{O_r}^F)^{\mathsf T}w^F
    -2\beta_o^FD^{o,F}w^F
    +\rho_X^F.
    \label{eq:anchor-reverse}
\end{equation}
The four terms in Eq.~\eqref{eq:anchor-reverse} arise, respectively, from the direct dependence of the fragment Hamiltonian on the central LO, the orthogonality of the retained occupied LNOs to the central LO, the dependence of the occupied generating matrix on the complement projector, and the projection of the molecular MP2 amplitudes onto the central LO.

At this stage, stationarity has been established with respect to the fragment amplitude variables and independent LNO rotations. The remaining variation of the fragment Lagrangian and its associated LNO constraints is
\begin{align}
    &\delta\Big\{\mathcal L_F
    +\sum_\eta Z_{\mathrm N,\eta}^F:
    \left[(U_{\eta d}^F)^{\mathsf T}
    M_\eta^FU_{\eta r}^F\right]\Big\}
    \nonumber\\
    &\quad=\Gamma^F:\delta f
    +\Pi^{F,\mathrm{MO}}:\delta v\nonumber\\
    &\qquad+\sum_{ijab}w_i^Fb_{jab}^F\delta m_{ij}^{ab}
    +(\rho^F)^{\mathsf T}\delta w^F.
    \label{eq:fragment-relaxed-variation}
\end{align}
The last two terms provide the fragment contributions to the molecular MP2 and localization adjoint equations.

\subsubsection{Molecular MP2 and localization responses}

The molecular MP2 amplitudes and localization transformation are shared by all fragments. To construct the molecular MP2 adjoint source, we collect the coefficients of $\delta m$ in Eq.~\eqref{eq:fragment-relaxed-variation} over all fragments and symmetrize them under the simultaneous interchange $(i,a)\leftrightarrow(j,b)$, giving
\begin{equation}
    \mathcal B_{ijab} = \frac{1}{2}\sum_F  \left(w_i^Fb_{jab}^F+w_j^Fb_{iba}^F\right).
    \label{eq:symmetrized-mp2-source}
\end{equation}
Since $w^F$ is the $F$th column of $W$, we collect the central-LO derivative coefficients $\rho^F$ as the corresponding columns of $\rho$. Summing the last two terms of Eq.~\eqref{eq:fragment-relaxed-variation} over all fragments thus gives $\mathcal B:\delta m+\rho:\delta W$.

Including the molecular MP2 constraint in Eq.~\eqref{eq:full-lagrangian}, stationarity with respect to the molecular MP2 amplitudes yields the molecular MP2 adjoint equation
\begin{equation}
    \frac{\partial\mathcal L_c}{\partial m}
    =\mathcal B-\mathcal D_2^{\mathsf T}Z_{\mathrm M}=0, \qquad
    (Z_{\mathrm M})_{ijab}=\frac{\mathcal B_{ijab}}{\Delta_{ij}^{ab}},
    \label{eq:molecular-mp2-zvector}
\end{equation}
where the second equality follows from the diagonal form of $\mathcal D_2$ in the unperturbed canonical MO basis. 

Having established stationarity with respect to $m$, the remaining contribution from the molecular MP2 constraint is
\begin{equation}
    Z_{\mathrm M}:\delta g-Z_{\mathrm M}:(\delta\mathcal D_2\,m),
\end{equation}
where $m$ is held fixed. The corresponding contributions to the molecular ERI and Fock matrix derivative coefficients are defined by
\begin{align}
    \Pi^{\mathrm{MP2},Z_{\mathrm M}}:\delta v&=Z_{\mathrm M}:\delta g,\nonumber\\
    G^o:\delta f_{oo}+G^v:\delta f_{vv}
    &=-Z_{\mathrm M}:(\delta\mathcal D_2\,m),
    \label{eq:mp2-hamiltonian-coefficients}
\end{align}
with explicit expressions given in Sec.~S2.D of the SM.

For the localization response, using $\delta W=W\delta\kappa$ and the antisymmetry of $\delta\kappa$, the accumulated fragment contribution becomes
\begin{equation}
    \rho:\delta W
    =\sum_{k>l}
    (W^{\mathsf T}\rho-\rho^{\mathsf T}W)_{kl}
    \delta\kappa_{kl}.
\end{equation}
The corresponding variation of the localization constraint is determined by the localization Jacobian~\cite{elazhary1998analytical}
\begin{equation}
    (A_{\mathrm L})_{kl,mn}
    =\frac{\partial r_{kl}}{\partial\kappa_{mn}},
    \qquad k>l,\quad m>n,
    \label{eq:localization-jacobian}
\end{equation}
where the residuals $r_{kl}$ are defined in Eq.~\eqref{eq:lo-residual}. Combining the fragment contribution with the localization constraint, stationarity with respect to the independent LO rotations yields the localization $Z$-vector equation
\begin{equation}
    \frac{\partial\mathcal L_c}{\partial\bm\kappa}
    =[W^{\mathsf T}\rho-\rho^{\mathsf T}W]_{k>l}
    +A_{\mathrm L}^{\mathsf T}Z_{\mathrm L}=0,
    \label{eq:localization-z}
\end{equation}
where the multiplier and source are represented in the independent rotation-pair basis. The localization Jacobian is identical to that entering the conventional coupled-perturbed localization equations. Its explicit expression is given in Sec.~S2.B of the SM.

Having established stationarity with respect to $\bm\kappa$, we express the remaining variation of the localization constraint in terms of the Mulliken population matrices,
\begin{equation}
    \sum_{k>l}(Z_{\mathrm L})_{kl}\delta r_{kl}
    =\sum_A G_{\mathrm L}^A:\delta q^A,
    \label{eq:localization-population-coefficient}
\end{equation}
where the symmetric population-matrix derivative coefficients $G_{\mathrm L}^A$ are given explicitly in Sec.~S2.B of the SM. The remaining population-matrix variation is evaluated at fixed $W$. Through the dependence of $q^A=L^{\mathsf T}O_AL$ on the occupied MO coefficients and Mulliken population operators, these coefficients contribute to the molecular orbital response and the explicit overlap derivative, respectively.

The molecular MP2 and localization adjoint equations can be solved independently once their fragment sources have been accumulated, as reflected by the block structure of Eq.~\eqref{eq:block-jacobian}. Having established stationarity with respect to both $m$ and $\bm\kappa$, the only remaining independent electronic variables are the occupied--virtual HF orbital rotations.

\subsubsection{Molecular orbital response}

Having established stationarity with respect to the fragment amplitude variables, independent LNO rotations, molecular MP2 amplitudes, and localization rotations, we collect the molecular Fock matrix derivative coefficient
\begin{equation}
    \Gamma=\sum_F\Gamma^F+(G^o\oplus G^v),
    \label{eq:unrelaxed-fock-density}
\end{equation}
and the explicit molecular ERI derivative coefficient
\begin{equation}
    \Pi_{\mathrm{exp}}^{\mathrm{MO}}
    =\sum_F\Pi^{F,\mathrm{MO}}+\Pi^{\mathrm{MP2},Z_{\mathrm M}}.
    \label{eq:molecular-eri-density}
\end{equation}
Including the HF constraint, the remaining variation of the correlation Lagrangian is
\begin{align}
    \delta\mathcal L_c={}&
    \Gamma:\delta f
    +\Pi_{\mathrm{exp}}^{\mathrm{MO}}:\delta v\nonumber\\
    &+\sum_A G_{\mathrm L}^A:\delta q^A
    +\sum_{ai}(Z_{\mathrm H})_{ai}\delta f_{ai},
    \label{eq:pre-hf-lagrangian-variation}
\end{align}
where the last term arises from the HF constraint.

Collecting the contributions from the MO coefficient variations of the first three terms in Eq.~\eqref{eq:pre-hf-lagrangian-variation}, we define the molecular orbital derivative coefficient $\mathcal M$ through
\begin{equation}
    \mathcal M:\delta\mathcal U
    =\Gamma:\delta_C f
    +\Pi_{\mathrm{exp}}^{\mathrm{MO}}:\delta_C v
    +\sum_A G_{\mathrm L}^A:\delta_C q^A,
    \label{eq:orbital-source-complete}
\end{equation}
where $\delta_C$ denotes the formal variation with respect to the MO coefficients, $\delta C=C\delta\mathcal U$, at fixed AO integrals, overlap matrix, and other independent electronic variables. In particular, $\delta_C f$ includes the variation of the AO Fock matrix arising from the occupied density response in addition to that of the AO-to-MO transformation. The explicit expression of $\mathcal M$ is given in Sec.~S2.E of the SM.

To establish stationarity with respect to the independent HF orbital rotations, we consider variations at fixed nuclear geometry. Thus, $\delta S=0$ and the orbital parameterization in Eq.~\eqref{eq:orbital-response-param} reduces to $\delta\mathcal U=\delta K_{\mathrm H}$. Using the antisymmetry of $\delta K_{\mathrm H}$ and retaining only the independent occupied--virtual rotations, we obtain
\begin{equation}
    \mathcal M:\delta K_{\mathrm H}
    =(\mathcal M_{vo}-\mathcal M_{ov}^{\mathsf T})
    :\delta K_{\mathrm H,vo}.
\end{equation}
Including the contribution from the HF constraint, stationarity with respect to the independent occupied--virtual rotations yields the HF $Z$-vector equation
\begin{equation}
    \frac{\partial\mathcal L_c}{\partial K_{\mathrm H,vo}}
    =\mathcal M_{vo}-\mathcal M_{ov}^{\mathsf T}
    +A_{\mathrm H}^{\mathsf T}Z_{\mathrm H}=0,
    \label{eq:last-adjoints}
\end{equation}
where $A_{\mathrm H}$ is the HF orbital Jacobian, whose explicit expression is given in Sec.~S2.A of the SM. The structure of this equation is identical to that in conventional correlated energy derivative theory,\cite{salter1989analytic} with the source incorporating the additional response contributions specific to the LNO-CCSD(T) correlation energy.

The solution of Eq.~\eqref{eq:last-adjoints} establishes stationarity of the correlation Lagrangian with respect to all independent electronic variables. The nuclear gradient can therefore be evaluated from the explicit derivative of the stationary correlation Lagrangian, as described below.

\subsection{Evaluation of the nuclear gradient} \label{sec:integral-assembly}

\subsubsection{Conventional formulation}

Having determined all multipliers entering the correlation Lagrangian in Eq.~\eqref{eq:full-lagrangian}, we evaluate the nuclear gradient from the explicit derivative of the stationary Lagrangian according to Eq.~\eqref{eq:stationary-gradient}. We first incorporate the contribution from the HF constraint in Eq.~\eqref{eq:pre-hf-lagrangian-variation} into the molecular Fock matrix derivative coefficient,
\begin{equation}
    \Gamma_{\mathrm{rel}}
    =\Gamma+\frac{1}{2}
    \begin{pmatrix}
        0&Z_{\mathrm H}^{\mathsf T}\\
        Z_{\mathrm H}&0
    \end{pmatrix},
    \label{eq:relaxed-fock-density}
\end{equation}
where $\Gamma$ is defined in Eq.~\eqref{eq:unrelaxed-fock-density}. The variation of the stationary correlation Lagrangian can then be written as
\begin{equation}
    \delta\mathcal L_c
    =\Gamma_{\mathrm{rel}}:\delta f
    +\Pi_{\mathrm{exp}}^{\mathrm{MO}}:\delta v
    +\sum_A G_{\mathrm L}^A:\delta q^A,
    \label{eq:stationary-lagrangian-variation}
\end{equation}
where $\Pi_{\mathrm{exp}}^{\mathrm{MO}}$ is defined in Eq.~\eqref{eq:molecular-eri-density}. At stationarity, the independent electronic variations do not contribute to $\delta\mathcal L_c$, leaving only the explicit variations of the one-electron Hamiltonian, AO ERIs, and overlap matrix, whose derivative coefficients are determined below.

At fixed MO coefficients, the variation of the molecular Fock matrix arises from the one-electron Hamiltonian and AO ERIs. Transformation of $\Gamma_{\mathrm{rel}}$ to the AO basis gives the relaxed correlation contribution to the one-particle density matrix,
\begin{equation}
    D=C\Gamma_{\mathrm{rel}}C^{\mathsf T}.
    \label{eq:relaxed-one-particle-density}
\end{equation}
The correlation contribution to the two-particle density coefficient consists of two terms,
\begin{equation}
    \Pi=\Pi_{\mathrm{exp}}+\Pi_{\mathrm{JK}},
    \label{eq:relaxed-two-particle-density}
\end{equation}
where $\Pi_{\mathrm{exp}}$ is the AO representation of $\Pi_{\mathrm{exp}}^{\mathrm{MO}}$, and
\begin{equation}
    (\Pi_{\mathrm{JK}})_{\mu\nu\lambda\sigma}
    =\mathcal S_8\left[
    2D_{\mu\nu}d_{\lambda\sigma}
    -D_{\mu\sigma}d_{\nu\lambda}
    \right]
    \label{eq:fock-completion}
\end{equation}
arises from the ERI dependence of the molecular Fock matrix in Eq.~\eqref{eq:rhf-parent}. Here, $\mathcal S_8$ denotes normalized eightfold ERI symmetrization. This separation distinguishes the direct dependence of the correlation Lagrangian on the ERIs from its indirect dependence through the molecular Fock matrix.

The overlap derivative enters the correlation Lagrangian through the overlap-induced variation of the MO coefficients in Eq.~\eqref{eq:orbital-response-param} and the explicit overlap dependence of the Mulliken population operators. The complete molecular orbital derivative coefficient $\mathcal M_{\mathrm{rel}}$, including the contribution from the HF constraint, is obtained by replacing $\Gamma$ with $\Gamma_{\mathrm{rel}}$ in Eq.~\eqref{eq:orbital-source-complete}. Collecting the molecular orbital and localization contributions gives the correlation contribution to the energy-weighted density matrix,
\begin{equation}
    W_E=\frac{1}{4}C
    \left(\mathcal M_{\mathrm{rel}}
    +\mathcal M_{\mathrm{rel}}^{\mathsf T}\right)
    C^{\mathsf T}
    -\frac{1}{2}\sum_A
    (I_AD_{\mathrm L}^A+D_{\mathrm L}^AI_A),
    \label{eq:pm-energy-weighted-density}
\end{equation}
where $D_{\mathrm L}^A=LG_{\mathrm L}^AL^{\mathsf T}$. The derivation of the two contributions to $W_E$ is given in Sec.~S2.E of the SM.

The variation of the stationary correlation Lagrangian can therefore be expressed entirely in terms of AO integral and overlap variations. The correlation contribution to the nuclear gradient is
\begin{equation}
    E_{\mathrm{corr}}^x
    =D:h^x-W_E:S^x+\Pi:(v^{\mathrm{AO}})^x.
    \label{eq:gradient-conventional}
\end{equation}
The resulting expression has the same form as that of canonical coupled-cluster gradients, with the additional response contributions introduced by the LNO approximation incorporated into the relaxed derivative coefficients. These coefficients are independent of the nuclear perturbation and need to be determined only once at a given geometry. The total nuclear gradient is obtained by adding the conventional RHF gradient, including the nuclear repulsion contribution.

The total relaxed one-particle density matrix $D_{\mathrm{tot}}=2d+D$ also enables the evaluation of first-order molecular properties associated with external one-electron perturbations, such as the molecular dipole moment. 

\subsubsection{Density-fitted formulation}\label{sec:df-formulation}

The gradient formulation above can be extended to density-fitted (DF) ERIs in close analogy to previous formulations of DF-HF, DF-MP2, and DF-CCSD(T) analytical gradients.~\cite{bostrom2013analytical,weigend1997ri,bozkaya2014derivation,bozkaya2017analytic} We employ separate auxiliary basis sets for the construction of the HF Fock matrix (JK fitting) and the correlation integrals entering the molecular MP2 and fragment CCSD(T) calculations (RI fitting). For a given auxiliary basis set $K=\mathrm{JK},\mathrm{RI}$, the ERIs are approximated as
\begin{equation}
    v_K=T_KV_K^{-1}T_K^{\mathsf T},
    \label{eq:df-eri}
\end{equation}
where $(T_K)_{\mu\nu,P}=(\mu\nu|P)_K$ and $(V_K)_{PQ}=(P|Q)_K$ are the three-center integral matrix and auxiliary Coulomb metric, respectively, and $P$ and $Q$ denote auxiliary basis functions.

The separation of the ERI derivative coefficient into $\Pi_{\mathrm{exp}}$ and $\Pi_{\mathrm{JK}}$ in Eq.~\eqref{eq:relaxed-two-particle-density} allows the corresponding gradient contributions to be evaluated using their respective auxiliary basis sets. Defining $\Pi_{\mathrm{RI}}=\Pi_{\mathrm{exp}}$ and $\widetilde T_K=T_KV_K^{-1}$, we obtain the standard three-center and auxiliary metric derivative coefficients~\cite{bozkaya2014derivation}
\begin{equation}
    G_{3,K}=2\Pi_K\widetilde T_K,\qquad
    G_{2,K}=-\frac{1}{2}\widetilde T_K^{\mathsf T}G_{3,K},
    \label{eq:df-coeff}
\end{equation}
where the contractions run over all ordered AO pairs. The correlation contribution to the nuclear gradient in the DF representation is therefore
\begin{equation}
    E_{\mathrm{corr}}^x
    =D:h^x-W_E:S^x
    +\sum_{K=\mathrm{JK},\mathrm{RI}}
    \left(G_{3,K}:T_K^x+G_{2,K}:V_K^x\right).
    \label{eq:gradient}
\end{equation}
The total nuclear gradient is obtained by adding the RHF gradient evaluated using the same JK-fitting approximation.

In the DF formulation, the RI-fitting contributions to $G_{3,K}$ and $G_{2,K}$ can be evaluated directly from the fragment two-particle density coefficients and the molecular MP2 multiplier, whereas the JK-fitting contributions are constructed from the HF and relaxed correlation one-particle density matrices. The contracted three-center derivative coefficients can also be used to evaluate the fragment and molecular orbital derivative coefficients in Eqs.~\eqref{eq:embed-source} and \eqref{eq:orbital-source-complete}. These expressions avoid the explicit construction of molecular four-index density coefficients and mixed molecular--fragment four-index ERIs. The detailed derivations are given in Sec.~S4 of the SM.

\section{Implementation}\label{sec:implementation}

\subsection{Computational procedure}\label{sec:computational-implementation}

The present implementation is developed as an extension to the \textsc{PySCF} quantum chemistry package,\cite{sun2018pyscf,sun2020developments,sun2026framework} which provides the molecular HF reference, orbital localization, integral evaluation, and fragment CCSD solvers. The computational procedure follows the energy and $Z$-vector formulations summarized in Fig.~\ref{fig:workflow}. In addition to the formulation presented in Sec.~\ref{sec:theory}, the implementation supports the MP2 energy correction, the frozen-core approximation, and Boys localization, including their associated response contributions.

Following the RHF calculation, the localized occupied orbitals and molecular MP2 amplitudes are determined according to Eqs.~\eqref{eq:lo-residual} and \eqref{eq:mp2-amplitudes}, respectively. The molecular MP2 amplitudes are generated in blocks from the density-fitted occupied--virtual integrals, and their contributions to the LNO-generating density matrices in Eq.~\eqref{eq:generators} are accumulated before constructing and diagonalizing the LNO-generating matrices in Eq.~\eqref{eq:lno-generating-matrices}. This procedure avoids storing the complete molecular MP2 amplitude tensor.

The subsequent fragment energy and response calculations are independent across fragments. For each fragment, the Hamiltonian in Eq.~\eqref{eq:fragment-transform} is constructed and semicanonicalized, and the CCSD amplitude equations in Eq.~\eqref{eq:fragment-cc-residual} are solved. The partitioned CCSD and perturbative triples energies are evaluated according to Eqs.~\eqref{eq:weighted-cc} and \eqref{eq:triples-energy}, respectively. The perturbative triples energy and its derivative intermediates are evaluated together, allowing reuse of common tensor contractions. The triples multiplier $Z_3^F$ and CCSD multiplier $\bm\lambda^F$ are determined from Eqs.~\eqref{eq:triples-adjoint} and \eqref{eq:fragment-lambda}, respectively.

The resulting fragment Hamiltonian derivative coefficients are used to accumulate the molecular Fock matrix and RI-fitting derivative coefficients and to construct the fragment orbital derivative coefficient in Eq.~\eqref{eq:embed-source}. The fragment orbital derivative coefficient provides the source of the LNO adjoint equation, Eq.~\eqref{eq:lno-zvector}, whose solution determines the fragment contributions to the molecular MP2 and localization responses.

After accumulating the fragment contributions, we solve the molecular MP2 and localization adjoint equations, Eqs.~\eqref{eq:molecular-mp2-zvector} and \eqref{eq:localization-z}, respectively. The molecular MP2 amplitudes are regenerated in blocks to evaluate the MP2 multipliers and the corresponding Fock matrix and RI-fitting derivative coefficients. As in the energy calculation, the blockwise contractions avoid storing the complete molecular MP2 amplitude and multiplier tensors. The RI-fitting derivative coefficients are accumulated directly from the fragment and molecular MP2 contributions without constructing molecular four-index ERIs or ERI derivative coefficients. Details of the blocked response algorithm and density-fitted contractions are given in Secs.~S5.A and S4.A of the SM, respectively.

For both the fragment perturbative triples and molecular MP2 responses, we combine canonical and noncanonical perturbed orbital representations to reduce the cost of evaluating the Fock matrix derivative coefficients.~\cite{scuseria1991analytic,lee1991analytic,liu2021analytic} Within each occupied and virtual space, we group consecutive orbitals whose adjacent energy gaps are below $10^{-5}$~hartree. We use rotational invariance to evaluate coefficients for pairs in different groups and differentiate the denominator operators directly within each group. This procedure avoids division by small orbital-energy differences without changing the analytical gradient (Sec.~S3.B of the SM).

The accumulated derivative coefficients are used to construct the molecular orbital derivative coefficient in Eq.~\eqref{eq:orbital-source-complete}, which provides the source of the HF adjoint equation, Eq.~\eqref{eq:last-adjoints}. For frozen-core calculations, the frozen--active orbital adjoint equations are solved prior to the HF adjoint equation. The HF orbital Jacobian is applied to trial vectors through density-fitted Coulomb and exchange contractions without explicitly constructing the Jacobian. Finally, the relaxed one-particle and energy-weighted density matrices and the JK-fitting derivative coefficients are constructed and, together with the previously accumulated RI-fitting derivative coefficients, contracted with the corresponding AO integral and overlap derivatives according to Eq.~\eqref{eq:gradient}. The total nuclear gradient is obtained by adding the density-fitted RHF gradient.

\subsection{Computational scaling}\label{sec:computational-scaling}

We distinguish between the computational costs of the molecular calculations and those of the individual fragment calculations. At fixed basis set quality, we assume that the numbers of occupied orbitals, virtual orbitals, primary and auxiliary basis functions, and fragments increase linearly with molecular size $N$. The leading operation counts of the principal molecular tensor contractions are summarized in Table~S2 in Sec.~S5.B of the SM.

The principal contractions in the density-fitted HF calculation, molecular three-center integral transformations, and molecular orbital derivative calculations scale at most as $O(N^4)$. The generation and projection of the molecular MP2 amplitudes and the construction of the LNO-generating matrices involve $O(N^5)$ contractions, whereas diagonalization of the generating matrices for all fragments scales as $O(N^4)$. The direct contractions for the molecular MP2 adjoint sources and the Fock matrix and RI-fitting derivative coefficients also scale as $O(N^5)$. These operation counts exclude the cost of regenerating intermediates and transferring data between blocks.

For a fragment containing $n_o^F$ occupied and $n_v^F$ virtual orbitals, with $n_v^F > n_o^F$, the dominant contractions in the CCSD amplitude and $\Lambda$ equations scale as $O\left[(n_o^F)^2(n_v^F)^4\right]$ per iteration, while those entering the perturbative triples energy and its derivatives scale as $O\left[(n_o^F)^3(n_v^F)^4\right]$. If the retained fragment dimensions and the numbers of coupled-cluster iterations become approximately independent of molecular size, the total cost of the fragment coupled-cluster energy and amplitude response calculations scales linearly with the number of fragments. The associated integral transformations and derivative accumulations, however, retain additional dependencies on the molecular orbital and auxiliary basis dimensions.

The principal molecular memory requirements arise from the three-center integrals and derivative coefficients, the LNO-generating matrices and their derivative coefficients, and the blocked molecular MP2 intermediates. Storage of the complete molecular MP2 amplitude or multiplier tensor requires $O(N^4)$ memory, whereas a block containing a fixed number of virtual orbitals requires $O(N^3)$ memory. The molecular three-center quantities and the generating matrices for all fragments also have cubic storage requirements. These estimates characterize the storage requirements of individual intermediates; the total memory requirements additionally depend on the orbital localization response, the blocking strategy, and the dimensions of the retained fragment spaces.

The present implementation therefore does not exhibit overall linear scaling, even when the fragment coupled-cluster calculations approach this limit. In particular, the fifth-order molecular contractions associated with the construction and relaxation of the LNO spaces can become the computational bottleneck for sufficiently large systems. Section~\ref{sec:scaling} examines the contributions of the molecular and fragment calculations to the total wall time as a function of system size and LNO truncation thresholds.

\section{Results}\label{sec:results}

We verified the analytical gradients against central finite differences of the total energy for water, ammonia, and formaldehyde using a displacement of $10^{-4}$~bohr. The dimensions of the retained LNO spaces remained unchanged under these displacements. Across three sets of truncation thresholds, the maximum absolute deviation was below $6\times10^{-9}$~Ha/bohr for both conventional and density-fitted ERIs, with and without the MP2 correction. Computational details and convergence criteria are given in Sec.~S6 of the SM, and the finite-difference validation
is presented in Sec.~S7.

\subsection{Computational performance and scaling}\label{sec:scaling}

\begin{figure*}[t]
	\centering
	\includegraphics[width=\textwidth]{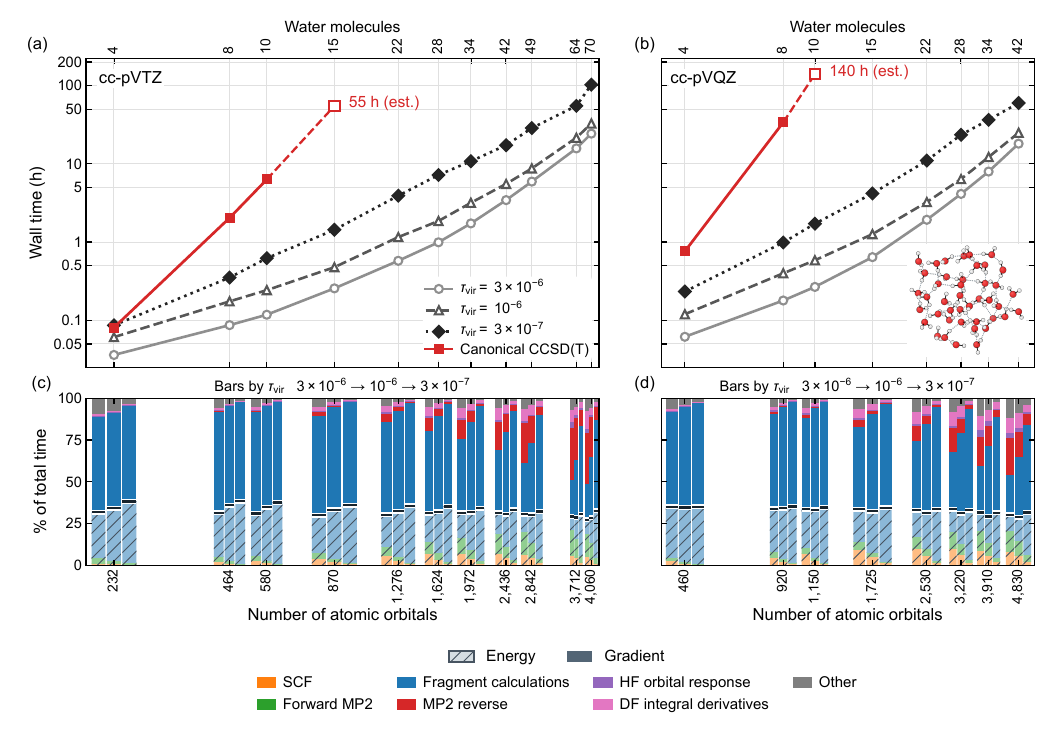}
	\caption{
    Computational performance of LNO-CCSD(T) energy and analytical nuclear gradient calculations for water clusters using (a) cc-pVTZ and (b) cc-pVQZ basis sets. The wall times are shown as a function of the number of AOs, with the corresponding numbers of water molecules indicated on the upper horizontal axes. Filled and open red squares denote measured and extrapolated canonical CCSD(T) wall times, respectively. Panels (c) and (d) show the decomposition of the total wall time into individual computational steps for the cc-pVTZ and cc-pVQZ calculations, respectively. For each system, the three bars correspond to $\tau_{\mathrm{vir}}=3\times10^{-6}$, $10^{-6}$, and $3\times10^{-7}$ from left to right, with $\tau_{\mathrm{occ}}=10\tau_{\mathrm{vir}}$. The hatched and solid regions represent the estimated energy and gradient contributions to the total wall time, respectively. All calculations were performed using a single AMD Genoa node.
    }
	\label{fig:water-scaling}
\end{figure*}

We benchmarked combined LNO-CCSD(T) energy and gradient calculations for water clusters using the cc-pVTZ and cc-pVQZ basis sets,~\cite{dunning1989gaussian} frozen core orbitals, PM localization, and the MP2 correction. We used three virtual LNO thresholds, $\tau_{\mathrm{vir}}=3\times10^{-6}$, $10^{-6}$, and $3\times10^{-7}$, with $\tau_{\mathrm{occ}}=10\tau_{\mathrm{vir}}$. Section~S8 of the SM reports complementary benchmarks for linear alkanes, fragment sizes, and peak memory use. All timings were obtained on a single AMD Genoa node with two 48-core AMD EPYC 9474F processors (96 physical cores across two NUMA domains) and 1.5~TB of memory.

Figures~\ref{fig:water-scaling}(a) and (b) show the wall times as a function of system size. With cc-pVTZ and $\tau_{\mathrm{vir}}=3\times10^{-6}$, the calculations require approximately 24~h for $(\mathrm{H}_2\mathrm{O})_{70}$ (4,060 AOs) and 36~h for $\mathrm{C}_{80}\mathrm{H}_{162}$ (4,668 AOs), with average fragment sizes of 84 and 114 active orbitals, respectively (Figs.~S1 and S2 of the SM). Tightening $\tau_{\mathrm{vir}}$ to $3\times10^{-7}$ increases the wall time for $(\mathrm{H}_2\mathrm{O})_{70}$ to approximately 100~h.

The computational advantage of LNO-CCSD(T) over canonical CCSD(T) increases substantially with system size. In the cc-pVQZ basis set, the measured wall time for the combined canonical CCSD(T) energy and gradient calculation increases from 0.8~h for $(\mathrm{H}_2\mathrm{O})_4$ to 34~h for $(\mathrm{H}_2\mathrm{O})_8$. For $(\mathrm{H}_2\mathrm{O})_{10}$, the estimated canonical wall time is 140~h, whereas the corresponding LNO-CCSD(T) calculation at $\tau_{\mathrm{vir}}=3\times10^{-7}$ requires only 1.7~h, giving an estimated 81-fold speedup.

Although the use of LNOs substantially reduces the cost of the coupled-cluster calculations, the present implementation does not exhibit linear scaling over the range of system sizes considered. At $\tau_{\mathrm{vir}}=3\times10^{-6}$ in the cc-pVTZ basis set, increasing the cluster size from 34 to 70 water molecules increases the wall time by a factor of 14, from 1.7 to 24~h, whereas the average fragment size increases by only 15\%. To understand the origin of the superlinear scaling, we examine the decomposition of the total wall time shown in Figs.~\ref{fig:water-scaling}(c) and (d).

For relatively small systems, the computational cost is dominated by the fragment coupled-cluster energy and response calculations. At $\tau_{\mathrm{vir}}=3\times10^{-6}$ in the cc-pVTZ basis set, the fraction of the total wall time spent on the fragment calculations decreases from 84\% for $(\mathrm{H}_2\mathrm{O})_4$ to 29\% for $(\mathrm{H}_2\mathrm{O})_{70}$. Meanwhile, the molecular MP2 calculations associated with the construction and relaxation of the LNO spaces become increasingly expensive, accounting for 42\% of the total wall time for $(\mathrm{H}_2\mathrm{O})_{70}$. This shift in the computational bottleneck reflects the relatively slow growth of the fragment orbital spaces and the fifth-order scaling of the molecular MP2 calculations.

The computational cost also depends strongly on the LNO truncation thresholds and the basis set size. For $(\mathrm{H}_2\mathrm{O})_{42}$, the wall times are 3.4, 5.5, and 17~h in the cc-pVTZ basis set at $\tau_{\mathrm{vir}}=3\times10^{-6}$, $10^{-6}$, and $3\times10^{-7}$, respectively. Increasing the basis set to cc-pVQZ increases the corresponding wall times to 18, 25, and 60~h. Although this increase in basis set size nearly doubles the number of AOs, the average number of active orbitals per fragment increases by only approximately 30\% at all three truncation thresholds (Fig.~S2 of the SM). The relative increase in computational cost upon enlarging the basis set is greater at $\tau_{\mathrm{vir}}=3\times10^{-6}$, consistent with the larger relative contribution of the molecular calculations when the fragment orbital spaces are more strongly truncated.

The peak memory usage exhibits a similar crossover from a threshold-dependent regime for small systems to a nearly threshold-independent regime for large systems (Sec.~S8.C of the SM). For sufficiently large systems, the peak memory approaches the configured limit as the virtual-orbital block sizes and fragment batch sizes in the molecular MP2 energy and response calculations are automatically adjusted according to the available memory. Smaller memory budgets can be accommodated, potentially at the expense of increased computational time and disk I/O.

To quantify the computational overhead of analytical gradients, we estimated the energy-only wall times from the individual computational steps recorded during the combined energy and gradient calculations. The energy-only contribution includes the HF calculation, orbital localization, integral transformations, construction of the LNO spaces, and fragment energy calculations. Since the perturbative triples energy and its response intermediates are evaluated simultaneously, we attribute one-third of the wall time of this step to the energy calculation based on the operation counts of the dominant tensor contractions. The remaining wall time is attributed to the gradient calculation. For $(\mathrm{H}_2\mathrm{O})_{70}$ at $\tau_{\mathrm{vir}}=3\times10^{-6}$ in the cc-pVTZ basis set, the estimated energy-only wall time is 6.6~h. The combined energy and gradient calculation is thus approximately four times as expensive as the corresponding energy-only calculation.

These benchmarks, together with the results for linear alkanes presented in the SM, identify two distinct computational regimes for the present implementation. For smaller systems or calculations employing tight LNO thresholds, the computational cost is dominated by the fragment coupled-cluster calculations. In this regime, further improvements could be achieved through more efficient coupled-cluster algorithms, such as Laplace-transformed perturbative triples corrections~\cite{nagy2017triples} and stochastic tensor contractions~\cite{sun2026stochastic}. For larger systems at loose LNO thresholds, the molecular MP2 calculations become increasingly important. In this regime, the cost of constructing and differentiating the LNO spaces could be reduced through the introduction of local correlation domains~\cite{rolik2013efficient,nagy2019approaching} and compression of the auxiliary basis using natural auxiliary functions~\cite{kallay2014systematic,petrov2024analytic}.

\subsection{Accuracy and smoothness of the potential energy surfaces}\label{sec:pes-smoothness}

\begin{figure*}[t]
    \centering
    \includegraphics[width=0.94\textwidth]{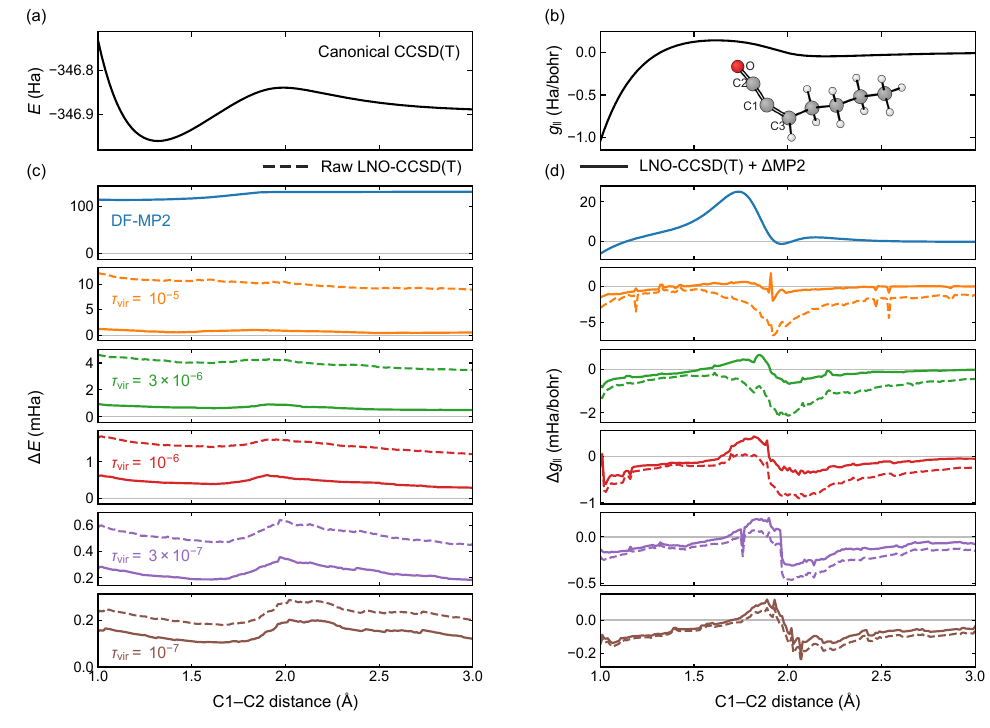}
    \caption{Accuracy and smoothness of the LNO-CCSD(T) potential energy surface along the C1--C2 stretching coordinate of $\mathrm{C_5H_{10}CCO}$. Panels (a) and (b) show the canonical CCSD(T) total energy and its derivative $g_{\parallel}$ with respect to the C1--C2 distance $R$, respectively. The inset in panel (b) shows the molecular structure and the definition of the stretching coordinate, rendered with \textsc{xyzrender}.~\cite{goodfellow2026graph} Panels (c) and (d) show the corresponding energy and projected gradient errors relative to canonical CCSD(T) for DF-MP2 and LNO-CCSD(T) at different virtual LNO truncation thresholds. The dashed and solid lines denote LNO-CCSD(T) results without and with the MP2 correction, respectively. The occupied LNO truncation threshold is set to $\tau_{\mathrm{occ}}=10\tau_{\mathrm{vir}}$. All calculations were performed using the cc-pVDZ basis set with frozen core orbitals.}
    \label{fig:scan}
\end{figure*}

Geometry optimization and molecular dynamics depend on the smoothness of the potential energy surface.~\cite{russ2004potential,subotnik2005smooth,mata2006calculation} As discussed in Sec.~\ref{sec:lagrangian}, the analytical gradient accounts for the relaxation of the retained LNO spaces at fixed dimensions. A change in these dimensions can introduce an energy discontinuity, even when the analytical gradients on either side are finite.~\cite{zhang2024performant,taube2008frozen} Agreement with finite differences at fixed dimensions therefore does not establish smoothness across threshold crossings.

To investigate these effects, we consider the potential energy surface of $\mathrm{C_5H_{10}CCO}$ along the C1--C2 stretching coordinate defined in Fig.~\ref{fig:scan}(b), following previous studies.~\cite{hayashi2025analytical,hayashi2026analytical} Starting from the equilibrium geometry optimized at the B3LYP-D3(BJ)/6-31G(d) level of theory, we generated a series of molecular geometries by rigidly translating the terminal CO group along the C1--C2 bond while keeping all other atoms fixed. Energy and gradient calculations were performed at 201 geometries with C1--C2 distances ranging from 1.00 to 3.00~\AA{} in increments of 0.01~\AA. To facilitate tracking of the same localization solution along the scan, we initialized each localization calculation with the localized orbitals from the preceding geometry. All calculations employed the cc-pVDZ basis set with frozen core orbitals. We considered five virtual LNO truncation thresholds, $\tau_{\mathrm{vir}}=10^{-5}$, $3\times10^{-6}$, $10^{-6}$, $3\times10^{-7}$, and $10^{-7}$, with the corresponding occupied LNO thresholds given by $\tau_{\mathrm{occ}}=10\tau_{\mathrm{vir}}$.

The canonical CCSD(T) potential energy curve and its derivative with respect to the stretching coordinate, $g_{\parallel}=dE/dR$, are shown in Figs.~\ref{fig:scan}(a) and (b), respectively. The latter is obtained by projecting the sum of the analytical nuclear gradients of the displaced carbon and oxygen atoms onto the direction of increasing $R$. The canonical potential energy curve exhibits a minimum and a local maximum at approximately 1.32 and 1.99~\AA, respectively. All LNO-CCSD(T) calculations considered here reproduce the position of the sampled minimum, irrespective of whether the MP2 correction is included.

The effects of LNO truncation are more clearly illustrated by the energy and projected gradient errors relative to canonical CCSD(T), shown in Figs.~\ref{fig:scan}(c) and (d), respectively. Without the MP2 correction, the maximum absolute energy error along the stretching coordinate decreases from 12 to 0.3~mHa as the virtual LNO truncation threshold is reduced from $10^{-5}$ to $10^{-7}$. Inclusion of the MP2 correction substantially improves the accuracy of the LNO-CCSD(T) energies, particularly at the looser thresholds. At $\tau_{\mathrm{vir}}=10^{-5}$, the maximum absolute energy error is reduced by nearly an order of magnitude, from 12 to 1.3~mHa, whereas at $\tau_{\mathrm{vir}}=10^{-7}$, it is reduced from 0.3 to 0.2~mHa. The improvement afforded by the MP2 correction is therefore most pronounced when a substantial fraction of the dynamical correlation energy is neglected by LNO truncation.

In addition to reducing the magnitude of the energy errors, the MP2 correction suppresses some of the local variations in the energy errors along the stretching coordinate, particularly at the looser LNO truncation thresholds. For example, at $\tau_{\mathrm{vir}}=10^{-5}$, the maximum absolute change in the signed energy error between adjacent geometries decreases from 0.19 to 0.09~mHa upon inclusion of the MP2 correction. This behavior is consistent with the partial cancellation of truncation errors in the fragment CCSD(T) and MP2 correlation energies. Since the MP2 correction does not alter the selection of LNOs, discontinuities associated with changes in the dimensions of the retained fragment orbital spaces may persist.

The accuracy of the analytical gradients exhibits a similar dependence on the LNO truncation thresholds. For MP2-corrected LNO-CCSD(T), the maximum absolute error in $g_{\parallel}$ decreases from 2.0 to 0.2~mHa/bohr as the virtual LNO threshold is reduced from $10^{-5}$ to $10^{-7}$. Section~S9.A of the SM reports the corresponding Cartesian force errors for selected atoms.

To examine the consistency of the gradients with the underlying energies, we compared $g_{\parallel}$ with five-point central finite differences of the total energy. The maximum absolute discrepancy is $1.6\times10^{-3}$~mHa/bohr for canonical CCSD(T) and 0.6~mHa/bohr for MP2-corrected LNO-CCSD(T) at $\tau_{\mathrm{vir}}=10^{-7}$ [Fig.~S6(b) of the SM]. A finite-difference stencil spanning a change in fragment dimension can sample an energy discontinuity that does not enter the analytical gradient at either geometry. Section~S9.B of the SM illustrates this effect between 2.72 and 2.73~\AA.

A separate source of sharp variations in the analytical gradient arises when nearly degenerate LNOs are partitioned into retained and discarded subspaces. As seen from Eq.~\eqref{eq:lno-zvector}, a small occupation difference across the truncation boundary can amplify the response of the retained LNO space. At $\tau_{\mathrm{vir}}=10^{-7}$, the largest absolute error in the analytical projected gradient occurs at $R=2.07$~\AA, coinciding with the smallest occupation gap of approximately $10^{-9}$ between retained and discarded virtual LNOs along the scan [Fig.~S6(a) and (d) of the SM]. This observation is consistent with an enhanced LNO response near the truncation boundary. One way to mitigate this sensitivity is to retain nearly degenerate LNOs as a group, as previously proposed in the context of frozen natural orbital coupled-cluster theory.~\cite{taube2008frozen} However, this strategy does not guarantee a continuous potential energy surface, as the entire group of orbitals may enter or leave the retained space upon a change in nuclear geometry.

These results demonstrate that the MP2 correction and tighter LNO truncation thresholds improve the accuracy of LNO-CCSD(T) potential energy surfaces, although even relatively tight thresholds do not guarantee continuous differentiability. This limitation is particularly relevant to the numerical evaluation of vibrational frequencies from analytical gradients and to energy conservation in molecular dynamics simulations. Related difficulties arising from electric-field-induced changes in local correlation domains have recently been reported for the numerical evaluation of polarizabilities and hyperpolarizabilities.~\cite{madriaga2025occurrence} Motivated by earlier developments of smooth local correlation methods,~\cite{subotnik2005smooth,mata2006calculation,subotnik2008limits} we are currently investigating smooth LNO truncation schemes to address both sources of irregularity.

\subsection{Equilibrium geometry and harmonic infrared spectrum of the water octamer}\label{sec:water8}

\begin{figure}[tbp]
	\centering
	\includegraphics[width=\columnwidth]{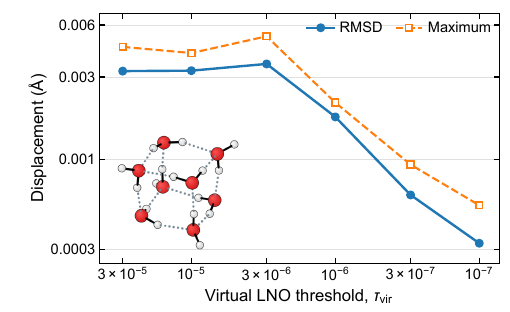}
	\caption{Root-mean-square displacement (RMSD) and maximum atomic displacement between the optimized geometries of the $D_{2d}$ water octamer obtained using MP2-corrected LNO-CCSD(T) and canonical CCSD(T) as a function of the virtual LNO truncation threshold. Calculations were performed using the aug-cc-pVTZ basis set with frozen core orbitals and $\tau_{\mathrm{occ}}=10\tau_{\mathrm{vir}}$. 
    }
	\label{fig:water-geometry}
\end{figure}

We next investigate the accuracy of LNO-CCSD(T) for equilibrium geometries and harmonic vibrational properties using the $D_{2d}$ isomer of the water octamer as a representative hydrogen-bonded molecular cluster.~\cite{miliordos2015accurate} The accurate description of its equilibrium structure and vibrational spectrum requires a balanced treatment of both intramolecular covalent bonding and intermolecular interactions. The water octamer therefore provides a useful test of the accuracy of LNO-CCSD(T) nuclear gradients for properties involving both first- and second-order derivatives of the energy.

We performed geometry optimizations using the \textsc{geomeTRIC} package~\cite{wang2016geometry} at the canonical CCSD(T) and MP2-corrected LNO-CCSD(T) levels of theory. For the latter, we considered six sets of LNO truncation thresholds with $\tau_{\mathrm{occ}}=10\tau_{\mathrm{vir}}$. All calculations employed the aug-cc-pVTZ basis set~\cite{dunning1989gaussian,kendall1992electron} with the eight oxygen $1s$ orbitals frozen. We evaluated the root-mean-square displacement (RMSD) and maximum atomic displacement of the optimized LNO-CCSD(T) geometries relative to their canonical CCSD(T) counterparts after an unweighted least-squares alignment. Figure~\ref{fig:water-geometry} shows the results for all six sets of LNO thresholds.

The optimized LNO-CCSD(T) geometries are in close agreement with the canonical CCSD(T) reference, even at relatively loose LNO truncation thresholds. For $\tau_{\mathrm{vir}}=3\times10^{-5}$, $10^{-5}$, and $3\times10^{-6}$, the RMSDs relative to the canonical geometry are all about 0.003~\AA. Although the convergence of the equilibrium geometry with respect to the LNO truncation thresholds is not strictly monotonic, further tightening of the thresholds systematically reduces the structural deviations over the range considered. At $\tau_{\mathrm{vir}}=10^{-7}$, the RMSD is reduced to $3\times10^{-4}$~\AA, with a maximum atomic displacement of $5\times10^{-4}$~\AA. These results demonstrate that the use of truncated fragment orbital spaces can reproduce canonical CCSD(T) equilibrium geometries with sub-milliangstrom accuracy at sufficiently tight LNO thresholds. 

\begin{figure*}[t]
	\centering
	\includegraphics[width=\textwidth]{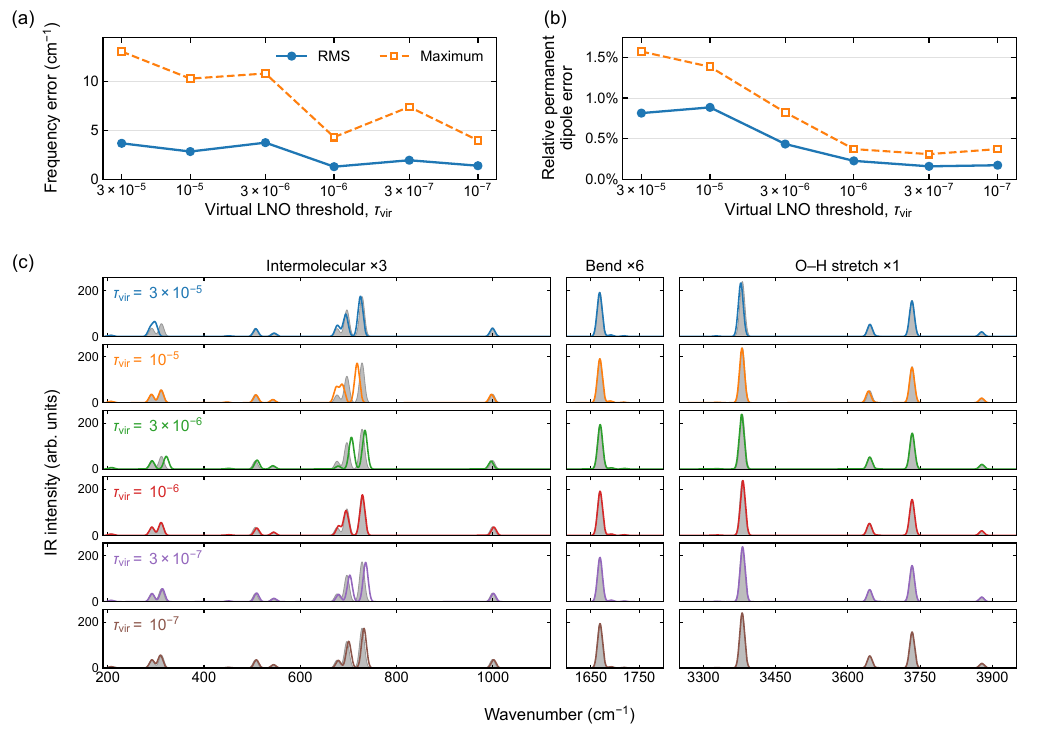}
 	\caption{Harmonic vibrational frequencies and infrared spectra of the $D_{2d}$ water octamer obtained using MP2-corrected LNO-CCSD(T) and canonical CCSD(T) with the aug-cc-pVTZ basis set and frozen core orbitals. Panels (a) and (b) show RMS and maximum errors relative to canonical CCSD(T) for harmonic frequencies and dipole moments at displaced geometries, respectively. Each row in panel (c) shows the harmonic infrared spectrum at one virtual LNO threshold (colored line) over the same canonical CCSD(T) reference (gray shading). At the two tightest thresholds, we additionally impose a minimum virtual LNO occupation gap as described in the text. Figure~S7 of the SM compares the errors with and without this criterion. The spectral intensities in the intermolecular, bending, and stretching regions are multiplied by factors of 3, 6, and 1, respectively, to facilitate comparison. The spectra are broadened using normalized Gaussian functions with a full width at half maximum of 12~cm$^{-1}$.}
	\label{fig:water-ir}
\end{figure*}

A more stringent test of the analytical gradients is provided by the calculation of the harmonic vibrational frequencies, which depend on the local curvature of the energy and are therefore sensitive to the variation of the nuclear gradients with respect to nuclear displacements. In addition, the calculation of infrared intensities requires accurate derivatives of the molecular dipole moment, providing a complementary assessment of the relaxed one-particle density matrix obtained from the present analytical gradient formalism.

We evaluated the Cartesian Hessian and dipole derivative matrices using a five-point central finite-difference formula with a step size of 0.0025~bohr, applied to the analytical nuclear gradients and molecular dipole moments obtained from the relaxed one-particle density matrix. To isolate the effects of LNO truncation from those of differences in equilibrium geometries, all derivatives were evaluated at the same symmetry-projected canonical CCSD(T) equilibrium geometry. The resulting harmonic vibrational frequencies and infrared intensities are shown in Figs.~\ref{fig:water-ir}(a) and (c), respectively. Figure~\ref{fig:water-ir}(b) compares the molecular dipole moments directly at the displaced geometries.

After mass weighting the Cartesian Hessian and projecting out the translational and rotational degrees of freedom, we obtained the 66 harmonic vibrational modes of the water octamer. The corresponding infrared intensities were evaluated from the derivatives of the molecular dipole moment with respect to the mass-weighted normal coordinates. The resulting harmonic infrared spectra, shown in Fig.~\ref{fig:water-ir}(c), comprise low-frequency intermolecular vibrations, intramolecular bending modes, and O--H stretching modes.

Figure~\ref{fig:water-ir}(a) shows the RMS and maximum absolute errors in the harmonic vibrational frequencies relative to canonical CCSD(T). For all LNO truncation thresholds considered, the RMS frequency errors remain below $4~\mathrm{cm}^{-1}$. Although the frequency errors generally decrease as the truncation thresholds are tightened, their convergence is not strictly monotonic. As discussed in Sec.~\ref{sec:pes-smoothness}, small occupation gaps between retained and discarded LNOs can enhance the response of the retained orbital spaces. The resulting variations in the analytical gradients may be further amplified upon numerical differentiation.

To mitigate this sensitivity, we enlarged the fragment virtual spaces as necessary to satisfy a minimum occupation gap criterion at the equilibrium geometry and retained the resulting fragment dimensions at all displaced geometries.~\cite{taube2008frozen} At $\tau_{\mathrm{vir}}=3\times10^{-7}$, requiring a minimum gap of 3\% of $\tau_{\mathrm{vir}}$ reduces the maximum absolute frequency error from 13 to $7~\mathrm{cm}^{-1}$. Similarly, at $\tau_{\mathrm{vir}}=10^{-7}$, a minimum gap of 2\% of $\tau_{\mathrm{vir}}$ reduces the maximum absolute error from 16 to $4~\mathrm{cm}^{-1}$. These results indicate that avoiding small occupation gaps across the LNO truncation boundary can improve the accuracy of numerically evaluated higher-order energy derivatives. The results obtained with the enlarged fragment spaces are shown in Fig.~\ref{fig:water-ir}. Even without imposing a minimum occupation gap, however, the RMS frequency errors remain below $4~\mathrm{cm}^{-1}$ for all truncation thresholds considered. A comparison of the frequency and dipole moment errors obtained with and without the minimum occupation gap criterion is provided in Fig.~S7 of the SM.

Since the permanent dipole moment of the $D_{2d}$ water octamer vanishes by symmetry at equilibrium, the dipole moments at displaced geometries primarily reflect the first-order dipole response to nuclear displacements. Figure~\ref{fig:water-ir}(b) shows the corresponding RMS and maximum relative errors with respect to canonical CCSD(T), with the RMS errors remaining below 1\% for all truncation thresholds considered. The resulting harmonic infrared spectra are compared in Fig.~\ref{fig:water-ir}(c). Overall, LNO-CCSD(T) reproduces both the peak positions and relative intensities of the canonical CCSD(T) spectrum. Particularly good agreement is observed in the intramolecular bending and O--H stretching regions, even at relatively loose truncation thresholds. The low-frequency intermolecular modes are more sensitive to LNO truncation, although the differences in peak positions and intensities generally diminish as the thresholds are tightened.

These results further illustrate the importance of PES smoothness for the evaluation of higher-order molecular properties. Although imposing a minimum occupation gap mitigates the sensitivity of the LNO response to near-degeneracies, discontinuities associated with changes in the dimensions of the retained LNO spaces may persist. The development of smooth LNO truncation schemes, discussed in Sec.~\ref{sec:pes-smoothness}, would therefore benefit both the numerical evaluation of higher-order derivatives and molecular dynamics simulations. 

An interesting direction for future work is to extend the present calculations beyond the harmonic approximation by incorporating anharmonicity and nuclear quantum effects through thermostatted ring-polymer molecular dynamics (TRPMD)~\cite{rossi2014remove}, potentially in combination with machine-learned potential energy and dipole moment surfaces.

\subsection{Transition-state optimization}\label{sec:transition-state}

\begin{figure}[tbp]
    \centering
    \includegraphics[width=\columnwidth]{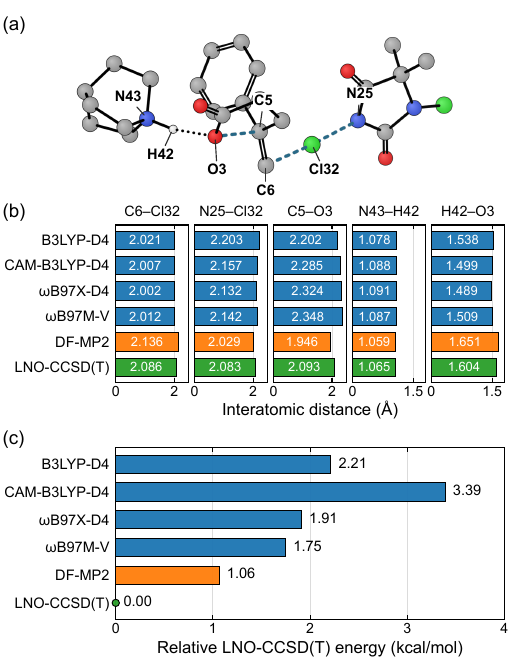}
    \caption{Transition-state optimization for the quinuclidine-catalyzed chlorolactonization of 4-phenylpent-4-enoic acid. (a) MP2-corrected LNO-CCSD(T) transition-state geometry. (b) Selected interatomic distances at the reaction center. (c) Relative electronic energies evaluated at the MP2-corrected LNO-CCSD(T)/aug-cc-pV(T+d)Z level, referenced to the LNO-CCSD(T)-optimized geometry. In (b) and (c), the method labels indicate the level of theory used for geometry optimization.}
    \label{fig:ts}
\end{figure}

Finally, we demonstrate the applicability of analytical LNO-CCSD(T) nuclear gradients to transition-state optimization by considering the quinuclidine-catalyzed chlorolactonization of 4-phenylpent-4-enoic acid. Laczk{\'o} and co-workers~\cite{laczko2025understanding} previously reported substantial deviations in the reaction barrier heights predicted by various density functional approximations (DFAs) from LNO-CCSD(T) reference values. In their study, the DFT and LNO-CCSD(T) energies were evaluated at the same DFT-optimized geometries, excluding contributions from differences in the optimized structures. The availability of analytical LNO-CCSD(T) gradients enables us to investigate this complementary source of error directly.

We consider the transition state for the \textit{anti}-addition pathway (B-ts in Ref.~\onlinecite{laczko2025understanding}), which involves chlorine transfer from 1,3-dichloro-5,5-dimethylhydantoin to the terminal carbon of the alkene, accompanied by C--O bond formation and proton transfer to quinuclidine. The molecular complex contains 63 atoms and 2,203 AOs in the aug-cc-pV(T+d)Z basis set,~\cite{dunning1989gaussian,kendall1992electron,woon1993gaussian,dunning2001gaussian} rendering a canonical CCSD(T) transition-state optimization computationally prohibitive.

The gas-phase transition-state optimization was performed using
the restricted-step partitioned rational function optimization
(RS-P-RFO) algorithm~\cite{banerjee1985search,besalu1998automatic}
as implemented in the geomeTRIC package~\cite{wang2016geometry}. We initialized the optimization with the B3LYP-D4 transition-state geometry and the approximate Hessian obtained from the preceding DFT optimization. The approximate Hessian was subsequently updated using the analytical LNO-CCSD(T) gradients. We employed MP2-corrected LNO-CCSD(T) analytical gradients with $(\tau_{\mathrm{occ}},\tau_{\mathrm{vir}})=(3\times10^{-5},3\times10^{-6})$, Boys-localized occupied orbitals, and 40 frozen core orbitals. Each energy and gradient evaluation required approximately 8.5~h on a single AMD Genoa node. The final approximate Hessian exhibits a dominant negative eigenvalue of $-79$~mHa/bohr$^2$ associated with the expected chlorolactonization reaction coordinate.
For comparison, we also optimized the transition-state geometry using DF-MP2 and four DFAs, B3LYP-D4,~\cite{becke1993density,lee1988development,stephens1994ab,caldeweyher2019generally} CAM-B3LYP-D4,~\cite{yanai2004new} $\omega$B97X-D4,~\cite{mardirossian2014wb97x,najibi2020dft} and $\omega$B97M-V.~\cite{mardirossian2016wb97m}

Figure~\ref{fig:ts}(a) shows the optimized LNO-CCSD(T) transition-state geometry, and Fig.~\ref{fig:ts}(b) compares five interatomic distances characterizing chlorine transfer, ring closure, and proton transfer. At the LNO-CCSD(T) level, the forming C6--Cl32 and breaking N25--Cl32 bonds have nearly identical lengths of 2.086 and 2.083~\AA, respectively, and the forming C5--O3 bond length is 2.093~\AA. All four DFAs predict shorter C6--Cl32 distances (2.002--2.021~\AA) and longer N25--Cl32 distances (2.132--2.203~\AA), indicating more advanced chlorine transfer. Conversely, the longer C5--O3 distances (2.202--2.348~\AA) indicate less advanced ring closure. The longer N43--H42 and shorter H42--O3 distances also indicate less advanced proton transfer to quinuclidine. DF-MP2 exhibits the opposite trends for all three processes. These results reveal a pronounced dependence of the degree of asynchronicity of the reaction on the electronic structure method.

To isolate the energetic consequences of these structural differences, we evaluated single-point electronic energies at the MP2-corrected LNO-CCSD(T)/aug-cc-pV(T+d)Z level of theory for all six optimized geometries [Fig.~\ref{fig:ts}(c)]. Relative to the LNO-CCSD(T)-optimized geometry, the DF-MP2-optimized geometry is higher in energy by 1.06~kcal/mol, whereas the DFT-optimized geometries are higher in energy by 1.75--3.39~kcal/mol. These results demonstrate that the choice of geometry optimization method can affect the LNO-CCSD(T) transition-state energy by several kcal/mol and may therefore contribute appreciably to uncertainties in calculated reaction barrier heights. \textcolor{black}{Because displacements along directions of positive and negative curvature can produce compensating energy changes near a saddle point, the relative electronic energies alone do not provide a measure of structural accuracy.}

The present calculations demonstrate the feasibility of transition-state optimization at the LNO-CCSD(T) level for molecular systems containing more than two thousand AOs. The availability of analytical nuclear gradients enables both the geometries and electronic energies of transition states to be determined at the same level of coupled-cluster theory. A comprehensive characterization of this reaction would additionally require a full vibrational analysis of the optimized stationary points, an assessment of convergence with respect to the LNO truncation thresholds and basis set size, and consideration of solvent effects.

\section{Conclusions and outlook}\label{sec:outlook}

We have derived and implemented analytical nuclear gradients for closed-shell LNO-CCSD(T) using a stationary Lagrangian formulation and the $Z$-vector approach. The formulation accounts for the response of the Hartree–Fock orbitals, localized occupied orbitals, molecular MP2 amplitudes, retained LNO spaces at fixed dimensions, and fragment coupled-cluster amplitudes. Density fitting and a blocked treatment of the molecular MP2 amplitudes and their response enable calculations on systems with several thousand AOs on a single computational node. At $\tau_{\mathrm{vir}}=3\times10^{-6}$ and $\tau_{\mathrm{occ}}=3\times10^{-5}$, combined cc-pVTZ energy and gradient calculations required approximately 24~h for $(\mathrm{H}_2\mathrm{O})_{70}$ and 36~h for $\mathrm{C}_{80}\mathrm{H}_{162}$.

Tightening the LNO truncation thresholds generally improves the accuracy of the LNO-CCSD(T) energies and analytical nuclear gradients, with the MP2 correction providing substantial improvements at loose thresholds. For the water octamer, geometry optimizations achieve sub-milliangstrom agreement with the canonical CCSD(T) equilibrium geometry at tight truncation thresholds. The combination of analytical nuclear gradients and relaxed dipole moments also enables the calculation of harmonic infrared spectra in close agreement with canonical CCSD(T), with RMS vibrational frequency errors below $4~\mathrm{cm}^{-1}$ for all thresholds considered.

We further demonstrated the feasibility of transition-state optimization for the quinuclidine-catalyzed chlorolactonization of 4-phenylpent-4-enoic acid, a system containing 63 atoms and 2,203 AOs. Differences between the transition-state geometries optimized using LNO-CCSD(T), DF-MP2, and various density functional approximations lead to variations of up to 3.39~kcal/mol in the LNO-CCSD(T) electronic energy, highlighting the importance of geometry optimization in high-accuracy studies of chemical reactions.

An important remaining challenge is to ensure the smoothness of the LNO-CCSD(T) potential energy surface, particularly for applications involving higher-order energy derivatives and molecular dynamics simulations. Motivated by earlier developments of smooth local correlation methods,~\cite{subotnik2005smooth,subotnik2008limits} we are currently investigating smooth LNO truncation schemes and their consistent analytical derivatives.

Further improvements in computational efficiency could be achieved through more efficient fragment coupled-cluster algorithms, local correlation domains, and compression of the auxiliary basis. The modular structure of the present formulation also facilitates extensions to open-shell systems and higher-order coupled-cluster methods, including LNO-CCSDT(Q).~\cite{fishman2026development,jin2026highperformance} Extending the present formulation to periodic boundary conditions would further enable coupled-cluster investigations of structural, vibrational, and dynamical properties of condensed-phase systems.

More broadly, the availability of coupled-cluster energies, analytical nuclear gradients, and relaxed dipole moments for large molecular systems opens opportunities for the development of machine-learned potential energy and dipole moment surfaces at coupled-cluster accuracy.~\cite{chmiela2018towards,beckmann2022infrared,kaser2023transfer,chen2023data,oneill2025towards,ikeda2026machine,oneill2026accurate} Such developments could extend the reach of coupled-cluster theory to large-scale simulations of molecular dynamics, chemical reactivity, and vibrational spectroscopy.

\section*{Supplementary Material}

The Supplementary Material provides additional theoretical derivations and implementation details, finite-difference validation of the analytical gradients, and supplementary results on computational performance, gradient accuracy, and potential energy surface smoothness.

\begin{acknowledgments}
This work was supported in part by NSF CSSI Grant No.~OAC-2513474 (B.H., Z.W., J.S., X.Z., S.S., and G.K.-L.C.). We thank the Scientific Computing Core at the Flatiron Institute for providing the high-performance computing resources used in this work. The Flatiron Institute is a division of the Simons Foundation.
\end{acknowledgments}

\section*{Data Availability Statement}
The data and source code supporting the findings of this study will be made publicly available upon publication of this article.

\section*{AI use declaration}
We used ChatGPT and Codex (OpenAI) to assist with equation derivations, code development, calculations, data analysis, and manuscript preparation. The models used in Codex included GPT-5.6 Sol, GPT-6 Astra, GPT-6.1 Sol, GPT-6.2 Astra, and GPT-6.3 Astra. The authors verified the code and results and take full responsibility for the content of this work.

\bibliography{Main}
\end{document}


\title{Supplementary Material for ``Local natural orbital coupled-cluster theory with gradients I: Analytical formalism and implementation''}
\author{Yu Jin}
\affiliation{Initiative for Computational Catalysis, Flatiron Institute, New York, NY 10010, USA}

\author{Bokang Hou}
\affiliation{Division of Chemistry and Chemical Engineering, California Institute of Technology, Pasadena, CA 91125, USA}
\affiliation{Marcus Center for Theoretical Chemistry, California Institute of Technology, Pasadena, CA 91125, USA}
\author{Zhenling Wang}
\affiliation{Division of Chemistry and Chemical Engineering, California Institute of Technology, Pasadena, CA 91125, USA}
\affiliation{Marcus Center for Theoretical Chemistry, California Institute of Technology, Pasadena, CA 91125, USA}
\author{Jiace Sun}
\affiliation{Division of Chemistry and Chemical Engineering, California Institute of Technology, Pasadena, CA 91125, USA}
\affiliation{Marcus Center for Theoretical Chemistry, California Institute of Technology, Pasadena, CA 91125, USA}
\author{Xing Zhang}
\affiliation{Division of Chemistry and Chemical Engineering, California Institute of Technology, Pasadena, CA 91125, USA}
\affiliation{Marcus Center for Theoretical Chemistry, California Institute of Technology, Pasadena, CA 91125, USA}
\author{Sandeep Sharma}
\affiliation{Division of Chemistry and Chemical Engineering, California Institute of Technology, Pasadena, CA 91125, USA}
\affiliation{Marcus Center for Theoretical Chemistry, California Institute of Technology, Pasadena, CA 91125, USA}
\author{Garnet Kin-Lic Chan}
\affiliation{Division of Chemistry and Chemical Engineering, California Institute of Technology, Pasadena, CA 91125, USA}
\affiliation{Marcus Center for Theoretical Chemistry, California Institute of Technology, Pasadena, CA 91125, USA}

\author{Huanchen Zhai}
\email{hzhai@flatironinstitute.org}
\affiliation{Initiative for Computational Catalysis, Flatiron Institute, New York, NY 10010, USA}

\author{Timothy C. Berkelbach}
\email{tberkelbach@flatironinstitute.org}
\affiliation{Initiative for Computational Catalysis, Flatiron Institute, New York, NY 10010, USA}
\affiliation{Department of Chemistry, Columbia University, New York, NY 10027, USA}
\maketitle

\tableofcontents
\newpage

\begin{table*}[t]
\caption{Summary of the notation used in the LNO-CCSD(T) energy and analytical gradient formulations.}
\label{tab:notation}
\centering
\begin{tabular}{@{}p{0.12\textwidth}p{0.32\textwidth}p{0.12\textwidth}p{0.32\textwidth}@{}}
\hline\hline
Symbol & Description & Symbol & Description \\
\hline
\multicolumn{2}{@{}l}{\textit{Energy formulation}} &
\multicolumn{2}{l@{}}{\textit{Response multipliers}} \\
$C,\epsilon$ & Canonical MO coefficients and energies
& $Z_3^F$ & Fragment triples multiplier \\
$L,W$ & Localized orbitals and localization transformation
& $\bm\lambda^F$ & Fragment CCSD multipliers \\
$w^F$ & Central-LO coefficients of fragment $F$
& $Z_{\mathrm N,\eta}^F$ & LNO multipliers \\
$m$ & Molecular MP2 amplitudes
& $Z_{\mathrm M}$ & Molecular MP2 multiplier \\
$X^F,\Theta^F$ & Projected and spin-adapted MP2 amplitudes
& $Z_{\mathrm L}$ & Localization multiplier \\
$D^{o,F},D^{v,F}$ & LNO generating density matrices
& $Z_{\mathrm H}$ & HF orbital multiplier \\
$M_\eta^F$ & LNO generating matrix
& & \\
$U_{\eta r}^F,U_{\eta d}^F$ & Retained and discarded LNO eigenvectors
& \multicolumn{2}{l@{}}{\textit{Derivative coefficients}} \\
$n_{\eta r}^F,n_{\eta d}^F$ & Retained and discarded LNO eigenvalues
& $\gamma^F,\Pi^F$ & Fragment Hamiltonian derivative coefficients \\
$O_r^F,V_r^F$ & Retained occupied and virtual LNOs
& $\Gamma^F,\Pi^{F,\mathrm{MO}}$ & Fragment Hamiltonian derivative coefficients in the molecular MO basis \\
$B^F,A^F$ & Fragment orbital coefficients in the MO and AO bases
& $\mathcal Q^F$ & Fragment orbital derivative coefficient \\
$U^{\mathrm{sc},F}$ & Fragment semicanonicalization transformation
& $\beta_\eta^F$ & LNO generating-matrix derivative coefficient \\
$Q^F,P^F$ & Occupied complement and central-LO projectors
& $b^F,\rho^F$ & Projected MP2 and central-LO derivative coefficients \\
$\bm t^F$ & Fragment CCSD amplitudes
& $\mathcal B,\rho$ & Molecular MP2 and localization derivative coefficients \\
$W_3^F,H_3^F$ & Connected and combined triples intermediates 
& $G^o,G^v$ & MP2 Fock matrix derivative coefficients \\
$u^F$ & Denominator-weighted fragment triples intermediate
& $G_{\mathrm L}^A$ & Localization population-matrix derivative coefficient \\
$\mathcal D_2,\mathcal A_3^F$ & MP2 and triples denominator operators
& $\Gamma,\Gamma_{\mathrm{rel}}$ & Molecular Fock matrix derivative coefficients \\
$O_A,q^A$ & Mulliken population operator and matrix
& $\mathcal M,\mathcal M_{\mathrm{rel}}$ & Molecular orbital derivative coefficients \\
$K_{\mathrm H},\kappa$ & HF and localization orbital rotations & $D,W_E$ & Relaxed correlation and energy-weighted density matrices \\
$K_{\eta,dr}^F$ & Retained--discarded LNO rotations & $\Pi$ & AO ERI derivative coefficient \\
\hline\hline
\end{tabular}
\end{table*}

\section{Partitioned perturbative triples energy}\label{sec:sm-triples}

We work in the semicanonical fragment basis and suppress the fragment label for brevity. The connected triples intermediate $W_3$ and the combined triples intermediate $H_3$, which includes the disconnected contributions, are
\begin{align}
 (W_3)_{ijk}^{abc}&=\mathscr P_6\left[\sum_e(ia|eb)t_{kj}^{ce}-\sum_m(ia|jm)t_{mk}^{bc}\right],\label{eq:sm-w3}\\
 (H_3)_{ijk}^{abc}&=(W_3)_{ijk}^{abc}+\frac12\mathscr P_6\left[(ia|jb)t_k^c+\overline f_{ck}t_{ij}^{ab}\right],\label{eq:sm-h3}
\end{align}
where $\mathscr P_6$ denotes the unnormalized sum over the six simultaneous permutations of the index pairs $(i,a)$, $(j,b)$, and $(k,c)$.

Different definitions of the partitioned (T) energy arise from the choice of the spin-adapted permutation operator and the placement of the triples denominator relative to the central-LO projection. In this work, we follow Rolik \textit{et al.}~\cite{rolik2013efficient} and employ
\begin{equation}
 (\mathcal C X)_{ijk}^{abc}=4X_{ijk}^{abc}+X_{ijk}^{bca}+X_{ijk}^{cab}-4X_{ijk}^{cba}-X_{ijk}^{acb}-X_{ijk}^{bac}.\label{eq:sm-triples-permutation}
\end{equation}
An alternative expression that treats all three occupied indices equivalently is~\cite{zhang2024performant}
\begin{equation}
 (\mathcal C_{\mathrm{sym}}X)_{ijk}^{abc}=4X_{ijk}^{abc}+X_{ijk}^{bca}+X_{ijk}^{cab}-2X_{ijk}^{cba}-2X_{ijk}^{acb}-2X_{ijk}^{bac}.\label{eq:sm-triples-permutation-sym}
\end{equation}
The two expressions yield identical canonical (T) energies but generally different fragment contributions. For a given denominator convention, averaging the fragment energies obtained with $\mathcal C$ by projecting each of the three occupied indices in turn recovers the result obtained with $\mathcal C_{\mathrm{sym}}$.

The different denominator conventions can be expressed in the common form
\begin{equation}
 E_{\mathrm{(T)}}^F(\alpha,\mathcal C')=-\frac13\left(\mathcal A_3^{-(1-\alpha)}H_3\right):\left(\mathcal P\mathcal C'\mathcal A_3^{-\alpha}W_3\right),\label{eq:sm-triples-general-partition}
\end{equation}
where $\mathcal C'$ denotes either permutation operator. The denominator may be applied to the connected intermediate ($\alpha=1$),~\cite{rolik2013efficient} the combined intermediate ($\alpha=0$),~\cite{zhang2024performant} or distributed symmetrically between the two intermediates ($\alpha=1/2$).~\cite{nagy2017triples,ye2024periodic} These conventions are equivalent in the canonical limit but generally yield different fragment contributions because $\mathcal P$ and $\mathcal A_3$ do not commute.

The formulation adopted in the main text corresponds to $\alpha=1$ and $\mathcal C'=\mathcal C$.

\section{Additional gradient expressions and extensions}\label{sec:sm-response}

\subsection{Hartree--Fock response}\label{sec:sm-hf-response}

We define the linear Coulomb and exchange map
\begin{equation}
    \mathcal G[A]_{\mu\nu}=\sum_{\lambda\sigma}A_{\lambda\sigma}\left[2(\mu\nu|\lambda\sigma)-(\mu\lambda|\sigma\nu)\right],
    \label{eq:rhf-fock-map}
\end{equation}
such that $F^{\mathrm{AO}}=h+\mathcal G[d]$. In the canonical MO basis, the HF orbital Jacobian is~\cite{salter1989analytic}
\begin{equation}
    (A_{\mathrm H})_{ai,bj}=\frac{\partial f_{ai}}{\partial(K_{\mathrm H})_{bj}}=(\epsilon_a-\epsilon_i)\delta_{ab}\delta_{ij}+4(ai|bj)-(ab|ij)-(aj|bi).
    \label{eq:hf-hessian}
\end{equation}

\subsection{Localization response}\label{sec:sm-lo-response}

\paragraph{Pipek--Mezey localization.}
For PM localization,~\cite{pipek1989fast,elazhary1998analytical} the action of the localization Jacobian $A_{\mathrm L}$ on an antisymmetric orbital rotation $\delta\kappa$ is
\begin{equation}
    (A_{\mathrm L}\delta\kappa)_{kl}=\sum_A\left[(\delta q_{ll}^A-\delta q_{kk}^A)q_{kl}^A+(q_{ll}^A-q_{kk}^A)\delta q_{kl}^A\right],\qquad k>l,
    \label{eq:sm-lo-residual-variation}
\end{equation}
where $\delta q^A=q^A\delta\kappa-\delta\kappa q^A$.

The symmetric population-matrix derivative coefficients are
\begin{align}
    (G_{\mathrm L}^A)_{kk}&=\sum_{j>k}(Z_{\mathrm L})_{jk}q_{jk}^A-\sum_{l<k}(Z_{\mathrm L})_{kl}q_{kl}^A,\label{eq:sm-lo-diagonal}\\
    (G_{\mathrm L}^A)_{kl}&=(G_{\mathrm L}^A)_{lk}=\frac12(Z_{\mathrm L})_{kl}(q_{ll}^A-q_{kk}^A),\qquad k>l.\label{eq:sm-lo-off-diagonal}
\end{align}
Varying $q^A=L^{\mathsf T}O_AL$ at fixed $W$ gives
\begin{equation}
    \left.\delta\mathcal L_c\right|_{\mathrm{LO},\,\delta W=0}=2\sum_A(O_AL G_{\mathrm L}^AW^{\mathsf T}):\delta C_o+\sum_A G_{\mathrm L}^A:(L^{\mathsf T}\delta O_AL),
    \label{eq:localization-constraint-variation}
\end{equation}
where the two terms contribute to the molecular orbital derivative coefficient and the energy-weighted density matrix, respectively.

\paragraph{Boys localization.}
For Boys localization,~\cite{foster1960canonical} the same equations apply upon replacing the Mulliken population operators $O_A$ with the three Cartesian position matrices $(r_\alpha^{\mathrm{AO}})_{\mu\nu}=\langle\mu|\hat r_\alpha|\nu\rangle$. The explicit localization contribution to the nuclear gradient becomes
\begin{equation}
    E_{\mathrm{loc,Boys}}^x=\sum_{\alpha=1}^3 D_{\mathrm L}^\alpha:(r_\alpha^{\mathrm{AO}})^x,\qquad D_{\mathrm L}^\alpha=LG_{\mathrm L}^\alpha L^{\mathsf T}.
    \label{eq:boys-explicit-gradient}
\end{equation}
This contribution replaces the explicit overlap derivative arising from Mulliken populations, leaving only the molecular orbital contribution to $W_E$.

\subsection{Fragment CCSD(T) energy derivatives}\label{sec:sm-fragment-derivatives}

We work in the semicanonical fragment basis, holding the central-LO projector fixed and suppressing the fragment label for brevity.

\paragraph{CCSD contribution.}
Defining $a_{kjab}=\sum_iP_{ik}\widetilde g_{ijab}$, the derivatives of the partitioned CCSD energy with respect to the amplitudes are
\begin{align}
    \frac{\partial E_{\mathrm{CCSD}}^F}{\partial t_k^a}&=2\sum_iP_{ik}\overline f_{ia}+\sum_{jb}(a_{kjab}+a_{jkba})t_j^b,\label{eq:sm-cc-singles-source}\\
    \frac{\partial E_{\mathrm{CCSD}}^F}{\partial t_{kj}^{ab}}&=\frac12(a_{kjab}+a_{jkba}),\label{eq:sm-cc-doubles-source}
\end{align}
where the doubles derivative is represented as a full tensor and projected onto the symmetry subspace $t_{kj}^{ab}=t_{jk}^{ba}$. The variation with respect to the fragment Hamiltonian is
\begin{equation}
    \delta_{f,v}E_{\mathrm{CCSD}}^F=2\sum_{ika}P_{ik}t_k^a\delta\overline f_{ia}+\sum_{ikjab}P_{ik}(t_{kj}^{ab}+t_k^at_j^b)\delta\widetilde g_{ijab}.
    \label{eq:sm-cc-hamiltonian-variation}
\end{equation}

\paragraph{Perturbative triples contribution.}
The amplitude and Hamiltonian derivatives arising from the triples intermediates $W_3$ and $H_3$ are obtained by differentiating Eqs.~\eqref{eq:sm-w3} and \eqref{eq:sm-h3} and contracting their variations with $-Z_3/3$ and $-\mathcal P\mathcal C u/3$, respectively, as described in Sec.~II.D.1 of the main text. The additional contribution from the Fock matrix dependence of the triples denominator operator is
\begin{equation}
    \frac13 Z_3:(\delta\mathcal A_3\,u)=G_3^o:\delta\overline f_{oo}+G_3^v:\delta\overline f_{vv},
    \label{eq:sm-triples-denominator-variation}
\end{equation}
where
\begin{align}
    (G_3^o)_{im}&=-\frac12\sum_{jkabc}\left[(Z_3^{\mathrm s})_{ijk}^{abc}u_{mjk}^{abc}+(Z_3^{\mathrm s})_{mjk}^{abc}u_{ijk}^{abc}\right],\label{eq:sm-triples-occ-fock}\\
    (G_3^v)_{ae}&=\frac12\sum_{ijkbc}\left[(Z_3^{\mathrm s})_{ijk}^{abc}u_{ijk}^{ebc}+(Z_3^{\mathrm s})_{ijk}^{ebc}u_{ijk}^{abc}\right].\label{eq:sm-triples-vir-fock}
\end{align}
Here, $Z_3^{\mathrm s}=\mathscr P_6Z_3/6$ denotes the simultaneous-pair symmetrization of the triples multiplier. Although the central-LO projection generally breaks this symmetry in $Z_3$, only its symmetric component contributes to Eq.~\eqref{eq:sm-triples-denominator-variation} because $\delta\mathcal A_3\,u$ retains this symmetry.

\subsection{LNO and molecular MP2 derivative coefficients}\label{sec:sm-lno-mp2}

\paragraph{LNO contribution.}
Differentiating the LNO-generating density matrices with respect to the projected MP2 amplitudes and exploiting the symmetry of $\beta_o^F$ and $\beta_v^F$ gives
\begin{equation}
    b_{jab}^F=4\sum_k\beta_{o,jk}^F\Theta_{kab}^F+2\sum_c\left(\beta_{v,ac}^F\Theta_{jcb}^F+\Theta_{jac}^F\beta_{v,cb}^F\right).
    \label{eq:sm-projected-amplitude-coeff}
\end{equation}

\paragraph{Molecular MP2 contribution.}
The symmetric Fock matrix derivative coefficients arising from the molecular MP2 constraint are
\begin{align}
    G^o_{ik}&=-\sum_{jab}\left[(Z_{\mathrm M})_{ijab}m_{kj}^{ab}+(Z_{\mathrm M})_{kjab}m_{ij}^{ab}\right],\label{eq:sm-mp2-occ-fock}\\
    G^v_{ac}&=\sum_{ijb}\left[(Z_{\mathrm M})_{ijab}m_{ij}^{cb}+(Z_{\mathrm M})_{ijcb}m_{ij}^{ab}\right].\label{eq:sm-mp2-vir-fock}
\end{align}
The corresponding ERI derivative coefficient is $\Pi^{\mathrm{MP2},Z_{\mathrm M}}=\mathcal S_8[Y^{\mathrm{MO}}]$, where $Y^{\mathrm{MO}}_{iajb}=(Z_{\mathrm M})_{ijab}$ and all other orbital blocks vanish. The four-index tensor $Y^{\mathrm{MO}}$ is not constructed explicitly in the density-fitted implementation (Sec.~\ref{sec:sm-df-fragment-mp2}).

\subsection{Molecular orbital and overlap derivative coefficients}\label{sec:sm-molecular-orbital-source}

\paragraph{Molecular orbital derivative coefficient.}
Collecting the terms proportional to a general MO coefficient variation $\delta C=C\delta\mathcal U$ at fixed AO integrals and overlap gives
\begin{equation}
    \mathcal M_{pq}=2(f\Gamma)_{pq}+4\sum_{rst}v_{prst}(\Pi_{\mathrm{exp}}^{\mathrm{MO}})_{qrst}+2\left(C^{\mathsf T}\mathcal G[C\Gamma C^{\mathsf T}]CP_o\right)_{pq}+(\mathcal M_{\mathrm L})_{pq},
    \label{eq:sm-orbital-source-explicit}
\end{equation}
where $P_o=I_o\oplus 0_v$ projects onto the occupied MO space and $\mathcal G$ is defined in Eq.~\eqref{eq:rhf-fock-map}. The first two terms arise from the AO-to-MO transformations of the Fock matrix and ERIs, respectively, and the third from the dependence of the AO Fock matrix on the occupied density. The localization contribution follows from Eq.~\eqref{eq:localization-constraint-variation},
\begin{equation}
    (\mathcal M_{\mathrm L})_{pi}=2\sum_A(C^{\mathsf T}O_AL G_{\mathrm L}^AW^{\mathsf T})_{pi},\qquad (\mathcal M_{\mathrm L})_{pa}=0.
    \label{eq:localization-orbital-source}
\end{equation}
The relaxed coefficient $\mathcal M_{\mathrm{rel}}$ is obtained by replacing $\Gamma$ with $\Gamma_{\mathrm{rel}}$ in Eq.~\eqref{eq:sm-orbital-source-explicit}.

\paragraph{Overlap derivative coefficient.}
At stationarity, only the overlap-induced orbital variation contributes to $\mathcal M_{\mathrm{rel}}:\delta\mathcal U$. With $\delta s=C^{\mathsf T}\delta S C$, this contribution is
\begin{equation}
    -\frac12\mathcal M_{\mathrm{rel}}:\delta s=-\frac14\left[C(\mathcal M_{\mathrm{rel}}+\mathcal M_{\mathrm{rel}}^{\mathsf T})C^{\mathsf T}\right]:\delta S.
    \label{eq:orbital-overlap-variation}
\end{equation}
For PM localization, the explicit overlap dependence of the Mulliken population operators gives
\begin{equation}
    \sum_A D_{\mathrm L}^A:\delta O_A=\frac12\sum_A(I_AD_{\mathrm L}^A+D_{\mathrm L}^AI_A):\delta S,
    \label{eq:localization-overlap-derivative}
\end{equation}
where $D_{\mathrm L}^A=LG_{\mathrm L}^AL^{\mathsf T}$. Combining Eqs.~\eqref{eq:orbital-overlap-variation} and \eqref{eq:localization-overlap-derivative} yields $-W_E:\delta S$, with $W_E$ defined in Sec.~II.E.1 of the main text.

\subsection{MP2 energy correction}\label{sec:sm-mp2-correction}

\paragraph{Fragment MP2 contribution.}
In the semicanonical fragment basis, suppressing the fragment label and holding the central-LO projector fixed, the fragment MP2 adjoint equation and amplitude-relaxed energy variation are
\begin{align}
    \mathcal D_2^{\mathsf T}Z_{\mathrm M,P}&=\mathcal S_2[a],\label{eq:sm-mp2-energy-adjoint}\\
    \delta E_{\mathrm{MP2}}^F&=\sum_{ikjab}P_{ik}m_{kj}^{ab}\delta\widetilde g_{ijab}+Z_{\mathrm M,P}:\delta g-Z_{\mathrm M,P}:(\delta\mathcal D_2\,m),\label{eq:sm-mp2-energy-variation}
\end{align}
where $a_{kjab}=\sum_iP_{ik}\widetilde g_{ijab}$, $\mathcal S_2[a]_{ijab}=(a_{ijab}+a_{jiba})/2$, and $m$ denotes the fragment MP2 amplitudes. The Fock matrix derivative coefficients follow from Eqs.~\eqref{eq:sm-mp2-occ-fock} and \eqref{eq:sm-mp2-vir-fock} with the fragment amplitudes and multiplier.

Before solving the LNO adjoint equations, we subtract the resulting MP2 derivative coefficients from the fragment CCSD(T) derivative coefficients,
\begin{equation}
    \widetilde\gamma^F=\gamma^F-\gamma_{\mathrm{MP2}}^F,\qquad \widetilde\Pi^F=\Pi^F-\Pi_{\mathrm{MP2}}^F.
\end{equation}
The corrected coefficients $\widetilde\gamma^F$ and $\widetilde\Pi^F$ replace $\gamma^F$ and $\Pi^F$ in all subsequent contractions. The fragment CCSD amplitude and $\Lambda$ equations remain unchanged.

\paragraph{Global MP2 contribution.}
Combining the variation of the global MP2 energy with that of the molecular MP2 constraint gives
\begin{equation}
    \delta\mathcal L_{\mathrm{MP2}}=(Z_{\mathrm M}+2\widetilde m):\delta g-(Z_{\mathrm M}+\widetilde m):(\delta\mathcal D_2\,m),
    \label{eq:sm-combined-mp2-variation}
\end{equation}
where $\widetilde m_{ij}^{ab}=2m_{ij}^{ab}-m_{ij}^{ba}$ denotes the spin-adapted molecular MP2 amplitudes and $Z_{\mathrm M}$ is obtained using the corrected fragment derivative coefficients. Accordingly, $Z_{\mathrm M}$ is replaced by $Z_{\mathrm M}+\widetilde m$ and $Z_{\mathrm M}+2\widetilde m$ in the molecular MP2 Fock matrix and ERI derivative coefficients, respectively.

These substitutions apply throughout the density-fitted formulation and the blocked algorithms described in Secs.~\ref{sec:sm-df} and \ref{sec:sm-blocked}, respectively.

\subsection{Frozen-core approximation}\label{sec:sm-frozen-core}

In the frozen-core approximation, the localization, molecular MP2, LNO, and fragment correlation equations are restricted to the active orbital spaces, whereas the HF equations and their response involve the complete MO space. Derivative coefficients evaluated in the active MO basis are embedded in the complete MO basis before constructing the HF adjoint source.

Rotations between frozen and active occupied orbitals preserve the HF density but change the correlation space. These rotations are determined by the canonicality conditions $f_{pq}=0$, where $p$ and $q$ denote frozen and active occupied orbitals, respectively. Including the additional constraint $\sum_{p\in\mathrm{core}}\sum_{q\in\mathrm{act}}(Z_{\mathrm{fr}})_{pq}f_{pq}$ in the correlation Lagrangian and using $\delta f_{pq}=(\epsilon_p-\epsilon_q)(\delta K_{\mathrm{fr}})_{pq}$, stationarity yields
\begin{equation}
    (Z_{\mathrm{fr}})_{pq}=-\frac{\mathcal M_{pq}^{(0)}-\mathcal M_{qp}^{(0)}}{\epsilon_p-\epsilon_q},
    \label{eq:frozen-response}
\end{equation}
where $\mathcal M^{(0)}$ is the molecular orbital derivative coefficient in Eq.~\eqref{eq:sm-orbital-source-explicit} before including the frozen--active and HF constraints.

The corresponding symmetric Fock matrix derivative coefficient has elements $\Gamma_{pq}^{\mathrm{fr}}=\Gamma_{qp}^{\mathrm{fr}}=(Z_{\mathrm{fr}})_{pq}/2$, with all other elements zero. The HF adjoint source is obtained by replacing $\Gamma$ with $\Gamma+\Gamma^{\mathrm{fr}}$ in Eq.~\eqref{eq:sm-orbital-source-explicit}. The relaxed Fock matrix derivative coefficient is then
\begin{equation}
    \Gamma_{\mathrm{rel}}=\Gamma+\Gamma^{\mathrm{fr}}+\frac12\begin{pmatrix}0&Z_{\mathrm H}^{\mathsf T}\\Z_{\mathrm H}&0\end{pmatrix}.
    \label{eq:sm-frozen-relaxed-fock}
\end{equation}
The remaining gradient expressions are unchanged.

\section{Orbital-response representations}\label{sec:sm-orbital-representations}

\subsection{Canonical and noncanonical perturbed orbitals}\label{sec:sm-canonical-noncanonical}

The noncanonical perturbed orbitals employed in the main text can be transformed into canonical perturbed orbitals through additional rotations within the occupied and virtual spaces.~\cite{scuseria1991analytic,lee1991analytic,liu2021analytic} For an unperturbed diagonal Fock matrix, the canonicality condition gives
\begin{equation}
    f_{pq}^{x,\mathrm{can}}=f_{pq}^{x,\mathrm{nc}}+(\epsilon_p-\epsilon_q)K_{pq}^{x,\mathrm{can}}=0,\qquad K_{pq}^{x,\mathrm{can}}=\frac{f_{pq}^{x,\mathrm{nc}}}{\epsilon_q-\epsilon_p},
    \label{eq:sm-canonical-rotation}
\end{equation}
where $p$ and $q$ belong to the same occupation sector and $\epsilon_p\ne\epsilon_q$. The additional occupied rotation induces a corresponding change $-K_{oo}^{x,\mathrm{can}}W$ in the localization transformation, leaving the localized orbitals unchanged. The molecular MP2 amplitudes and LNO-generating matrices transform consistently under these rotations.

The same argument applies to the semicanonical fragment orbitals. In particular, an additional occupied rotation $K_o$ induces a variation of the central-LO projector,
\begin{equation}
    \delta P=[P,K_o]=PK_o-K_oP,
    \label{eq:sm-projector-rotation}
\end{equation}
where the fragment label is suppressed. This variation must be included when differentiating the partitioned CCSD, perturbative triples, and MP2 energies in the semicanonical perturbed representation.

The CCSD amplitudes and residuals, triples intermediates $W_3$ and $H_3$, and denominator operators $\mathcal D_2$ and $\mathcal A_3$ transform covariantly under these rotations, while the permutation operator $\mathcal C$ commutes with them. Consequently, the correlation energy and its analytical derivatives are independent of the orbital representation provided that all orbital-dependent quantities are transformed consistently.

\subsection{Mixed orbital-response representation}\label{sec:sm-mixed-response}

For both the fragment perturbative triples and molecular MP2 responses, we combine canonical and noncanonical perturbed orbital representations to reduce the computational cost of evaluating the Fock matrix derivative coefficients while maintaining numerical stability.

To establish the equivalence of the two representations, let $G$ denote the symmetric Fock matrix derivative coefficient associated with the response under consideration, and let $\mathcal N:K$ denote the contribution from the remaining orbital-dependent quantities under an additional antisymmetric rotation $K$ within the occupied or virtual space. Invariance of the stationary Lagrangian under this rotation requires
\begin{equation}
    2G_{pq}(\epsilon_p-\epsilon_q)+\mathcal N_{pq}-\mathcal N_{qp}=0,\qquad p\ne q.
    \label{eq:sm-fragment-gauge-identity}
\end{equation}
For nondegenerate orbital pairs, the off-diagonal Fock matrix derivative coefficients can therefore be obtained as
\begin{equation}
    G_{pq}=\frac{\mathcal N_{pq}-\mathcal N_{qp}}{2(\epsilon_q-\epsilon_p)},
    \label{eq:sm-mixed-equivalence}
\end{equation}
avoiding the explicit differentiation of the corresponding denominator operators. Here, $G$ represents $G_3^o$ or $G_3^v$ for the fragment perturbative triples response and $G^o$ or $G^v$ for the molecular MP2 response, with the corresponding semicanonical fragment or canonical molecular orbital energies, respectively.

To avoid division by small orbital-energy differences, we sort the orbitals within each occupied and virtual space by energy and group consecutive orbitals into clusters whenever their adjacent energy gaps are below $10^{-5}$~hartree. For orbital pairs belonging to different clusters, we evaluate the off-diagonal Fock matrix derivative coefficients using Eq.~\eqref{eq:sm-mixed-equivalence}. For pairs within the same cluster, including the diagonal elements, we evaluate these coefficients directly using Eqs.~\eqref{eq:sm-triples-occ-fock} and \eqref{eq:sm-triples-vir-fock} for the perturbative triples response and Eqs.~\eqref{eq:sm-mp2-occ-fock} and \eqref{eq:sm-mp2-vir-fock} for the molecular MP2 response.

Since the two representations are analytically equivalent, the orbital-energy gap threshold controls only the choice of representation and introduces no additional approximation into the analytical gradient.

\section{Density-fitted formulation}\label{sec:sm-df}

We use the density-fitted integral representation and derivative coefficients defined in Sec.~II.E.2 of the main text. For each auxiliary basis function $P$, $T_K^P$ and $\widetilde T_K^P$ denote the corresponding AO matrices of three-center integrals and metric-inverted three-center integrals, respectively, with $K=\mathrm{JK},\mathrm{RI}$. We assume that the auxiliary Coulomb metric is nonsingular in the chosen auxiliary space.

\subsection{RI-fitting derivative coefficients}\label{sec:sm-df-fragment-mp2}

\paragraph{Fragment contribution.}
Transforming the metric-inverted three-center integrals to the retained fragment basis and contracting them with the fragment two-particle density coefficient gives
\begin{align}
    \widetilde T^{F,P}&=(A^F)^{\mathsf T}\widetilde T_{\mathrm{RI}}^PA^F,\label{eq:df-fragment-integrals}\\
    k_{p'q'}^{F,P}&=2\sum_{r's'}\Pi_{p'q'r's'}^F\widetilde T_{r's'}^{F,P}.\label{eq:df-local-pair}
\end{align}
The corresponding three-center and auxiliary metric derivative coefficients are
\begin{equation}
    G_{3,\mathrm{frag}}^P=\sum_F A^Fk^{F,P}(A^F)^{\mathsf T},\qquad (G_{2,\mathrm{frag}})_{PQ}=-\frac12\sum_F\widetilde T^{F,P}:k^{F,Q}.
    \label{eq:df-local-metric}
\end{equation}

\paragraph{Molecular MP2 contribution.}
Defining $\widetilde T_{ov}^P=C_o^{\mathsf T}\widetilde T_{\mathrm{RI}}^PC_v$, the corresponding contraction with the molecular MP2 multiplier is
\begin{equation}
    k_{ia}^P=2\sum_{jb}(Z_{\mathrm M})_{ijab}(\widetilde T_{ov}^P)_{jb}.
    \label{eq:sm-df-mp2-contraction}
\end{equation}
The resulting derivative coefficients are
\begin{equation}
    G_{3,\mathrm{MP2}}^P=\operatorname{sym}(C_ok^PC_v^{\mathsf T}),\qquad (G_{2,\mathrm{MP2}})_{PQ}=-\frac12\widetilde T_{ov}^P:k^Q,
    \label{eq:sm-df-mp2-coefficients}
\end{equation}
where $\operatorname{sym}(A)=(A+A^{\mathsf T})/2$.

The total RI-fitting derivative coefficients are $G_{n,\mathrm{RI}}=G_{n,\mathrm{frag}}+G_{n,\mathrm{MP2}}$ for $n=2,3$.

\subsection{JK-fitting derivative coefficients}\label{sec:sm-df-jk}

Contracting the two-particle density coefficient $\Pi_{\mathrm{JK}}$ with the metric-inverted three-center integrals gives
\begin{equation}
    G_{3,\mathrm{JK}}^P=2D(d:\widetilde T_{\mathrm{JK}}^P)+2d(D:\widetilde T_{\mathrm{JK}}^P)-D\widetilde T_{\mathrm{JK}}^Pd-d\widetilde T_{\mathrm{JK}}^PD,
    \label{eq:df-jk-three-center-density}
\end{equation}
where $d=C_oC_o^{\mathsf T}$ and $D=C\Gamma_{\mathrm{rel}}C^{\mathsf T}$. The auxiliary metric derivative coefficient is $G_{2,\mathrm{JK}}=-\widetilde T_{\mathrm{JK}}^{\mathsf T}G_{3,\mathrm{JK}}/2$. The HF orbital Jacobian and the Fock matrix contributions to $\mathcal M$ and $\mathcal M_{\mathrm{rel}}$ are evaluated using the same JK-fitting approximation.

\subsection{Fragment and molecular orbital derivative coefficients}\label{sec:sm-df-orbital-source}

Using the contracted three-center coefficients in Eq.~\eqref{eq:df-local-pair}, the fragment orbital derivative coefficient is
\begin{equation}
    \mathcal Q^F=2fB^F\gamma^F+2\sum_P(C^{\mathsf T}T_{\mathrm{RI}}^PA^F)k^{F,P}.
    \label{eq:df-fragment-orbital-source}
\end{equation}

Similarly, the explicit ERI contribution to the molecular orbital derivative coefficient in Eq.~\eqref{eq:sm-orbital-source-explicit} is
\begin{equation}
    \mathcal M_{\mathrm{ERI}}=2\sum_P C^{\mathsf T}T_{\mathrm{RI}}^PG_{3,\mathrm{RI}}^PSC,
    \label{eq:df-molecular-orbital-source}
\end{equation}
where we have used the MO orthonormality condition $C^{\mathsf T}SC=I$. These expressions avoid the explicit construction of mixed molecular--fragment four-index ERIs and molecular four-index density coefficients.

\newpage
\section{Blocked algorithms and computational scaling}\label{sec:sm-blocked}

\subsection{Blocked treatment of molecular MP2 amplitudes and their response}\label{sec:sm-blocked-mp2}

To avoid the quartic storage requirements of the molecular MP2 amplitudes and their multipliers, we employ a blocked algorithm over the molecular virtual orbitals. The MP2 amplitudes $m_{ij}^{ab}$ are generated from the density-fitted integrals in blocks of the virtual index $b$. Exploiting the simultaneous permutation symmetry $m_{ij}^{ab}=m_{ji}^{ba}$, both projected-amplitude orientations $X_{jab}^F$ and $X_{jba}^F$ are obtained from the same block. The occupied and virtual LNO-generating density matrices are accumulated over blocks of a contracted virtual index, with all external indices unrestricted.

For the molecular MP2 response, the amplitudes are regenerated in blocks to construct the projected-amplitude derivative coefficients $b^F$ and the molecular MP2 adjoint source $\mathcal B$. The virtual LNO contribution in Eq.~\eqref{eq:sm-projected-amplitude-coeff} couples different virtual blocks through $\beta_v^F$, requiring the accumulation of contributions from multiple amplitude blocks. The molecular MP2 multipliers and their contributions to the Fock matrix and RI-fitting derivative coefficients are subsequently evaluated in blocks. This procedure avoids storing the complete molecular MP2 amplitude and multiplier tensors.

\subsection{Computational and memory scaling}\label{sec:sm-scaling}

Table~\ref{tab:sm-computational-scaling} summarizes the leading operation counts of the principal molecular contractions. Here, $n_o$, $n_v$, $n_{\mathrm{AO}}$, $n_{\mathrm{aux}}$, and $N_F$ denote the numbers of correlated occupied orbitals, virtual orbitals, primary basis functions, RI-fitting auxiliary basis functions, and fragments, respectively, with $N_F=n_o$. The operation counts assume dense contractions and exclude the additional cost of intermediate regeneration and data transfer associated with blocking. For the molecular MP2 Fock matrix derivative coefficients, we report the operation counts of the direct contractions in Sec.~\ref{sec:sm-lno-mp2} before exploiting orbital rotational invariance as described in Sec.~\ref{sec:sm-mixed-response}.

\begin{table}[htbp]
    \centering
    \small
    \caption{Leading operation counts of the principal molecular contractions, assuming that all listed dimensions increase linearly with molecular size $N$.}
    \label{tab:sm-computational-scaling}
    \begin{tabular}{@{}llc@{}}
        \toprule
        Computational step & Operation count & Scaling \\
        \midrule
        DF integral transformation & $n_{\mathrm{aux}}n_{\mathrm{AO}}^2n_o+n_{\mathrm{aux}}n_{\mathrm{AO}}n_on_v$ & $O(N^4)$ \\
        MP2 integral generation & $n_{\mathrm{aux}}n_o^2n_v^2$ & $O(N^5)$ \\
        MP2 projection onto LOs & $N_Fn_o^2n_v^2$ & $O(N^5)$ \\
        LNO-generating matrices & $N_F(n_o^2n_v^2+n_on_v^3)$ & $O(N^5)$ \\
        LNO diagonalization & $N_F(n_o^3+n_v^3)$ & $O(N^4)$ \\
        LNO response contractions & $N_F(n_o^2n_v^2+n_on_v^3)$ & $O(N^5)$ \\
        Molecular MP2 Fock derivatives & $n_o^3n_v^2+n_o^2n_v^3$ & $O(N^5)$ \\
        Molecular MP2 RI derivatives & $n_{\mathrm{aux}}n_o^2n_v^2$ & $O(N^5)$ \\
        Molecular orbital derivatives & $n_{\mathrm{aux}}n_{\mathrm{AO}}^3$ & $O(N^4)$ \\
        Metric derivative coefficients & $n_{\mathrm{aux}}^2n_{\mathrm{AO}}^2$ & $O(N^4)$ \\
        \bottomrule
    \end{tabular}
\end{table}

Blocking reduces the storage requirements of each molecular MP2 amplitude or multiplier tensor from $O(n_o^2n_v^2)$ to $O(n_o^2n_vb_v)$, where $b_v$ is the virtual block size. For fixed $b_v$, the latter scales cubically with molecular size. The three-center AO integrals and their derivative coefficients require $O(n_{\mathrm{AO}}^2n_{\mathrm{aux}})$ storage, while the LNO-generating matrices and their derivative coefficients for all fragments require $O[N_F(n_o^2+n_v^2)]$ storage.

\newpage
\section{Computational details}
\label{sec:si-computational-details}

All electronic structure calculations were performed using PySCF version 2.14.0.~\cite{sun2018pyscf,sun2020developments,sun2026framework} The canonical and LNO-CCSD(T) energies and analytical nuclear gradients were evaluated using our own implementations within the PySCF framework. All coupled-cluster calculations employed a closed-shell restricted Hartree--Fock (RHF) reference. Unless otherwise specified, the frozen-core approximation was employed throughout, with the $1s$ orbitals of C, N, and O and the $1s$, $2s$, and $2p$ orbitals of Cl excluded from the correlation treatment. The occupied orbitals were localized using the Pipek--Mezey (PM) scheme with Mulliken population analysis, except for the transition-state calculations, for which Boys localization was employed. Density fitting (DF) was employed for the construction of the HF Coulomb and exchange matrices and the evaluation of the correlation integrals using the corresponding JKFIT and RI auxiliary basis sets, respectively, for both LNO- and canonical CCSD(T) calculations. The occupied and virtual LNO spaces were constructed independently for each fragment using the occupation thresholds $\tau_{\mathrm{occ}}$ and $\tau_{\mathrm{vir}}$, respectively, with $\tau_{\mathrm{occ}}=10\tau_{\mathrm{vir}}$. Unless otherwise specified, the MP2 correction was included in both the energy and analytical gradient calculations. At each molecular geometry, the localized orbitals and fragment LNO spaces were reconstructed using the prescribed localization scheme and truncation thresholds.

The convergence criteria for the electronic structure and response equations are summarized in Table~\ref{tab:si-convergence} unless otherwise specified. The same criteria were applied to the corresponding canonical and fragment coupled-cluster calculations unless otherwise specified.

\begin{table}[htp]
  \centering
  \caption{Convergence criteria for the electronic structure and response calculations.}
  \label{tab:si-convergence}
  \begin{tabular*}{0.68\linewidth}{@{\extracolsep{\fill}}llc@{}}
    \toprule
    Calculation & Convergence metric & Threshold \\
    \midrule
    SCF & Absolute energy change (Ha) & $10^{-10}$ \\
        & Orbital gradient $2$-norm & $10^{-8}$ \\
    Orbital localization & Orbital gradient $\infty$-norm & $10^{-10}$ \\
    CCSD & Absolute energy change (Ha) & $10^{-8}$ \\
         & Amplitude update $2$-norm & $10^{-6}$ \\
    CCSD(T) $\Lambda$ equations & Multiplier update $2$-norm & $10^{-6}$ \\
    Localization $Z$-vector equations & Residual $\infty$-norm & $10^{-8}$ \\
    HF $Z$-vector equations & Residual $\infty$-norm & $10^{-8}$ \\
    \bottomrule
  \end{tabular*}
\end{table}

We performed equilibrium geometry optimizations and transition-state searches using geomeTRIC (version~1.1.1)~\cite{wang2016geometry} interfaced with PySCF. The transition-state searches employed the restricted-step partitioned rational function optimization (RS-P-RFO) algorithm.~\cite{banerjee1985search,besalu1998automatic} Table~\ref{tab:geometry-convergence} summarizes the convergence criteria. Convergence required all five criteria to be satisfied simultaneously.

\begin{table}[htp]
  \centering
  \caption{Convergence criteria for equilibrium geometry optimizations and transition-state searches.}
  \label{tab:geometry-convergence}
  \begin{tabular}{@{}lcc@{}}
    \toprule
    Convergence metric & Equilibrium & Transition state \\
    \midrule
    Absolute energy change (Ha)  & $1.0\times10^{-6}$ & $3.0\times10^{-6}$ \\
    RMS gradient (Ha/bohr)       & $3.0\times10^{-4}$ & $6.0\times10^{-4}$ \\
    Maximum gradient (Ha/bohr)   & $4.5\times10^{-4}$ & $9.0\times10^{-4}$ \\
    RMS displacement (\AA)       & $1.2\times10^{-3}$ & $2.4\times10^{-3}$ \\
    Maximum displacement (\AA)   & $1.8\times10^{-3}$ & $3.6\times10^{-3}$ \\
    \bottomrule
  \end{tabular}
\end{table}

The equilibrium geometry optimizations of the $D_{2d}$ water octamer were initiated from the geometry reported by Miliordos and Xantheas,~\cite{miliordos2015accurate} obtained using a composite approach combining CCSD(T)/aug-cc-pVDZ and MP2/aug-cc-pVTZ calculations. Both canonical CCSD(T) and LNO-CCSD(T) optimizations were performed using the aug-cc-pVTZ basis set without imposing symmetry constraints.

The transition-state optimizations for the quinuclidine-catalyzed chlorolactonization of 4-phenylpent-4-enoic acid were performed in the gas phase. The initial structure (B-ts) was obtained from Ref.~\onlinecite{laczko2025understanding}. The LNO-CCSD(T) optimization was initiated from the B3LYP-D4 transition-state geometry using the approximate Hessian obtained from the corresponding DFT optimization. The Hessian was subsequently updated using the analytical LNO-CCSD(T) nuclear gradients.

The LNO-CCSD(T), DF-MP2, and DFT transition-state optimizations employed the aug-cc-pV(T+d)Z orbital basis set and the aug-cc-pVTZ-JKFIT auxiliary basis set for density fitting of the Coulomb and exchange integrals. The aug-cc-pVTZ-RI auxiliary basis set was additionally employed for the correlation calculations at the DF-MP2 and LNO-CCSD(T) levels, with 40 core orbitals frozen.

\newpage
\section{Finite-difference validation of analytical nuclear gradients}
\label{sec:si-fd}

We validated the analytical LNO-CCSD(T) nuclear gradients against central finite-difference derivatives of the total energies for distorted geometries of water, ammonia, and formaldehyde using a displacement of $10^{-4}$~bohr. All calculations employed the 6-31G basis set with frozen core orbitals and PM localization. Both conventional and DF calculations were performed at three sets of LNO truncation thresholds, with and without the MP2 correction. The DF calculations employed the cc-pVDZ-JKFIT and cc-pVDZ-RI auxiliary basis sets for the HF and correlation calculations, respectively. Both the SCF and fragment CC calculations were converged to an energy change below $10^{-13}$~Ha. The 2-norms of the SCF orbital gradient and the CC amplitude update were required to be below $10^{-11}$.

At each displaced geometry, the HF and orbital localization equations were solved independently, and the LNO spaces were reconstructed using the same truncation thresholds. By matching the localized orbitals based on their overlaps, we verified that the dimensions of the retained occupied and virtual LNO spaces remained unchanged for every fragment under the displacements.

Table~\ref{tab:si-validation} reports the maximum absolute and root-mean-square (RMS) deviations between the analytical and numerical gradients over all Cartesian components. Across all calculations, the maximum absolute and RMS deviations are below $6\times10^{-9}$ and $3\times10^{-9}$~Ha/bohr, respectively, confirming the numerical accuracy of the analytical gradient implementation.

\begin{table}[H]
  \caption{Maximum absolute (Max.) and root-mean-square (RMS) deviations between analytical and numerical LNO-CCSD(T) nuclear gradients, with and without the MP2 correction, in units of $10^{-9}$~Ha/bohr. Numerical gradients were evaluated using central finite differences with a displacement of $10^{-4}$~bohr.}
  \label{tab:si-validation}
  \centering
  \begin{tabular}{@{}llrrrr@{}}
      \toprule
       & & \multicolumn{2}{c}{LNO-CCSD(T)} & \multicolumn{2}{c}{With MP2 correction} \\
      \cmidrule(lr){3-4}\cmidrule(l){5-6}
      System & Cutoffs $(\tau_{\mathrm{occ}}, \tau_{\mathrm{vir}})$ & Max. & RMS & Max. & RMS \\
      \midrule
      \multicolumn{6}{l}{\emph{Density-fitted integrals}} \\
      $\mathrm{H_2O}$ & $(10^{-3}, 10^{-4})$ & 1.59 & 0.95 & 1.57 & 0.96 \\
       & $(10^{-4}, 10^{-5})$ & 1.59 & 0.97 & 1.58 & 0.97 \\
       & $(10^{-5}, 10^{-6})$ & 1.58 & 0.97 & 1.58 & 0.97 \\
      $\mathrm{NH_3}$ & $(10^{-3}, 10^{-4})$ & 3.18 & 1.29 & 3.19 & 1.29 \\
       & $(10^{-4}, 10^{-5})$ & 3.17 & 1.28 & 3.21 & 1.30 \\
       & $(10^{-5}, 10^{-6})$ & 3.17 & 1.28 & 3.21 & 1.30 \\
      $\mathrm{CH_2O}$ & $(10^{-3}, 10^{-4})$ & 5.13 & 1.96 & 5.06 & 1.94 \\
       & $(10^{-4}, 10^{-5})$ & 5.09 & 1.96 & 5.14 & 1.96 \\
       & $(10^{-5}, 10^{-6})$ & 5.11 & 1.95 & 5.09 & 1.95 \\
      \midrule
      \multicolumn{6}{l}{\emph{Conventional integrals}} \\
      $\mathrm{H_2O}$ & $(10^{-3}, 10^{-4})$ & 1.48 & 0.85 & 1.49 & 0.83 \\
       & $(10^{-4}, 10^{-5})$ & 1.35 & 0.80 & 1.40 & 0.79 \\
       & $(10^{-5}, 10^{-6})$ & 1.34 & 0.78 & 1.34 & 0.77 \\
      $\mathrm{NH_3}$ & $(10^{-3}, 10^{-4})$ & 2.96 & 1.26 & 2.95 & 1.26 \\
       & $(10^{-4}, 10^{-5})$ & 2.95 & 1.26 & 2.95 & 1.26 \\
       & $(10^{-5}, 10^{-6})$ & 2.95 & 1.26 & 2.95 & 1.26 \\
      $\mathrm{CH_2O}$ & $(10^{-3}, 10^{-4})$ & 5.82 & 2.13 & 5.77 & 2.10 \\
       & $(10^{-4}, 10^{-5})$ & 5.80 & 2.14 & 5.78 & 2.12 \\
       & $(10^{-5}, 10^{-6})$ & 5.84 & 2.13 & 5.76 & 2.11 \\
      \bottomrule
  \end{tabular}
\end{table}

\section{Additional computational performance and scaling benchmarks}
\label{sec:sm-scaling-benchmark}

\subsection{Computational performance for linear alkanes}
\label{sec:sm-alkane-scaling}

\begin{figure}[H]
    \centering
    \includegraphics[width=\textwidth]{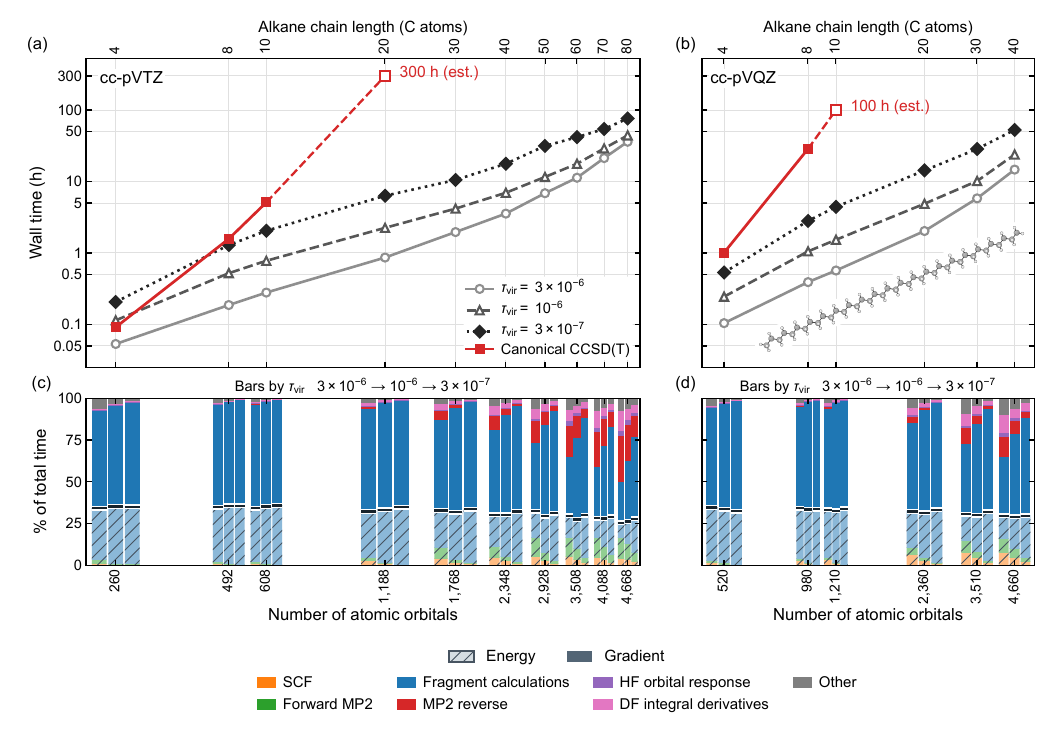}
    \caption{Computational performance of LNO-CCSD(T) energy and analytical nuclear gradient calculations for linear alkanes using the cc-pVTZ and cc-pVQZ basis sets. The upper horizontal axes indicate the number of carbon atoms. The panel layout and plotting conventions follow those of Fig.~2 in the main text.}
    \label{fig:alkanes}
\end{figure}

Figure~\ref{fig:alkanes} presents the computational performance of the analytical LNO-CCSD(T) gradient implementation for linear alkanes using the same computational settings as those employed for water clusters in the main text. Throughout this section, we use $\tau_{\mathrm{vir}}=3\times10^{-6}$, $10^{-6}$, and $3\times10^{-7}$, with $\tau_{\mathrm{occ}}=10\tau_{\mathrm{vir}}$. Linear alkanes provide a complementary benchmark for systems characterized by predominantly localized covalent bonds.

With the cc-pVTZ basis set, the combined LNO-CCSD(T) energy and analytical nuclear gradient calculations for $\mathrm{C}_{80}\mathrm{H}_{162}$ (4,668 AOs) require approximately 36 and 76~h at $\tau_{\mathrm{vir}}=3\times10^{-6}$ and $3\times10^{-7}$, respectively. The estimated energy-only wall time at $\tau_{\mathrm{vir}}=3\times10^{-6}$ is 9~h, corresponding to an approximately fourfold increase in computational cost when analytical gradients are included. For $\mathrm{C}_{10}\mathrm{H}_{22}$ in the cc-pVQZ basis set, the combined energy and gradient calculation at $\tau_{\mathrm{vir}}=3\times10^{-7}$ requires 4.4~h, representing an estimated 23-fold speedup over canonical CCSD(T).

The computational trends are qualitatively similar to those observed for water clusters. At $\tau_{\mathrm{vir}}=3\times10^{-6}$ in the cc-pVTZ basis set, increasing the chain length from 40 to 80 carbon atoms increases the wall time from 4 to 36~h. The fraction of the total wall time spent on fragment coupled-cluster energy and response calculations decreases from 89\% for $\mathrm{C}_4\mathrm{H}_{10}$ to 34\% for $\mathrm{C}_{80}\mathrm{H}_{162}$, while the molecular MP2 calculations account for 37\% of the total wall time for the largest alkane. These results further illustrate the increasing importance of the molecular MP2 calculations with system size.

The computational cost also depends strongly on the LNO truncation thresholds and the basis set size. For $\mathrm{C}_{40}\mathrm{H}_{82}$, the wall times are 4, 7, and 18~h in the cc-pVTZ basis set at $\tau_{\mathrm{vir}}=3\times10^{-6}$, $10^{-6}$, and $3\times10^{-7}$, respectively. The corresponding wall times increase to 15, 24, and 53~h in the cc-pVQZ basis set.

\newpage
\subsection{Fragment orbital space dimensions}
\label{sec:sm-fragment-size}

\begin{figure}[H]
    \centering
    \includegraphics[width=\textwidth]{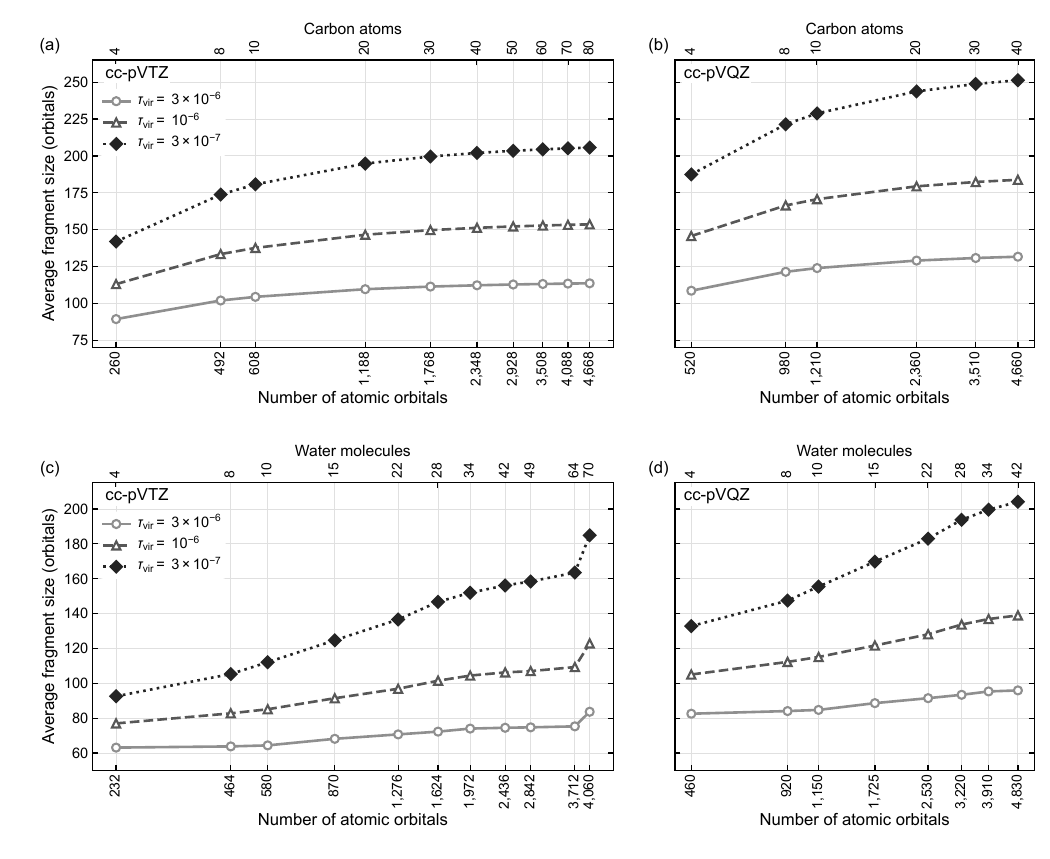}
    \caption{Average number of active orbitals per fragment for (a,b) linear alkanes and (c,d) water clusters using the (a,c) cc-pVTZ and (b,d) cc-pVQZ basis sets. The lower horizontal axes indicate the number of AOs, and the upper horizontal axes indicate the number of carbon atoms or water molecules. The circles, triangles, and diamonds correspond to $\tau_{\mathrm{vir}}=3\times10^{-6}$, $10^{-6}$, and $3\times10^{-7}$, respectively, with $\tau_{\mathrm{occ}}=10\tau_{\mathrm{vir}}$. All calculations employ frozen core orbitals and PM localization.}
    \label{fig:fragment-size}
\end{figure}

Figure~\ref{fig:fragment-size} shows the average dimensions of the fragment orbital spaces for linear alkanes and water clusters as a function of system size. For linear alkanes, the average fragment size approaches a plateau with increasing chain length at all three LNO truncation thresholds. In the cc-pVTZ basis set, doubling the chain length from 40 to 80 carbon atoms increases the average fragment size by only approximately 2\% at $\tau_{\mathrm{vir}}=3\times10^{-6}$ and $3\times10^{-7}$. For $\mathrm{C}_{80}\mathrm{H}_{162}$, the average fragment sizes are approximately 114, 153, and 206 orbitals at $\tau_{\mathrm{vir}}=3\times10^{-6}$, $10^{-6}$, and $3\times10^{-7}$, respectively. This rapid saturation is consistent with the spatial locality of electron correlation in linear alkanes.

For water clusters, the average fragment size exhibits a more pronounced dependence on system size, particularly at tighter LNO thresholds. In the cc-pVTZ basis set, increasing the cluster size from 34 to 70 water molecules increases the average fragment size from approximately 73 to 84 orbitals at $\tau_{\mathrm{vir}}=3\times10^{-6}$ and from 152 to 185 orbitals at $\tau_{\mathrm{vir}}=3\times10^{-7}$. Nevertheless, the fragment orbital spaces grow substantially more slowly than the molecular orbital space.

The LNO truncation also reduces the sensitivity of the fragment orbital space dimensions to the AO basis set size. For $(\mathrm{H}_2\mathrm{O})_{42}$, increasing the basis set from cc-pVTZ to cc-pVQZ nearly doubles the number of AOs, from 2,436 to 4,830, whereas the average fragment size increases by approximately 30\% at all three truncation thresholds. For $\mathrm{C}_{40}\mathrm{H}_{82}$, the corresponding increase in the average fragment size ranges from approximately 16\% to 24\%.

\newpage
\subsection{Peak memory usage}
\label{sec:sm-peak-memory}

\begin{figure}[H]
    \centering
    \includegraphics[width=0.97\textwidth]{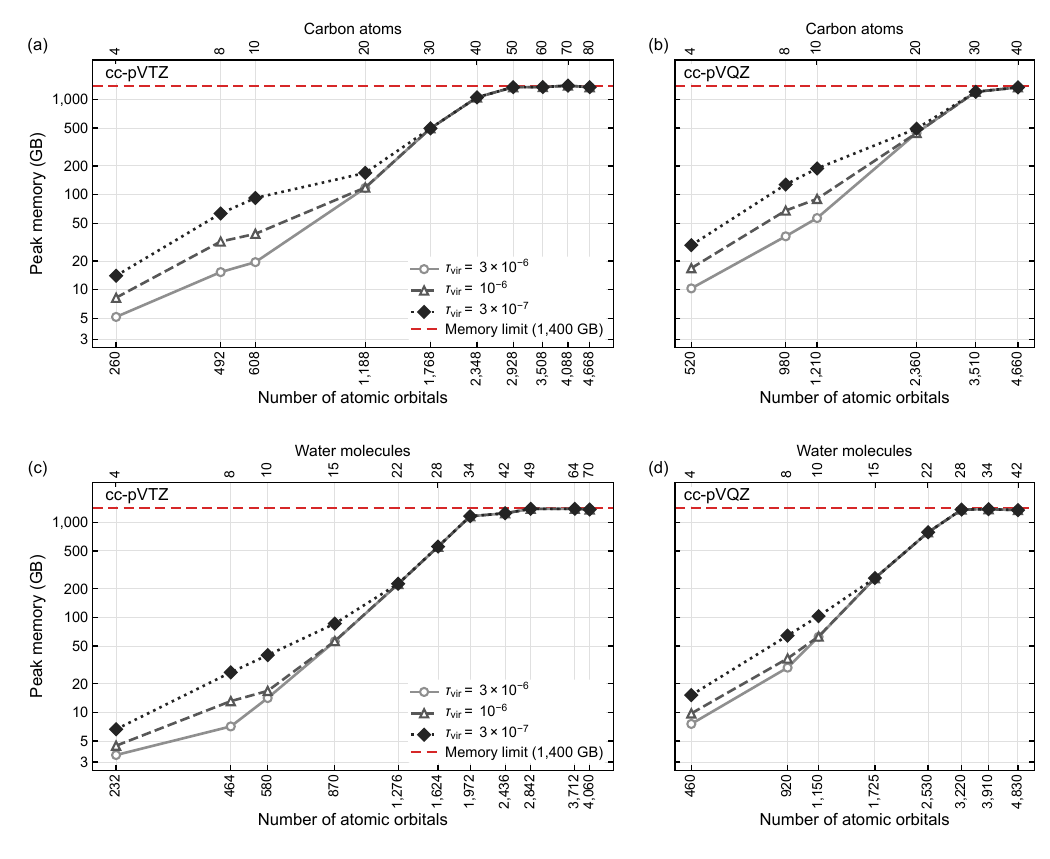}
    \caption{Peak memory usage of combined LNO-CCSD(T) energy and analytical nuclear gradient calculations for (a,b) linear alkanes and (c,d) water clusters using the (a,c) cc-pVTZ and (b,d) cc-pVQZ basis sets. The lower horizontal axes indicate the number of AOs, and the upper horizontal axes indicate the number of carbon atoms or water molecules. The circles, triangles, and diamonds correspond to $\tau_{\mathrm{vir}}=3\times10^{-6}$, $10^{-6}$, and $3\times10^{-7}$, respectively, with $\tau_{\mathrm{occ}}=10\tau_{\mathrm{vir}}$. The configured memory limit is 1,400~GB.}
    \label{fig:peak-memory}
\end{figure}

Figure~\ref{fig:peak-memory} shows the peak memory usage of the combined LNO-CCSD(T) energy and analytical nuclear gradient calculations for linear alkanes and water clusters using the cc-pVTZ and cc-pVQZ basis sets. For relatively small systems, the peak memory usage depends strongly on the LNO truncation thresholds. For example, for $\mathrm{C}_8\mathrm{H}_{18}$ in the cc-pVTZ basis set, reducing $\tau_{\mathrm{vir}}$ from $3\times10^{-6}$ to $3\times10^{-7}$ increases the peak memory from approximately 15 to 63~GB. This behavior is consistent with the increased memory requirements of the fragment coupled-cluster calculations as the fragment orbital spaces increase.

As the system size increases, the dependence of the peak memory usage on the LNO truncation thresholds becomes progressively weaker. For both linear alkanes and water clusters, the peak memory becomes nearly independent of the truncation thresholds for systems containing more than approximately 2,000 AOs. This behavior is consistent with the increasing memory requirements of the molecular MP2 energy and response calculations, which are largely independent of the dimensions of the retained fragment orbital spaces.

For sufficiently large systems, the peak memory usage approaches the configured memory limit of 1,400~GB. In the present implementation, the virtual-orbital block sizes and fragment batch sizes in the molecular MP2 energy and response calculations are automatically adjusted according to the available memory. Consequently, the observed plateau reflects the imposed memory budget rather than the intrinsic memory scaling of the method. Smaller memory budgets can be accommodated by reducing the block and batch sizes, potentially at the expense of increased computational time and disk I/O.

\clearpage
\section{Accuracy and smoothness of the potential energy surface}

\subsection{Cartesian force errors along the C1--C2 stretch}
\label{sec:si-scan-forces}
\begin{figure}[!ht]
\centering
\includegraphics[width=0.84\linewidth]{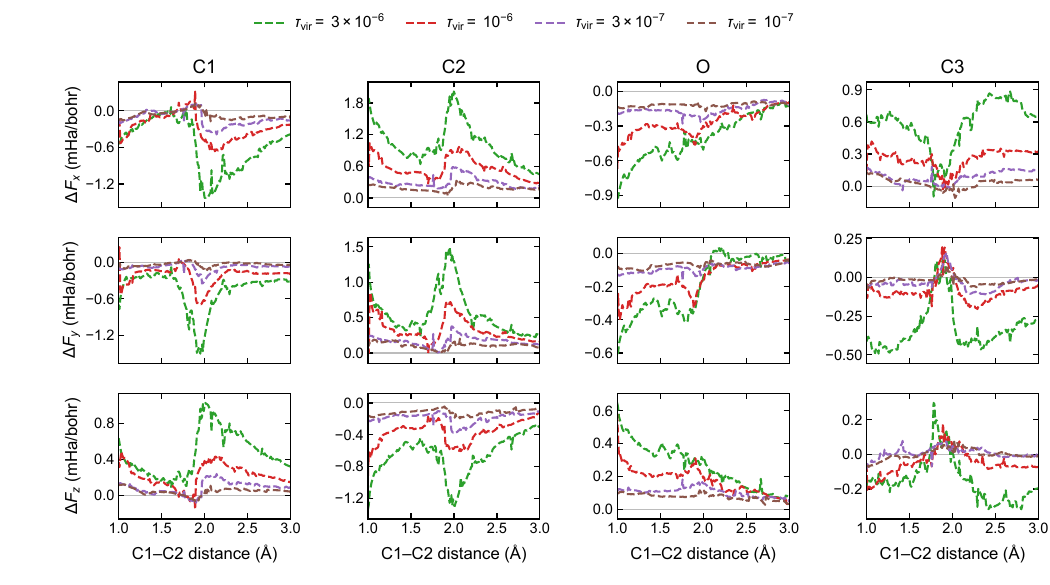}
\caption{Signed Cartesian force differences (mHa/bohr) for raw LNO-CCSD(T). Each curve gives the method's force minus the canonical CCSD(T) force at the same geometry.}\label{fig:si-force-raw-error}
\end{figure}

\begin{figure}[!ht]
\centering
\includegraphics[width=0.84\linewidth]{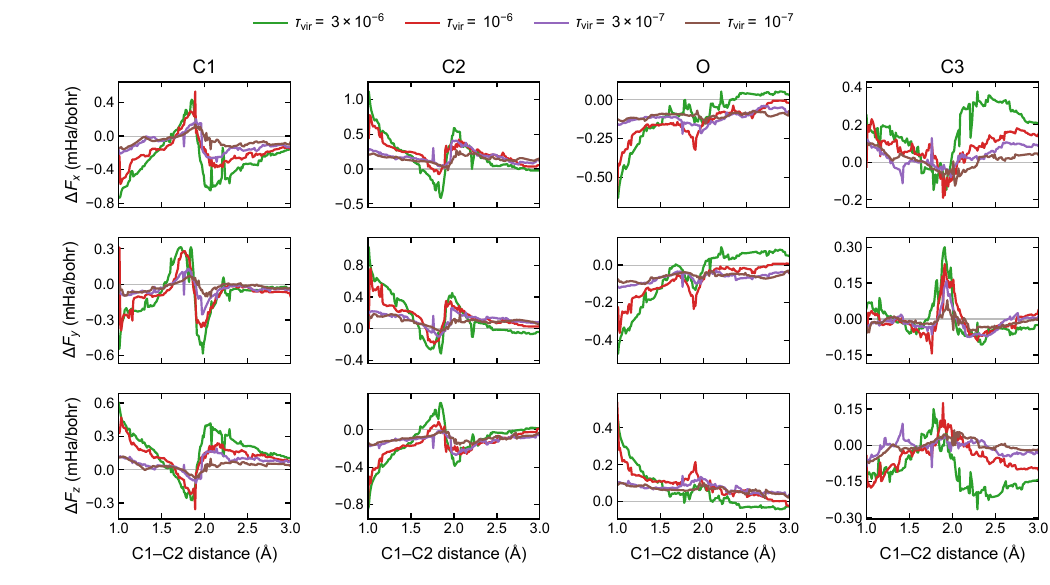}
\caption{Signed Cartesian force differences (mHa/bohr) for LNO-CCSD(T) with the $\Delta$MP2 correction, relative to canonical CCSD(T).}\label{fig:si-force-corrected-error}
\end{figure}

At each of the 201 geometries in the frozen-core cc-pVDZ scan of $\mathrm{C_5H_{10}CCO}$, we evaluated the Cartesian force $F_{A\alpha}=-\partial E/\partial R_{A\alpha}$ on each atom $A$. C2 and O translate together along the C1--C2 axis. C1 and C3 remain fixed. In Figs.~\ref{fig:si-force-raw-error}--\ref{fig:si-force-corrected-error}, columns follow the first four atoms in the scan geometry (C1, C2, O, C3) and rows give the $x$, $y$, and $z$ components. Legend values are virtual LNO thresholds, with $\tau_{\mathrm{occ}}=10\tau_{\mathrm{vir}}$.

\newpage
\subsection{Effects of LNO truncation on energy and gradient smoothness}
\label{sec:sm-pes-smoothness}

\begin{figure}[H]
    \centering
    \includegraphics[width=0.89\textwidth]{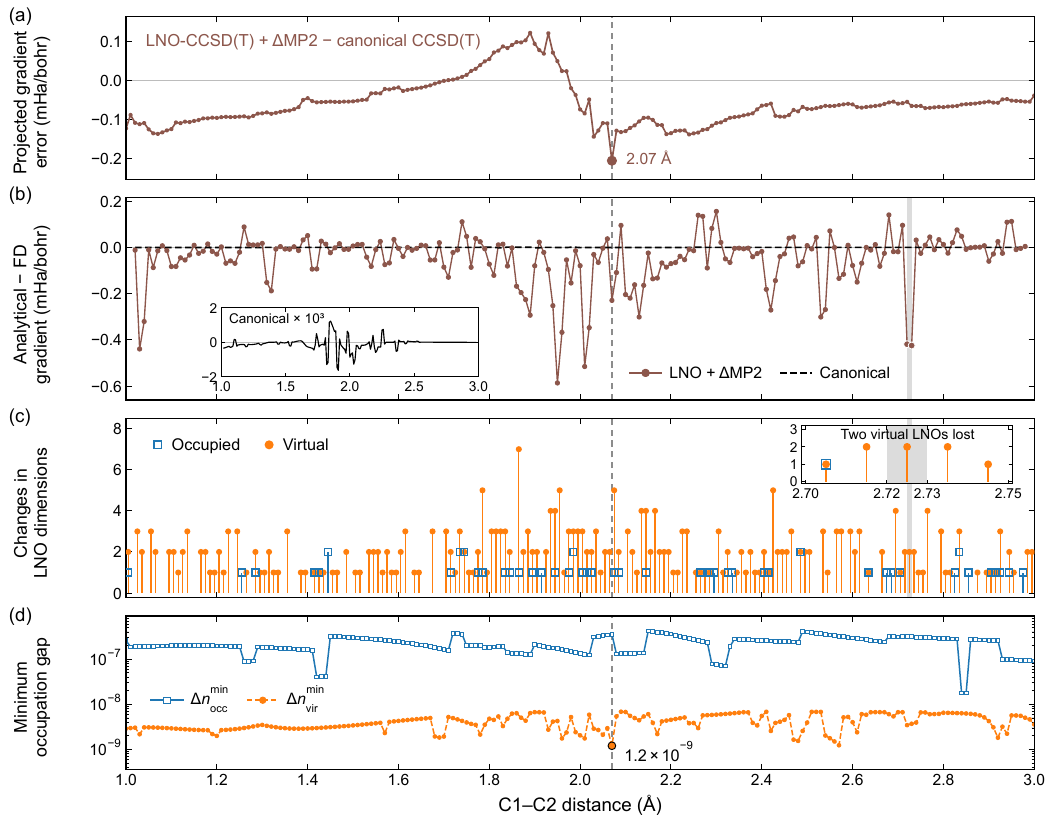}
    \caption{Effects of LNO truncation on the smoothness of the MP2-corrected LNO-CCSD(T) potential energy surface along the C1--C2 stretching coordinate of $\mathrm{C_5H_{10}CCO}$ using the cc-pVDZ basis set with $\tau_{\mathrm{occ}}=10^{-6}$ and $\tau_{\mathrm{vir}}=10^{-7}$. (a) Error in the analytical projected gradient $g_{\parallel}$ relative to canonical CCSD(T). (b) Differences between analytical and finite-difference (FD) projected gradients for LNO-CCSD(T) and canonical CCSD(T). The inset shows the canonical CCSD(T) results. (c) Sum of the absolute changes in the dimensions of the retained LNO spaces over all fragments between adjacent geometries. (d) Minimum occupation gaps across the LNO truncation boundary. The vertical dashed line at 2.07~\AA{} marks the smallest virtual LNO occupation gap along the scan, and the shaded region between 2.72 and 2.73~\AA{} indicates the loss of two virtual LNOs.}
    \label{fig:scan-gradient-diagnostics}
\end{figure}

We analyze in detail the MP2-corrected LNO-CCSD(T) results along the C1--C2 stretching coordinate of $\mathrm{C_5H_{10}CCO}$ at $\tau_{\mathrm{occ}}=10^{-6}$ and $\tau_{\mathrm{vir}}=10^{-7}$. Figure~\ref{fig:scan-gradient-diagnostics}(a) shows the error in the analytical projected gradient $g_{\parallel}$ relative to canonical CCSD(T), while Fig.~\ref{fig:scan-gradient-diagnostics}(b) shows the differences between the analytical gradients and the numerical derivatives of the corresponding total energies obtained using a five-point central finite-difference formula.

Changes in the dimensions of the retained LNO spaces can introduce discontinuities in the potential energy surface. To identify such changes, we evaluate the absolute difference in the number of retained LNOs between adjacent geometries for each fragment and sum these differences over all fragments, separately for the occupied and virtual spaces, as shown in Fig.~\ref{fig:scan-gradient-diagnostics}(c). Between $R=2.72$ and $2.73$~\AA, two fragments each lose one virtual LNO. In this region, the error in the analytical projected gradient varies relatively smoothly, whereas the difference between the analytical and numerical derivatives exceeds 0.4~mHa/bohr. This behavior is consistent with a finite-difference stencil spanning a discontinuity in the total energy.

A separate source of irregularities is the enhanced response of the retained LNO spaces when nearly degenerate LNOs lie on opposite sides of the truncation threshold. To quantify this effect, we evaluate the occupation gap between the last retained and first discarded LNOs in each fragment and determine the minimum gap over all fragments at each geometry. The resulting minimum occupation gaps correspond to the smallest absolute occupation differences entering the occupied and virtual LNO adjoint equations. As shown in Figs.~\ref{fig:scan-gradient-diagnostics}(a) and (d), the largest absolute error in the analytical projected gradient occurs at $R=2.07$~\AA, coinciding with the smallest virtual LNO occupation gap of approximately $1.2\times10^{-9}$ along the scan.

\newpage
\section{Effect of the minimum occupation gap on harmonic vibrational properties}
\label{sec:si-water8-truncation}

\begin{figure}[H]
    \centering
    \includegraphics[width=0.9\textwidth]{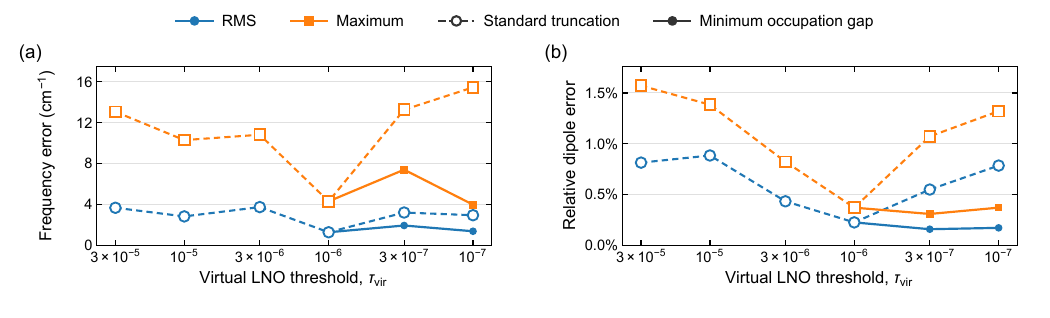}
    \caption{Comparison of (a) harmonic vibrational frequency errors and (b) relative molecular dipole moment errors for the $D_{2d}$ water octamer obtained with standard LNO truncation and with an additional minimum occupation gap criterion relative to canonical CCSD(T). The minimum occupation gap criterion is applied only at $\tau_{\mathrm{vir}}=3\times10^{-7}$ and $10^{-7}$, with minimum gaps of 3\% and 2\% of $\tau_{\mathrm{vir}}$, respectively. All other computational settings are identical to those in Fig.~5 of the main text.}
    \label{fig:water-ir-gap-comparison}
\end{figure}

Figure~\ref{fig:water-ir-gap-comparison} compares the errors in harmonic vibrational frequencies and molecular dipole moments of the $D_{2d}$ water octamer obtained with and without the minimum occupation gap criterion discussed in Sec.~IV.C of the main text. In the standard truncation procedure, the occupied and virtual LNOs are retained solely according to their occupation numbers. The additional minimum occupation gap criterion is applied only at the two tightest thresholds, $\tau_{\mathrm{vir}}=3\times10^{-7}$ and $10^{-7}$, with minimum gaps of 3\% and 2\% of $\tau_{\mathrm{vir}}$, respectively. Even with the standard truncation procedure, the RMS frequency errors remain below $4~\mathrm{cm}^{-1}$ for all thresholds considered. However, tightening $\tau_{\mathrm{vir}}$ beyond $10^{-6}$ leads to an increase in both the RMS and maximum absolute frequency errors, as well as in the relative errors of the molecular dipole moments. Imposing a minimum occupation gap substantially reduces these errors, particularly the maximum absolute frequency errors and the relative dipole moment errors. The simultaneous improvement in both properties is consistent with the sensitivity of the LNO response to small occupation gaps between retained and discarded orbitals.

\bibliography{SM}